\documentclass[11pt,letterpaper]{article}
\usepackage[letterpaper,hmargin=1.05in,top=1.12in,bottom=1.05in,includefoot,footskip=23pt]{geometry}
\usepackage[T1]{fontenc}
\usepackage{lmodern}
\usepackage[fontsize=11.2pt]{fontsize}
\usepackage[protrusion=false]{microtype}
\usepackage{graphicx,booktabs,amsmath,amssymb,amsthm,mathtools}
\usepackage{xcolor,etoolbox}
\makeatletter
\patchcmd{\l@section}{1.0em}{0.82em}{}{}
\makeatother
\definecolor{links}{RGB}{19,64,109}
\usepackage[colorlinks,linkcolor=links,citecolor=links,urlcolor=links]{hyperref}
\hypersetup{pdftitle={The Regular Algorithmic Capacity of the Binary Perceptron},
  pdfauthor={Dong Zhang, Hao Sun},pdfsubject={Binary perceptrons and average-case algorithms},
  pdfkeywords={binary perceptron, regular algorithms, remaining variance, spectral rounding},bookmarksopen=false,bookmarksdepth=2}
\newtheorem{conjecture}{Conjecture}
\newcommand{\testR}{\mathsf{R}}
\newcommand{\aR}{\alpha_{\mathsf{R}}}
\newcommand{\apoly}{\alpha_{\rm poly}}
\newcommand{\asat}{\alpha_\star}
\newcommand{\akm}{\alpha_{\rm KM}}
\newcommand{\areg}{\alpha_{\rm reg}}
\numberwithin{equation}{section}
\newtheorem{theorem}{Theorem}
\newtheorem{lemma}[theorem]{Lemma}
\newtheorem{proposition}[theorem]{Proposition}
\newtheorem{corollary}[theorem]{Corollary}
\newcommand{\E}{\mathbb E}
\newcommand{\R}{\mathbb R}
\newcommand{\one}{\mathbf 1}

\newcommand{\tr}{\operatorname{tr}}
\newcommand{\op}{\mathrm{op}}
\newcommand{\diag}{\operatorname{diag}}
\DeclareMathOperator{\sech}{sech}
\DeclareMathOperator{\Var}{Var}
\allowdisplaybreaks
\begin{document}
\thispagestyle{empty}
\vspace*{0.38in}
\begin{center}
{\huge\bfseries The Regular Algorithmic Capacity\\[5pt]
of the Binary Perceptron\par}
\vspace{1.6em}
{\Large Dong Zhang\textsuperscript{\(\dagger\)}
\hspace{1.6em} Hao Sun\par}
\vspace{.75em}
{\large Tianjin University, Tianjin, China\par}
\end{center}
\vspace{1.5em}
\begingroup
\let\small\normalsize
\begin{abstract}
We determine the exact regular algorithmic capacity $\areg$
of the zero-margin Gaussian binary perceptron and prove
\[
             0.7624006147\ \le\ \areg\ <\ 0.7624262932 .
\]
The proposed deterministic polynomial-time algorithm works at
every fixed load below $\areg$ for independent standardized entries
with uniformly bounded subgaussian norms.
At the lower endpoint, it achieves a minimum normalized margin of at
least $5\times10^{-7}$ with high probability. This raises the lower
bound on the unrestricted polynomial-time capacity $\apoly$ to
$0.7624006147$.

Both results follow from a variational formula that identifies
$\areg$ as the largest load satisfying a family of remaining-variance
inequalities. Below this threshold, a separate construction gives
a regular algorithm that achieves a fixed positive margin with high
probability. Above it, the output of any given Lipschitz map with a
dimension-independent constant is exponentially unlikely to lie near
a feasible signing. The deterministic algorithm exploits an optimizer
that switches just once from initialization to spectral rounding.
A finite convex approximation of the same problem yields an interval
of width at most $\varepsilon$ containing $\areg$ in deterministic
time polynomial in~$1/\varepsilon$. Restricting the variational
formula to concave tests recovers the strictly larger Krauth--M\'ezard
value. Motivated by these results, we conjecture that $\apoly=\areg$.
\end{abstract}
\endgroup
\vfill
\begingroup
\footnotesize
\setlength{\parindent}{0pt}
\hrule width .32\linewidth height .4pt
\vspace{.55em}
\makebox[1em][l]{\textsuperscript{\(\dagger\)}}Corresponding author\quad Dong Zhang
(\href{mailto:yanyandreamer@tju.edu.cn}{\texttt{yanyandreamer@tju.edu.cn}})\par
\endgroup
\clearpage
\pdfbookmark[1]{Contents}{contents}
\tableofcontents
\clearpage

\section{Introduction}
We determine the threshold for regular algorithms to solve the
zero-margin Gaussian binary perceptron. Given an $M\times N$ matrix
$\Xi$, write $A=\Xi/\sqrt N$ and suppose $M/N\to\alpha>0$ as
$N\to\infty$. The load is $\alpha$. The task is to find one signing
$s\in\{-1,1\}^N$ for which every margin $(As)_i$ is nonnegative.

The variational formula for this threshold also yields a deterministic
polynomial-time algorithm for a wider class of random matrices.
Its guarantee raises the lower bound on the polynomial-time capacity
to $0.7624006147$. How far can unrestricted search go beyond this
bound?

Write $x_\pm=\max\{\pm x,0\}$ coordinatewise, $\one$ for the all-ones vector
and $\one_E$ for the indicator of $E$. Vector norms default to Euclidean.
High probability means probability tending to one as $N\to\infty$.

\paragraph{Regular algorithms.}
Suppose the entries are independent standard Gaussians. A load is
\emph{regularly attainable} if the following holds for each $\eta>0$.
A randomized polynomial-time algorithm finds, with high probability,
a feasible signing within $\eta\sqrt N$ of the output of a map $F_N$
as in \cite[Definition~1.8]{HSS}. The algorithm may depend on $\eta$.
Let $\areg$ be the supremum of these loads.

The inputs to the map are $\Xi$ and independent auxiliary Gaussians.
We require $\E\|F_N\|^2=N$ and a Lipschitz bound $L_\eta$ independent
of $N$, using the Frobenius norm on $\Xi$. For an independent random
seed, both requirements apply conditionally on each seed
\cite[Remark~1.10]{HSS}. The algorithm need not evaluate $F_N$.
Its final correction may be discontinuous. Changing $k$ signs costs
exactly $2\sqrt{k}$ in Euclidean distance, so a solver can repair a
small fraction of the signs and retain its Lipschitz approximation.

\begin{theorem}[Regular capacity]\label{th:main}
For independent standard Gaussian entries,
\begin{equation}\label{eq:numerical}
 \boxed{\,0.7624006147\ \le\ \areg\ <\ 0.7624262932\,}.
\end{equation}
The capacity equals the maximum in the remaining-interval problem
\eqref{eq:carry}, and also the largest load passing the two scalar
initialization tests \eqref{eq:splitamp} and the continuation test
\eqref{eq:capacity}. At every fixed $\alpha<\areg$, regularly
attainable solutions can have a fixed positive margin.
At every fixed $\alpha>\areg$, some $\eta,c_0>0$ work for every
fixed Lipschitz bound $L$ in the following sense. For each admissible
map the probability that a signing within $\eta\sqrt N$ has
$M^{-1}\|(As)_-\|_1\le c_0$ is at most $\exp(-c_L N)$ for all
large $N$, with $c_L>0$.
\end{theorem}

\begin{theorem}[Construction below capacity]\label{th:alg}
Suppose the entries of $\Xi$ are independent, have mean zero and
variance one, and have uniformly bounded subgaussian norms.
At any fixed $0<\alpha<\areg$, a deterministic polynomial-time
algorithm returns a signing with $As\ge b_\alpha\one$ with probability
tending to one, for some $b_\alpha>0$. It uses a fixed number of
approximate message passing (AMP) iterations, a linear program (LP)
and spectral rounding on the same matrix.
In particular, for every fixed $0<\alpha\le0.7624006147$ one
may take $b_\alpha=5\cdot10^{-7}$ (Proposition~\ref{prop:lower}).
\end{theorem}

Theorem~\ref{th:main} compares the cost of correcting a row with
the column variance available after each time $t$. A matrix martingale
gives the necessary inequalities. Alternating matrix products and
repair give the converse. Both arguments use Gaussian inputs.
The deterministic algorithm of Theorem~\ref{th:alg} works under
weaker distributional assumptions. Whether it is regular remains open.

\paragraph{Unrestricted search.}
For Gaussian inputs, let $\apoly$ be the supremum of loads at which
a randomized polynomial-time algorithm with full matrix access succeeds
with high probability. Write $\asat$ for the threshold for existence.
Then $0.7624006147\le\areg\le\apoly\le\asat$.
Theorem~\ref{th:comparison} separates $\areg$ from the larger
Krauth--M\'ezard value $\akm$. Shmalo
\cite[Theorem~1.1 and Remark~1.2]{Shmalo} reports a computer-assisted
proof of $\akm=\asat$. The common threshold for our two constructions
and barriers for stable algorithms \cite{GHLS} suggest the following conjecture.

\begin{conjecture}[Polynomial-time capacity]\label{conj:poly}
For the zero-margin Gaussian binary perceptron,
\[
                  \areg=\apoly<\asat .
\]
\end{conjecture}
Success with high probability at load $0.77$ in polynomial time
would refute the equality. Even $\apoly<\asat$ would imply
$\mathsf P\ne\mathsf{NP}$ (Section~\ref{sec:open}).

\paragraph{Computing the threshold.}
A game on $n$ time intervals approximates $\areg$ with relative
error $O((\log n)/n)$. Its convex formulation gives a deterministic
algorithm that runs in time polynomial in $k$ for absolute error
$1/k$ (Theorems~\ref{th:grid} and~\ref{th:gridpoly}). To obtain
\eqref{eq:numerical}, we bound the threshold directly from both sides.
A feasible continuation supplies the lower bound and a nonnegative
martingale supplies the upper bound.

\subsection*{Relation to prior work}

\paragraph{Storage and search.}
Gardner and Derrida studied the volume of weights storing random
patterns \cite{Gardner,GD}. For binary weights, Krauth and
M\'ezard \cite{KM} predicted a threshold near $0.83$.
Kim and Roche \cite{KR} studied both existence and search for
random half-cubes. At load $0.80$, for example, the storage result
above gives existence with high probability, yet Theorem~\ref{th:main}
rules out regular search.

With access to the full matrix, Li, Schramm and Zhou
\cite[Theorem~A.2]{LSZ} prove success up to $\alpha=0.10$ by solving
one LP and rounding. Zhang and Li \cite[Table~1]{ZL} analyze a fixed
number of iterated LPs. They prove state evolution and universality
for i.i.d.\ standardized subgaussian entries. Evaluating their recursion
at $\alpha=0.60$ gives numerical evidence of success. In our algorithm,
AMP sets the initial column and margin laws. The LP raises the lowest
margins before rounding.

Online algorithms fix each sign as its column arrives. Jo and Lee
\cite[Theorems~1.1 and~1.2]{JL} place the online threshold between
$0.32747$ and $0.36664$. Their algorithm also works offline.
The upper bound relies on the irrevocability of online decisions.
Their online discrepancy bounds \cite{JLDisc} control absolute row
sums. Feasibility here requires only a lower bound on each row.

\paragraph{Projection pursuit and algorithmic thresholds.}
Most high-dimensional projections are nearly Gaussian in the settings
studied in \cite{Meckes}. Choosing a direction from the data allows
other empirical laws \cite{MZ}. Huang, Sellke and Sun (HSS) formulated the
Lipschitz projection problem and characterized attainable laws for
spherical and Ising outputs \cite[Definition~1.8 and Theorem~1.13]{HSS}.
We build on their use of Brownian motion to reveal the matrix and
of two clocks to track the process \cite[Sections~1.2--1.3]{HSS}.
HSS use incremental AMP (IAMP) to attain a prescribed law
\cite[Sections~5 and~7]{HSS}. For simultaneous feasibility, we
derive the necessary variance inequalities and construct an
approximate signing directly. Corollary~\ref{cor:zero} identifies
the loads at which the HSS expected deficit has infimum zero.

For mean-field spin glasses, AMP gives
a variational value \cite{AMS,MontSK} with a matching Lipschitz
upper bound \cite{HS}. El Alaoui and Sellke \cite{EAS} use
incremental AMP for the negative spherical perceptron.

\begin{figure}[t]
\centering
\includegraphics[width=\linewidth]{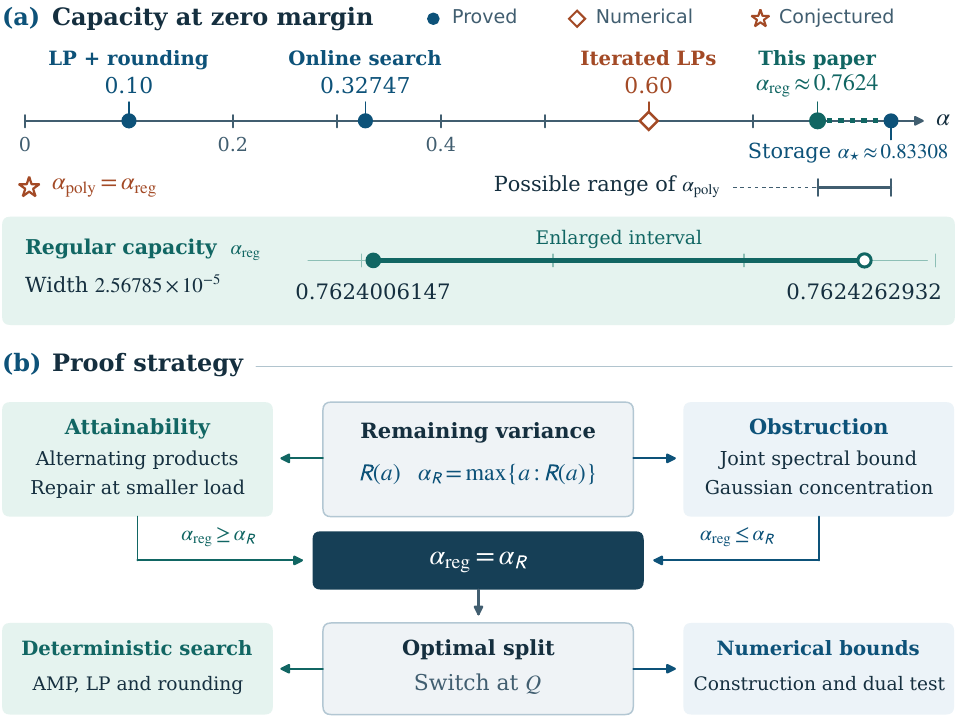}
\caption{\textbf{Capacities and proof strategy.}
(a) The axis compares LP rounding \cite{LSZ}, online search \cite{JL},
iterated LPs \cite{ZL}, our bounds and storage \cite{Shmalo}.
Only the interval for $\areg$ is magnified. The bracket gives the range
for $\apoly$. (b) Alternating products
and the martingale bound give the two directions of the capacity
formula. The optimal split determines how the deterministic
algorithm initializes and rounds. The numerical bounds use
a feasible split and a martingale test.}
\label{fig:overview}
\end{figure}

Figure~\ref{fig:overview} locates the threshold and shows how the
same variational problem leads to both algorithms.

\subsection*{How the proof works}

\paragraph{From an average deficit to a feasible signing.}
A signing with one margin equal to $-1$ and the other $M-1$ margins
equal to $1$ has mean deficit $1/M$. Its empirical margin law is
close to the point mass at $1$, with quadratic Wasserstein distance
$2/\sqrt M$. Yet one inequality fails. We therefore seek a signing
with small mean \emph{squared} deficit and repair the worst margins
by changing few signs. At any feasible load $\beta$, the alternating
products in Section~\ref{sec:regular} meet the first requirement
to any fixed accuracy.

The gain from lowering the load to $\alpha<\beta$ is a common positive
shift. Append independent Gaussian rows to reach load $\beta$.
Rotate in the plane of the two group averages and randomly permute
the rows. The solver still sees a Gaussian matrix. If $\bar y$ is its
mean margin, undoing the rotation adds approximately
$(\sqrt{\beta/\alpha}-1)\bar y$ to a random sample of the margins
\eqref{eq:rotation}. A uniform lower bound on the mean absolute
margin keeps $\bar y$ positive when the deficit is small. An LP
raises the remaining low margins. Rounding preserves part of the shift
and can change an arbitrarily small fraction of signs
(Section~\ref{sec:repair}).

\paragraph{Why every remaining interval matters.}
Measure time $t$ by the mean square of a column coordinate as it
moves from zero to a sign. At time $t$ the column has $1-t$ of its
second moment left to gain. Only some of this motion can help the
rows. Suppose a fraction $p>0$ of the coordinates move at equal
speed and the others are frozen. Normalizing the mean squared speed
to one gives speed $1/\sqrt p$ on each moving coordinate. The
\emph{square of the mean speed} is then $p$. Concentrating the same
total variance on fewer columns leaves less for the rows. The column
affinity in Section~\ref{sec:problem} extends this calculation to
general laws. Write $c(t)$ for its square.

To see why the timing matters, compare the terminal margin $Y_1$
with a standard Brownian endpoint $Z_1$. After projection onto the
Brownian filtration, write their difference as
$D=x+\int_0^1 v_s\,dZ_s$, with $x$ constant and $v$ predictable.
Let $\mathcal F_t$ denote the information in $Z$ up to time $t$.
The part of $D$ that remains unpredictable has mean square
\[
  \mathbb E\big[(D-\mathbb E[D\mid\mathcal F_t])^2\big]
                 =\int_t^1\mathbb E v_s^2\,ds .
\]
For example, the displacements $-Z_{1/2}$ and $-(Z_1-Z_{1/2})$
have the same law and the same total cost. At time $1/2$ the first
is known, while the second still has conditional variance $1/2$.
A single constraint on total cost cannot distinguish them.

\paragraph{Why one spectral estimate is needed.}
Reveal the raw Gaussian matrix as the endpoint of a matrix Brownian
motion. The conditional mean $X$ of a clipped Lipschitz output is
a martingale in the cube. Multiplying $X$ by the partially revealed
matrix produces a drift in each row through quadratic covariation.
The same increments can also reduce the row noise. Separate bounds
on these two effects could count the available column variance twice.
Lemma~\ref{lem:joint} bounds their sum by completing a single square.
Its spectral estimates hold simultaneously for all admissible weights,
including those chosen from the observed matrix.

Let $p$ denote physical time and $t$ the column second moment.
In the limit, the reference row noise runs on Brownian time
$q=pt\le t$. After projection onto $Z$, the contributions through
column time $t$ are already known. Only later contributions can
account for the unpredictable part of $D$. The joint estimate gives
$\int_t^1 b\le\int_t^1 c$ for every $t$, where $b(s)=a\E v_s^2$.
The total budget also covers $ax^2$ for the mean. If the constraints
fail at load $a$, the sum of the normalized distance to a signing
and its mean deficit stays bounded away from zero in expectation,
even after minimizing over signings. Gaussian concentration gives
the exponential bound in Theorem~\ref{th:main}.

\paragraph{Sufficiency by alternating products.}
Divide the column clock into $k$ equal intervals. A transpose product
supplies a Gaussian input for each column step. The next forward
product has two components, a fresh row increment and a projection
onto row directions already chosen. We choose the directions so that
the projections approximate the row correction. The choice at each
step precedes the new increment. The remaining-interval inequalities
bound the squared error from this delay by $1/k$ in the normalization
of \eqref{eq:initrow}. For fixed accuracy the number of products
is independent of dimension. Repair then gives a positive margin at
any smaller load.

\paragraph{Why there is a single switch.}
Write $L(t)=\int_t^1(c-b)$ for the slack. Among maximizers of
the load we maximize $\int_0^1 c$ and then minimize $\int_0^1 b$.
On a closed interval where $L>0$, slack allows us to test small
changes to the controls. For the columns, keep the endpoint laws
and couple the final state to a fresh Gaussian by matching quantiles
conditional on the initial state. This maximizes covariance with
that Gaussian. For the rows, keep the past, the increment over the
interval and all later increments. Averaging over the intervening
Brownian bridge preserves nonnegativity of the terminal margin and
can only decrease the cost.

The equality cases force $c$ to be nonincreasing and $b$ to be
nondecreasing on the interval. Hence $L'=b-c$ is nondecreasing
there. A convex function that vanishes at both ends of an interval
cannot be positive inside it. Since $L(0)>0$ and $L(1)=0$, once
$L$ first reaches zero at $Q$, it stays zero. The proof in
Sections~\ref{sec:cumulative}--\ref{sec:split} also gives $Q<1$.

The equality cases also determine what AMP has to produce. At $Q$
the column state and the row margin are nondecreasing functions
of separate Gaussian variables. The time $Q$
is the second moment of the column state, so $1-Q$ measures the
variance left for rounding. The first test in \eqref{eq:splitamp} bounds the row displacement
using the column covariance. The second controls how much the
updates amplify a perturbation. At a smaller load we can raise the
initial margins slightly and make both tests strict. Successive
differences in AMP state evolution then contract, so a fixed number
of iterations suffices for any fixed accuracy. After $Q$ the optimal
row cost equals the available variance almost everywhere. Spectral
rounding follows this variance profile.

\paragraph{Why spectral rounding can reuse the matrix.}
AMP and the LP have already used $A$. An estimate for a fixed
direction can fail for one chosen from $A$. For Gaussian input and
a fixed signing $s$, the margin $(As)_1$ is standard normal.
If $s_j$ is the sign of $\Xi_{1j}$, then
$(As)_1=N^{-1/2}\sum_j|\Xi_{1j}|$ is typically of order $\sqrt N$.
Rounding must allow the choice of both rows and columns to depend
on $A$ and all previous iterates.

Suppose the moving columns form a set $F$ and the protected rows a
set $I$. To keep these margins fixed, choose a direction $u$ supported
on $F$ with $(Au)_i=0$ for $i\in I$. There is a nonzero such direction
if $|F|>|I|$. But we also need to move different columns at different
speeds and slow some rows without stopping them. Let $w_j\ge0$ be the
column speeds, zero off $F$ and normalized by $\sum_j w_j^2=N$.
For target row volatilities $\sigma_i\in[0,1]$, zero on $I$, the
relevant inequality is
\[
  \sum_{i=1}^M(1-\sigma_i)^2
       < \frac{\big(\sum_{j=1}^N w_j\big)^2}{\sum_{j=1}^N w_j^2}.
\]
When the protected rows have volatility zero, all others have
volatility one and the moving columns have equal speed, this reduces
to $|I|<|F|$. Unequal speeds decrease the right side. Dividing by $N$
exhibits the load factor $M/N$ on the left and the squared mean
speed on the right, just as in the continuation test \eqref{eq:capacity}.

For a group of rows with similar margins, the sums of $(Au)_i^2$
and $\sigma_i^2$ should agree up to $o(N)$ when $\|u\|^2=N$.
The same applies to $u_j^2$ and $w_j^2$ on groups of columns.
With diagonal column weights $C$ and row weights $R$, the weighted sum of squared
increments in direction $u$ is $u^\top(C+A^\top R A)u$.
Minimizing this form at fixed norm on the allowed subspace is an
eigenvalue problem. With slack of order $N$, Appendix~\ref{sec:det}
combines directions while cancelling cross terms. The result is
one direction of norm $\sqrt N$ that matches a fixed finite list
of bounded tests to vanishing normalized error.

With high probability over $A$, the estimate holds simultaneously
for all admissible sets and weights. The algorithm can therefore
choose them after observing $A$.

To obtain this uniformity we express the required matrix traces as
derivatives of normalized log determinants. For the clipped input,
at any fixed tolerance the concentration bound decays as
$\exp(-\Omega(N^2/\log N))$. A union bound over the
$\exp(O(N\log N))$ choices on a mesh of sets and weights therefore
controls every step, including those at which new rows become protected.

At a current point $x$ we can also impose $x^\top u=0$. The update
$x\gets x+u/N$ then increases $\|x\|^2/N$ by exactly $N^{-2}$.
The same second moment parametrizes both the algorithm and the
variational problem. As it approaches one, the procedure in
Section~\ref{sec:repair} completes the signing.

\paragraph{Organization of the paper.}
Section~\ref{sec:problem} defines the variance problem.
Sections~\ref{sec:repair} and~\ref{sec:regular} prove the direct
capacity formula. Appendices~\ref{sec:joint}--\ref{sec:alternating}
supply the matrix and martingale arguments. Sections~\ref{sec:compact}
through~\ref{sec:construction} derive the switch and the deterministic
algorithm. Sections~\ref{sec:grid}--\ref{sec:bounds} compute and bound
the threshold. Sections~\ref{sec:comparison} and~\ref{sec:open}
compare capacities and discuss open questions.

\smallskip
\noindent\textit{Conventions.}
We use natural logarithms. Write $N(m,v)$ for the normal law with mean
$m$ and variance $v$. Let $G\sim N(0,1)$ with density $\phi$ and distribution
function $\Phi$.
Write $\mathcal L(X)$ for the law of $X$, $\delta_x$ for unit mass at $x$,
$\mu(f)=\int f\,d\mu$ and $\|\cdot\|_2$ for the $L^2$ norm of random variables.
In the filtration $(\mathcal F_t)$ in use, $\E_t=\E[\,\cdot\mid\mathcal F_t]$.
Stochastic integrands are predictable up to null sets. Algorithms may read
entries to polynomial precision. Constants and accuracy parameters may
depend on the fixed load and subgaussian bound.

\section{The remaining-variance problem}\label{sec:problem}
The column control specifies how the coordinates share the available
variance. Its affinity with the current distribution limits how far
a row can depart from Brownian motion. These two quantities define
a threshold $\aR$ independently of any algorithm.
We prove $\areg=\aR$ in Section~\ref{sec:regular}.

\subsection{A column equation and a row constraint}
To describe rounding after initialization, let $\mu_0$ be the law
of a column coordinate on $[-1,1]$. Its remaining variance is
$r_*=1-\int x^2\,d\mu_0>0$. Measure time in units of $r_*$
and divide the initial margins by $\sqrt{r_*}$. Let $\nu_0$ denote
the law of the rescaled margin on $[0,\infty)$, with finite second moment.

At time $u$, the state law $\mu_u$ records the positions of the
coordinates. The rate measure $K_u$ records the share of instantaneous
variance at each position. A frozen coordinate contributes mass to
$\mu_u$ and no variance to $K_u$.

Formally, for $0\le u\le1$ a column control consists of weakly
continuous probability measures $\mu_u$ and measurable probability
measures $K_u$, both on $[-1,1]$, satisfying
\begin{equation}\label{eq:fp}
 \int f\,d\mu_u-\int f\,d\mu_0
 =\frac{r_*}{2}\int_0^u\int f''(x)\,dK_s(x)\,ds
 \qquad(f\in C^2([-1,1])) .
\end{equation}
Testing with the square gives $\int(1-x^2)d\mu_u=r_*(1-u)$, so
$\mu_1$ is supported on the two signs. We write $h$ for the affinity
$h(u)=\int\sqrt{d\mu_u\,dK_u}$, using densities relative to
$\mu_u+K_u$. For $dX_u=\sqrt{r_*}w_u\,dW_u$ with $\E w_u^2=1$,
the rate measure is $\E[w_u^2\one_{\{X_u\in dx\}}]$. Hence
$h(u)=\E\sqrt{\E[w_u^2\mid X_u]}\ge|\E w_u|$.
For instance, if $K_u$ is $\mu_u$ conditioned on a moving set of
mass $p>0$, the affinity is $\sqrt p$. This recovers the equal-speed
example in the introduction.

On a separate probability space let $Y_0\sim\nu_0$ be independent of
a standard Brownian motion $B$. Let $\sigma$ range over progressively
measurable row controls in their joint filtration. Define
\begin{align}
 \mathcal A(\mu_0,\nu_0)
  =\sup\bigg\{a>0:\quad&
  \text{\eqref{eq:fp} holds and }0\le\sigma_u\le1,\quad
  Y_0+\int_0^1\sigma_u\,dB_u\ge0\ \text{a.s.}, \notag\\*[-2pt]
   &\sqrt a\,\|1-\sigma_u\|_{L^2}\le h(u)
          \quad\text{for a.e. }u\bigg\}. \label{eq:capacity}
\end{align}

We say the \emph{continuation test} holds at $a$ when a column pair
and a row control satisfy these conditions at that load.

\subsection{Remaining intervals}
Start all coordinates at zero. Set $\mu_0=\delta_0$, $r_*=1$
in \eqref{eq:fp} and write $t$ for time, so $\int x^2d\mu_t=t$.
Let $Z$ be standard Brownian motion in its natural filtration
$\mathcal F_t^Z$, with conditional expectation $\E_t$.
Write $\testR(a)$ if there are such a column pair and a correction
$D\in L^2(\mathcal F_1^Z)$ satisfying
\begin{equation}\label{eq:terminal}
 \begin{gathered}
 Z_1+D\ge0\quad\text{a.s.},\qquad a\E D^2\le\int_0^1 h(s)^2\,ds,\\
 a\E(D-\E_tD)^2\le\int_t^1 h(s)^2\,ds\qquad(0\le t\le1).
 \end{gathered}
\end{equation}
Put $\aR=\sup\{a>0:\testR(a)\}$. By Brownian martingale representation \cite{KS} we may write $D=x+\int_0^1 v_s\,dZ_s$ with $x=\E D$ and
square-integrable predictable $v$. Define the margin $Y_t$, row cost
$b(t)$ and available column variance $c(t)$ by
\[
 Y_t=x+Z_t+\int_0^t v_s\,dZ_s,\quad
 b(t)=a\E v_t^2,\quad c(t)=h(t)^2 .
\]
By isometry, \eqref{eq:terminal} requires exactly $Y_1\ge0$ almost surely and
\begin{equation}\label{eq:carry}
   a x^2+\int_0^1 b\le \int_0^1 c,\qquad
   L(t):=\int_t^1(c-b)\ge0\quad(0\le t\le1).
\end{equation}
The total cost $a\E(Y_1-Z_1)^2$ in the first inequality
includes $ax^2$ for the mean. The second inequality limits the
cost still to be incurred on each interval $[t,1]$.

The cost $b(t)$ measures the departure of the row volatility
$1+v_t$ from one. Following the Brownian increment costs nothing.
Holding a row fixed requires $v_t=-1$. If a fraction $\theta$ of
the rows stay fixed and the others move freely, then $b(t)=a\theta$.
If a fraction $p$ of the columns move at equal speed and the rest
stay fixed, then $c(t)=p$. In this example, $b(t)\le c(t)$ means
that the number of protected rows at load $a$ cannot exceed the
number of moving columns.

\subsection{Existence of a maximizer}\label{sec:closedness}
The test $\testR(a)$ is monotone in the load. Since $D\ge-Z_1$ on $\{Z_1<0\}$,
$\E D^2\ge\E(Z_1)_-^2=1/2$. The bound $h\le1$ thus gives $a\le2$.

\paragraph{A feasible load.}
Here is a direct proof that $\aR>0$.
For a Brownian motion $W$, take the martingale
$X_u=\E[\operatorname{sign}(W_1)\mid W_u]$ in its second-moment
clock $t=(2/\pi)\arcsin u$. The clock formula follows by taking
two independent completions from $W_u$ and using the angle
between two Gaussian half-spaces. Before the time change its
diffusion coefficient has mean $\sqrt{2/\pi}$, by differentiating
$2\Phi(W_u/\sqrt{1-u})-1$ and averaging. After the time change
the affinity therefore satisfies
$h(t)^2\ge(2/\pi)\,du/dt=\cos(\pi t/2)\ge1-t$.

For the row let $Y_s$ be the norm of a three-dimensional
Brownian motion started at a unit vector. It avoids zero
by optional stopping of $1/Y_s$ at small radii.
It\^o's formula gives $dY_s=dZ_s+ds/Y_s$ for a scalar Brownian
motion $Z$. Local uniqueness away from zero makes $Y$ a
functional of $Z$. Also $C_{\rm inv}=\sup_{s\le1}\E Y_s^{-2}<\infty$,
since the vector density is uniformly bounded on the ball of
radius $1/2$ for $s>0$ and $|x|^{-2}$ is locally integrable there.
For $D=1+\int_0^1Y_s^{-1}\,ds$ we have $Z_1+D=Y_1$ and
$\E(D-\E_t D)^2\le C_{\rm inv}(1-t)^2$ by dropping the known integral
and applying Cauchy--Schwarz. As $\int_t^1 h^2\ge(1-t)^2/2$,
both constraints in \eqref{eq:terminal} hold for small enough $a>0$.

\paragraph{Closedness at positive loads.}
Equation~\eqref{eq:fp} gives equicontinuity of the column laws
against $C^2$ tests and hence, by approximation, against continuous
tests. Pass to a subsequence on which the laws converge weakly,
uniformly in time, and $dt\,K_t(dx)$ converges weakly. The limiting
rate measure has Lebesgue time marginal. Disintegrating it and taking
limits on each time interval preserves \eqref{eq:fp}.

For each fixed subinterval $I$, the functional $\int_I h(t)^2dt$
is upper semicontinuous under this convergence. It equals the
infimum, over strictly positive continuous $z(t,y)$, of
\[
       \int_I\mu_t(z(t,\cdot)) K_t(1/z(t,\cdot))\,dt .
\]
Cauchy--Schwarz bounds the affinity squared by this product.
For the reverse inequality take
$z=\sqrt{(dK_t/d\lambda_t)/(d\mu_t/d\lambda_t)}$ with
$\lambda_t=\mu_t+K_t$. Clip this function to $[1/n,n]$, including
at zero and infinity, and approximate it in $dt\,d\lambda_t$ by
continuous functions with the same bounds. Both factors converge
to the affinity as the truncation is removed. For fixed $z$ the first
factor converges uniformly in time along the subsequence. The rate
measures give no mass to the endpoints of $I$, so the displayed
integral is continuous. Taking the infimum gives upper semicontinuity.
To justify dominated convergence in the truncation step, write
$m=d\mu_t/d\lambda_t$ and $k=dK_t/d\lambda_t$. The two truncated
integrands are bounded by $\sqrt{mk}+m$ and $\sqrt{mk}+k$,
respectively. The argument also allows nonnegative continuous time
weights.

Realize all corrections on canonical Wiener space. Along any
sequence of feasible loads converging to a positive limit,
\eqref{eq:terminal} bounds the corrections in $L^2$. Take a weakly
convergent subsequence. The expected deficit $\E(Z_1+D)_-$ and
the squared norms of $D$ and $D-\E_tD$ are convex and norm
continuous, hence weakly lower semicontinuous. The same limit
therefore satisfies the terminal inequality and all variance bounds.
This proves, for $a>0$,
\begin{equation}\label{eq:identify}
 0<\aR\le2,\qquad \testR(a)\quad\Longleftrightarrow\quad a\le\aR .
\end{equation}

\subsection{Capacity and the structure of the optimizer}
\begin{theorem}[Direct characterization]\label{th:regular}
For the Gaussian binary perceptron,
\begin{equation}\label{eq:regth}
                 \areg=\aR=\max\{a>0:\testR(a)\}.
\end{equation}
Above this threshold the exponential obstruction in
Theorem~\ref{th:main} holds. At every strictly smaller positive
load there is a regular algorithm with a fixed positive margin.
\end{theorem}

\begin{theorem}[Remaining budgets]\label{th:carry}
The largest feasible load in \eqref{eq:carry} is $\areg$. At a
maximizer one can arrange $0\le1+v\le1$ and, for some $Q\in(0,1)$,
\[
       L>0\text{ on }[0,Q),\qquad L=0\text{ on }[Q,1].
\]
On the initial interval $c$ is nonincreasing, $b$ is nondecreasing
and $b\le c$ up to null sets. After $Q$ the budget is tight almost
everywhere.
\end{theorem}

\subsection{A scalar initialization}
The transition time $Q$ in Theorem~\ref{th:carry} lets us describe
the first stage by two functions of a single Gaussian variable.
Take odd nondecreasing $f$ valued in $[-1,1]$ with weak derivative
in Gaussian $L^2$. Write $Q$ for its second moment, $c$ for its Gaussian covariance and $J$ for the squared norm of its derivative,
\[
 Q=\E f(G)^2\in(0,1),\quad c=\E G f(G),\quad J=\E f'(G)^2.
\]
For a nonnegative nondecreasing $1$-Lipschitz function $U$ put
$\Delta(g)=U(\sqrt Q g)-\sqrt Q g$. Thus $\Delta'$ differentiates
with respect to $g$. We suppress $G$ inside expectations.
The initialization tests at load $a$ are
\begin{equation}\label{eq:splitamp}
 a\E\Delta^2\le c^2,\qquad
 J\,\E(\Delta')^2\le Q\,\E\Delta^2 .
\end{equation}
The test for the continuation is \eqref{eq:capacity} at the
same $a$, with $r_*=1-Q$ and initial laws
\begin{equation}\label{eq:splitinit}
 \mu_0=\mathcal L(f(G)),\qquad
 \nu_0=\mathcal L\big(U(\sqrt Q G)/\sqrt{1-Q}\big).
\end{equation}
The initial margin may be zero with positive probability.

\begin{theorem}[A single split]\label{th:split}
The largest load admitting \eqref{eq:splitamp} and a continuation
from \eqref{eq:splitinit} equals $\areg$. At the maximum the first
test can be made tight. Every pair passing both tests and admitting
a continuation at $a$ gives zero infimum of the expected deficit
in the scalar control problem of Section~\ref{sec:cumulative}.
\end{theorem}

We prove Theorem~\ref{th:regular} independently of the two structural
results. Sections~\ref{sec:cumulative} and~\ref{sec:split} derive the
structure needed for the deterministic algorithm and for computing
the threshold.

\section{Turning small deficits into a uniform margin}\label{sec:repair}
Both algorithms must turn a small average deficit into a positive
margin in every row. An LP raises the lowest margins, and a rounding
procedure completes the signing. For Gaussian inputs, rotating extra
rows supplies a common positive shift before the LP.

Since the initializer can inspect the whole matrix, the bounds must
hold uniformly over its possible outputs. Assume the entry conditions
of Theorem~\ref{th:alg} with
$\E\exp(\Xi_{ij}^2/K^2)\le2$ and $M/N$ in a compact subset of $(0,B]$,
$B\ge1$. Constants may depend on $K,B$. A colon selects all rows or
columns. Applying the bilinear tail bound $2e^{-c_K Nt^2}$ to two
$1/4$-nets with at most $9^{M+N}$ pairs \cite{Vershynin} gives
$\|A\|_{\rm op}=O_{K,B}(1)$ except with exponentially small probability.

\subsection{A common linear program for both initializations}

For some $\kappa,c_0>0$, with high probability
\begin{equation}\label{eq:smallball}
 \|A^\top u\|_1\ge c_0\sqrt N
 \quad\text{for all }\|u\|_2=1,\ \|u\|_1\le\kappa\sqrt N .
\end{equation}
For fixed $u$, the independent variables $\Xi_{:j}^\top u$ have
second moment one and bounded fourth moments. Paley--Zygmund and
a binomial lower tail bound give the claim with failure probability
$e^{-c_1 N}$ at this $u$. On the operator norm event the normalized
left side is uniformly Lipschitz. A Euclidean $\tau$-net on all
unit spheres of supports of size $\lfloor\theta N\rfloor$ has
size at most $\exp(O(\theta N\log(e/(\theta\tau))))$. Choose
$\tau$ small, then $\theta$ small enough for the union bound.
Keeping the largest $\lfloor\theta N\rfloor$ coordinates and
renormalizing costs at most $2\|u\|_1/\sqrt{\lfloor\theta N\rfloor}$
in Euclidean norm. Taking $\kappa$ small proves \eqref{eq:smallball}.

\paragraph{The correction.}
Read each raw entry to unit accuracy. Stop if any observed magnitude
exceeds $N$, an event of probability $o(1)$ by the subgaussian tail
bound. Otherwise $O(\log N)$ bits per entry suffice to compute a
dyadic matrix $\widehat A$ within $N^{-30}$ of $A$ in each entry.
Bounding the Frobenius norm and the absolute row sums gives
\begin{equation}\label{eq:precision}
 \|\widehat A-A\|_{\rm op}=O(N^{-29}),\qquad
 \sup_{\|z\|_\infty\le1}\|(\widehat A-A)z\|_\infty\le N^{-29}.
\end{equation}
Fix positive rational floors $k_0>k_1$ and a small rational
$\theta>0$ with $\zeta=(1-\theta)k_0-k_1>0$. Given a cube point
$v$ write $e=(k_0\one-Av)_+$ and let $\widehat v$ be a dyadic
cube point within $N^{-30}$ per entry, keeping endpoints fixed.
Put $\gamma=\min(\kappa\zeta,c_0\theta)>0$ and fix a rational
$0<\xi<\gamma/(4\sqrt B)$. If $\|e\|_2\le\gamma\sqrt N/4$,
solve the rational feasibility problem
\begin{equation}\label{eq:boxrepair}
 x=(1-\theta)\widehat v+\theta z,\qquad
 \|z\|_\infty\le1,\qquad \widehat A x\ge(k_1+\xi)\one .
\end{equation}
For every nonnegative unit vector $l$,
\[
 \max_{\|z\|_\infty\le1} l^\top
 \big(A((1-\theta)v+\theta z)-k_1\one\big)
 \ge\zeta\|l\|_1+\theta\|A^\top l\|_1-\|e\|_2
 \ge 3\gamma\sqrt N/4.
\]
Here \eqref{eq:smallball} covers $\|l\|_1\le\kappa\sqrt N$, and
$\zeta\|l\|_1$ covers the rest. Quantization costs $o(1)$
uniformly by \eqref{eq:precision}, and the extra floor costs
$\xi\sqrt M<\gamma\sqrt N/4$. Separation from the positive
orthant would contradict this strict bound. Rational linear
programming thus gives a polynomial-bit solution in polynomial
time, with $Ax\ge k_1\one$ and $\|x-v\|_2\le2\theta\sqrt N+o(1)$.

\subsection{Completion at small residual energy}
We bound the rounding loss by the residual energy $r=1-\|x\|^2/N$,
even if many coordinates remain fractional. Constructions for
Spencer's bound \cite{Spencer} use semidefinite programming
\cite{Bansal}, walks on cube faces \cite{LM}, convex sets
\cite{ES,Rothvoss} or multiplicative weights \cite{LRR}.
Our partial coloring selects a projected coordinate direction at each step.

With high probability, for every row $i$ and set $S$ of size $k>0$,
\begin{equation}\label{eq:rows}
 \|A_{i,S}\|_2\le C_K\sqrt{(k/N)\log(eN/k)}.
\end{equation}
For a fixed row and set, the exponential moment bound gives failure
probability at most $2^k(eN/k)^{-8k}$ with $C_K=\sqrt8 K$.
There are at most $M(eN/k)^k$ choices for each $k$. Split the sum
of the failure probabilities at $\sqrt N$.
\begin{lemma}\label{lem:tail}
Under \eqref{eq:rows}, given $x$ with $r\le\delta$ for fixed
$0<\delta<1/4$, a deterministic polynomial-time procedure preserves
all signs already fixed and returns a signing $z$ with
\[
 \min_i (A(z-x))_i\ge
       -C'_K\sqrt\delta\log^2(e/\delta)-o(1).
\]
One may also require $\|z-x\|_2\le\sqrt{Nr}+O(1)$.
\end{lemma}
\begin{proof}[Proof of Lemma~\ref{lem:tail}]
Use \eqref{eq:precision}, which preserves \eqref{eq:rows} with a
larger constant, and omit hats. Round the input to a rational cube
point $x^*$ within $O(N^{-30})$ per coordinate, snapping to any
endpoint within this tolerance. The squared norm changes by $o(1)$.
Fix rational $\bar\delta\in(\delta,2\delta)$.

Set $h=1/N$ and freeze coordinates within $2h$ of an endpoint.
Initially $x=x^*$. Start each stage at the current point $x^0$ with unfrozen set $S$
of size $k$. If $k\le32$, go to the final rounding. Otherwise set
\[
 \omega=\min(1,\bar\delta N/k),\quad
 \ell=\max(1,\lceil\log_2(16M/k)\rceil),\quad
 \lambda=\tfrac12\sqrt{\ell/\omega},\quad D_0=5\sqrt{\omega\ell}.
\]
Normalize each row $A_{i,S}$ to a unit vector $u_i$, leaving zero
rows zero. Extend $u_i$ by zero off $S$ when acting on $\R^N$. Within this stage track
\[
 d_i=\langle u_i,x_S-x_S^0\rangle,\qquad
 \Psi(x)=\sum_i\exp(-\lambda d_i).
\]
Protect a row for the rest of the stage as soon as $d_i\le-D_0$.
Freeze newly eligible coordinates after each step. The stage ends
when at most $k/2$ coordinates remain active.

\paragraph{A finite choice of steps.}
Suppose at most $k/16$ rows are protected. Let $P$ project onto
the subspace of vectors supported on the active set and orthogonal
to the protected rows, the current $x$ and $x^*$. Its rank $d$
is at least $k/2-k/16-2\ge k/4$. For each coordinate vector $e_j$,
consider both directions $v=\pm Pe_j/\|Pe_j\|$ whenever
$Pe_j$ is nonzero. Give each sign weight $\|Pe_j\|^2/(2d)$.
These weights sum to one and $\E vv^\top=P/d$. Since
$\lambda h=o(1)$, averaging the two signs and using
$\cosh t\le1+t^2$ for $|t|\le1$ gives
\begin{equation}\label{eq:stepaverage}
 \E\Psi(x+hv)
 \le\sum_i e^{-\lambda d_i}
   \left(1+\lambda^2h^2\frac{\|P u_i\|^2}{d}\right)
 \le\Psi(x)(1+4\lambda^2h^2/k).
\end{equation}
Round each candidate point on its
active coordinates to mesh $N^{-30}$ or finer and take the smallest
computed potential, breaking ties by index. The $2h$ buffer keeps
the points in the cube. Unnormalized rows define the same rational
projector. Compute it by elimination with polynomial bit lengths
by determinant bounds. Protection tests reduce to signs and
squaring. For $e^t$ we have $|t|\le2\lambda\sqrt k=O_\delta(\sqrt{N\log N})$.
Round $t$ to error $N^{-10}$ and use the Taylor polynomial of
degree $N^2$ at $|t|$, taking a reciprocal for negative $t$.
The factorial remainder gives relative error at most $N^{-8}$
with polynomial bit lengths.

Rounding moves the endpoint by $O(N^{-29})$ in norm, changing
each exponent by $O(\lambda N^{-29})$. Thus \eqref{eq:stepaverage}
holds for the chosen point with factor
$1+(4+o(1))\lambda^2h^2/k$, since the added $O(N^{-8})$ is
$o(\lambda^2h^2/k)$. Orthogonality gives a squared norm increase
$h^2+O(N^{-28})\ge h^2/2$, so at most $2N^3$ steps occur.
Each protected $d_i$ drifts by at most $O(N^{-26})$ in all.

\paragraph{Counting protected rows.}
During any initial part of a stage, the sum of $h^2$ is at most
$\min(k,\bar\delta N)+o(1)=\omega k+o(1)$. This follows from the
increase in norm and confinement to $S$. Since $\Psi=M$ initially,
we have $\Psi\le M\exp((1+o(1))\ell)$. Each protected row contributes
at least $\exp(\lambda D_0-o(1))$. Including the rows that have just
crossed the threshold, the number of protected rows is at most
\[
              M\exp((-3/2+o(1))\ell)<k/16
\]
since $16M/k\le2^\ell$. This closes the induction and the norm
increase forces the stage to end. A crossing overshoots by at
most $h+O(N^{-29})$, so every $d_i\ge-D_0-O(h)$.

Restart with the remaining coordinates. By \eqref{eq:rows} the
loss per stage is at most
\[
 C_K\sqrt{\min(k/N,\bar\delta)}\log(eN/k)+O_K(h).
\]
For $k>\bar\delta N$ there are $O(\log(e/\bar\delta))$ stages and
the logarithm is at most $\log(e/\bar\delta)$. Below this cutoff
there is at most one stage in each interval
$(2^{-j-1}\bar\delta N,2^{-j}\bar\delta N]$. Summing with
$\sum_{j\ge0}2^{-j/2}(1+j)<\infty$ gives the stated loss.
Round frozen coordinates to their nearest signs and the last
$32$ or fewer to arbitrary signs. The extra loss is at most
$2h\sqrt N\max_i\|A_{i,:}\|_2+64\max_{ij}|A_{ij}|=o(1)$.
Returning to the original data costs $o(1)$ by \eqref{eq:precision}
and the row norm bound. Just before final rounding, orthogonality to
$x^*$ gives $\langle x,x^*\rangle=\|x^*\|^2+o(1)$ after summing
$O(N^{-28})$ errors. Thus $\|x-x^*\|^2=\|x\|^2-\|x^*\|^2+o(1)
\le Nr+o(1)$. Final rounding moves the point by $O(1)$ in norm.
\end{proof}

\subsection{A common shift from extra rows}
For Gaussian entries call $\beta$ approximately attainable if
for every $\epsilon>0$ a randomized polynomial-time algorithm
returns a signing with $\|(As)_-\|_2\le\epsilon\sqrt N$ with high
probability. Rounding an output within $\epsilon\sqrt N$ of the
signs costs at most $\epsilon\sqrt N\|A\|_{\rm op}$ in deficit norm.

\begin{theorem}[From squared deficits to a uniform positive margin]
\label{th:repair}
Suppose $\beta>0$ is approximately attainable. Then for each fixed
$0<\alpha<\beta$ there is a randomized polynomial-time algorithm
that succeeds at density $\alpha$ with a fixed positive margin.
In consequence the three Gaussian capacities using arbitrarily small
mean squared deficit, exact feasibility, or a positive margin
depending on the load, are equal. The construction changes a
fraction of signs, as small as prescribed, in a sufficiently accurate
approximate solution of a rotated, augmented instance.
\end{theorem}
\begin{proof}
Write $m/N\to\alpha$, $n/N\to\beta$ with $m<n$.
Append $n-m$ fresh rows to the input $A$ to get $\bar A$. In
$\mathbb R^n$ let $e,f$ be the unit constant vectors on the first
and second groups, zero off the respective groups. Choose an
orthogonal map $O$ with
\[
        O^\top e=\sqrt{m/n}\,e+\sqrt{1-m/n}\,f,\qquad
        O z=z\quad (z\perp e,f).
\]
Use an independent uniform permutation matrix $\Pi$ and pass
$H=\Pi O^\top\bar A$ to the approximate solver. For each fixed
$\Pi$ the law of $H$ is unchanged by Gaussian invariance. Thus
$\Pi$ is independent of $H$ and the solver's output $s$.
Put $y=Hs$. Since $\bar A s=O\Pi^\top y$, we have
\begin{equation}\label{eq:rotation}
 (As)_i=(\Pi^\top y)_i+
       \sqrt{n/m}\,\overline y-
       \frac1m\sum_{j\le m}(\Pi^\top y)_j,\qquad i\le m,
 \qquad\overline y=n^{-1}\sum_{j\le n}y_j.
\end{equation}
In particular the shift is the same for every original row.

For some $\ell_\beta>0$ depending only on $\beta$, with high probability
$n^{-1}\|Hs\|_1\ge \ell_\beta$ simultaneously for all signings.
For a fixed signing and $\theta>0$ the lower tail probability
is at most $(e^{\theta \ell_\beta}\sqrt{2/\pi}/\theta)^n$ by the
normal density bound. Take $\theta=1/\ell_\beta$ and $\ell_\beta$ small enough
for the union bound over $2^N$ choices. Since
$\|y_-\|_2\le\epsilon\sqrt N$, we have
$\bar y\ge \ell_\beta-2\epsilon\sqrt{N/n}\ge \ell_\beta/2$ for small $\epsilon$.
On the operator norm event $\|y\|_2^2=O(N)$. Conditional on $H,s$,
sampling without replacement gives variance $O(1/N)$ for the sample
average in \eqref{eq:rotation}. Its mean is $\bar y$. Fix $k>0$
smaller than $(\sqrt{\beta/\alpha}-1)\ell_\beta/2$. With high
probability the shift is at least $k$, so
$\|(k\one-As)_+\|_2\le\epsilon\sqrt N$.

Choose $k$ rational in the indicated interval. Apply
\eqref{eq:boxrepair} to $s$ with floors $k$ and $k/2$, choosing
$\theta$ first and $\epsilon$ sufficiently small afterwards.
Since $|x_j|\ge1-2\theta$, the residual energy is at most
$4\theta$. Choose $\theta$ small enough for Lemma~\ref{lem:tail}
to lose less than $k/4$ on the working matrix. The returned signing
$z$ has true margin at least $k/4-o(1)$ by \eqref{eq:precision}, and
\[
  2\sqrt{\#\{j:z_j\ne s_j\}}=\|z-s\|_2
       \le 2\sqrt{\theta N}+2\theta\sqrt N+O(1).
\]
Thus the fraction changed can be arbitrarily small for fixed $k$.

\paragraph{Simulating the rotated input.}
Generate the permutation by sorting independent $O(\log N)$-bit
keys. Ties cause an abort with probability $o(1)$. Summing the
normal density over the mesh bounds the probability of falling
within $2^{-p}N^{-C}$ of a precision-$p$ rounding boundary by
$O(N^{-C})$. For large $C$, a union bound over entries and allowed
precisions couples all queries to the exact data, even when the
choice of precision is adaptive. The rotation therefore requires
$O(\log N)$ guard bits. Generate fresh normals by inverse CDF
on $[-\sqrt{C'\log N},\sqrt{C'\log N}]$, aborting outside with
probability $o(1)$ for large $C'$. The density is at least inverse
polynomial there, so bisection needs the same order of guard bits
and the integrated Taylor expansion to degree $O(p+\log N)$.

If the larger row count is unspecified, try all integers $m<n\le BN$
for a fixed integer $B>\beta$, capping each trial at its polynomial
time bound. Accept only after checking the change of signs and
a margin of $k/8$ on $\widehat A$. The trial with $n/N\to\beta$
succeeds with high probability, and \eqref{eq:precision} protects
any accepted margin.
\end{proof}

\section{Regular capacity from remaining variances}\label{sec:regular}
The proof of Theorem~\ref{th:regular} uses two ways of revealing
a Gaussian matrix. In Brownian time, the conditional mean of a
clipped Lipschitz output is a continuous martingale. Its endpoint
forces the variance bounds on every remaining interval. Conversely,
alternating matrix products construct an approximate signing that
Theorem~\ref{th:repair} turns into a feasible one.

\subsection{The obstruction above the threshold}
For a normalized design $A$ and a point $x\in\R^N$ write
\[
 \mathcal Q(A,x)=\min_{\sigma\in\{\pm1\}^N}
 \left(\frac{\|x-\sigma\|}{\sqrt N}
       +\frac{\|(A\sigma)_-\|_1}{M}\right).
\]

\begin{lemma}[Matrix martingale endpoint]\label{lem:endpoint}
Let $M/N\to a>0$. Let $W$ be standard $M$-by-$N$ matrix Brownian
motion and $X_s\in[-1,1]^N$ a continuous martingale in the same
filtration with $dX_s=V_s\,dW_s$, flattening the matrix noise.
Set $\Gamma_s=\int_0^s V_vV_v^\top\,dv$. If
\[
 \|\Gamma_1\|_{\op}/N=o_{\mathbb P}(1),\qquad
 \mathcal Q(W_1/\sqrt N,X_1)=o_{\mathbb P}(1),
\]
then $\testR(a)$ holds.
\end{lemma}

Appendix~\ref{sec:joint} bounds the drift and the reduction in row
variance together on each time interval. Appendix~\ref{sec:revpath}
then passes to the limiting empirical laws and projects the terminal
correction onto a single Brownian path.

\begin{proposition}[Uniform separation]\label{prop:separation}
If $\testR(a)$ fails, there are $b,\lambda,c>0$ such that for all
large $N$ with $|M/N-a|\le\lambda$, every $L$-Lipschitz map $F$
of the raw standard Gaussian matrix $G$ satisfies
\begin{equation}\label{eq:uniformsep}
 \Pr\{\mathcal Q(G/\sqrt N,F(G))\le 2b\}
     \le 2\exp\{-cN/(1+L^2)\}.
\end{equation}
The same bound holds with independent auxiliary randomness if the
Lipschitz bound holds for each fixed realization.
\end{proposition}
\begin{proof}
We first claim that some $b,\lambda>0$ give a lower bound of $4b$
on the mean cost for all large $N$ with $|M/N-a|\le\lambda$ and
$L\le\lambda\sqrt N$. If this fails, take $b,\lambda\downarrow0$
and choose a sequence of increasing dimensions with $L_N=o(\sqrt N)$,
$M/N\to a$ and mean cost tending to zero. Project $F$ onto the
cube coordinatewise to obtain $f$. This can only shorten the distance
to each signing. Set $G=W_1$ and consider the martingale
$X_s=\E[f(W_1)\mid W_{\le s}]$. Its integrand is the Jacobian
of the heat extension at $W_s$ for $s<1$. Gaussian averaging
preserves the Lipschitz bound. Integrating the squared bound gives
$\|\Gamma_1\|_{\op}\le L_N^2$ by $L^2$ convergence at time one. Markov's inequality gives the other hypothesis of
Lemma~\ref{lem:endpoint}, a contradiction.

Decrease $\lambda$ to at most $a/2$. Each signing's cost is
$(L/\sqrt N+1/\sqrt M)$-Lipschitz in Frobenius norm, by
$\|\sigma\|=\sqrt N$. The minimum has the same bound.
Gaussian concentration about the mean \cite[Proposition~5.34]{Vershynin} gives \eqref{eq:uniformsep}
for $L\le\lambda\sqrt N$. For larger $L$, taking
$c\le\lambda^2\log 2$ makes the right side at least one.
Condition on the independent randomness and integrate. The constants
are uniform over deterministic maps and use no moment normalization.
\end{proof}

Taking both thresholds in Theorem~\ref{th:main} equal to $b$
and absorbing the prefactor for each fixed $L$ proves its exponential
obstruction at every $a>\aR$. In particular $\areg\le\aR$.

\subsection{Initialization and repair below the threshold}
\begin{lemma}[Fixed-accuracy initialization]\label{lem:initialization}
Let $H=G/\sqrt n$ for an $m\times n$ standard Gaussian matrix
with $m/n\to a>0$. Suppose $\testR(a)$ holds. Fix $\eta,\zeta>0$ and
an integer $k>\eta^{-2}$. A randomized polynomial-time procedure
using at most $k$ products with $H$ and $k$ with $H^\top$ returns a signing $s$ with
\[
             \|(Hs)_-\|\le\eta\sqrt n,\qquad
             \|s-F_n\|\le\zeta\sqrt n
\]
with high probability. Here $F_n$ is a function of $G$ and
independent auxiliary Gaussians with $\E\|F_n\|^2=n$ and Lipschitz
constant bounded independently of $n$. For each fixed load and accuracy the scalar updates can be
specified by finitely many rational parameters.
\end{lemma}

Appendix~\ref{sec:alternating} proves the lemma. On the column
side it uses only the Gaussian coupling of Lemma~\ref{lem:coupling},
which follows from \eqref{eq:fp}. On the row side the algorithm
chooses each direction before the next forward observation.
Equation~\eqref{eq:initlag} bounds the cost of this one-step delay.

\begin{proof}[Conclusion of Theorem~\ref{th:regular}]
Fix $0<\alpha<\aR$ and choose a rational intermediate load
$\alpha<\beta<\aR$. By \eqref{eq:identify},
Lemma~\ref{lem:initialization} applies at $\beta$. In
Theorem~\ref{th:repair}, augment the matrix to $n=\lfloor\beta N\rfloor$
rows. The shift and the resulting positive margin depend only on
$\alpha,\beta$.
Given approximation tolerance $\gamma>0$, choose $\zeta,\theta>0$
with $\zeta+2\sqrt\theta<\gamma$. Require the repair to change
at most $\theta N$ signs, shrinking its internal box parameter if
necessary. Then choose the deficit tolerance $\eta$ sufficiently
small and the product count $k>\eta^{-2}$.

Apply the initialization to $H=\Pi O^\top\bar A$.
Conditionally on the permutation, the transformation of the
raw Gaussian input, including the fresh rows, is orthogonal.
Composing the witness with this transformation preserves its
Lipschitz bound and its expected squared norm $N$. Use independent
solver randomness. On the exact rotated input the permutation is
independent of both the input and the solver randomness, as required
for \eqref{eq:rotation}. The guard-bit coupling in
Theorem~\ref{th:repair} gives the same rounded input answers with
probability $1-o(1)$. Together with the auxiliary coupling in
Lemma~\ref{lem:initialization} this places the repaired signing
within $(\zeta+2\sqrt\theta)\sqrt N$ of the witness on a single
event of high probability. On a permutation-key tie use a fixed
permutation for the witness, with the solver allowed to fail.
This proves $\areg\ge\aR$ and the fixed positive margin assertion.
At $a=\aR$ we have scalar feasibility and initialization to any
fixed accuracy. The repair above uses strict load slack.
\end{proof}

\section{Approximating column laws by martingales}\label{sec:compact}
\label{sec:optcouple}
The column laws in \eqref{eq:fp} are closed under weak limits and
mixtures. To construct the Gaussian coupling used in initialization,
we need more than matching marginals \cite{BS} or realizing the
forward equation \cite[Theorem~2.5]{Trevisan}. The approximating
martingales must end at signs, gain second moment at unit rate and
retain the affinity up to a vanishing loss.

For a law $\pi$ with finite second moment let $F_\pi^{-1}$ be its
increasing quantile. Its largest covariance with a standard normal is
$\Gamma(\pi)=\E[G F_\pi^{-1}(\Phi(G))]$. We use the same notation for
conditional laws.\label{sec:transport}

\begin{lemma}\label{lem:approx}
For \eqref{eq:fp} with $\mu_0=\delta_0$, $r_*=1$, there are
martingales $X^j_t=\int_0^t w_s^j\,dW_s^j$ with endpoints in
$\{-1,1\}$, $\E(w_t^j)^2=1$ almost everywhere and
$h_j(t)=\E w_t^j\ge0$ such that
\[
 \|(h-h_j)_+\|_{L^2[0,1]}\longrightarrow0,\qquad
 \mathcal L(X_t^j)\Rightarrow\mu_t\quad(0\le t\le1).
\]
Independent initial seeds are allowed.
\end{lemma}

\begin{proof}
\emph{Smoothing the laws.}
The rate can be singular with respect to $\mu$, so we first smooth
\eqref{eq:fp} in space. We allow general $r_*>0$ for the application
in Appendix~\ref{sec:lift}.
For $0<e<1$, convolve both measures with a smooth probability kernel
supported on $[-e,e]$. Mix the convolved $\mu$ with a fraction $e$
of a fixed smooth probability density supported on $[-1-2e,1+2e]$
and strictly positive on $[-1-e,1+e]$.
Multiply the convolved $K$ by $1-e$. Denote the new families by
$\bar\mu,\bar K$. They satisfy the same weak equation, have rate
mass $1-e$ and affinity at least $(1-e)h$, by Cauchy--Schwarz
under convolution and mixing. The time variable is unchanged.

\paragraph{Realizing the smoothed laws.}\label{par:realize}
Extend the local variance $a(t,x)=r_*(d\bar K_t/d\bar\mu_t)(x)$
by zero off the smoothed rate support. On this support the
added density is bounded below.
Thus $a$ is measurable in time and smooth in space with uniformly
bounded spatial derivatives for fixed $e$. Its square root is
uniformly Lipschitz by $|a_x|^2\le2\|a_{xx}\|_\infty a$.
The SDE $dZ=\sqrt{a(t,Z)}\,dW$ with initial law $\bar\mu_0$
has a unique strong solution. It stays in $[-1-2e,1+2e]$
because the outer endpoints are absorbing.

To prove uniqueness for the forward equation, approximate $a$ by its
time averages $a_m$ on dyadic intervals. The spatial profiles are
equicontinuous on a common compact set. Approximation by simple
functions therefore gives convergence in the time integral of the
uniform norm. The argument works on a circle as well. Solve the
backward equation for $a_m+\lambda$, $\lambda>0$,
block by block with smooth terminal test $f$. Differentiating twice
gives drift $\partial_x a_m$ and potential $\partial_{xx}a_m/2$
for the second derivative. The maximum principle bounds it by
$\|f''\|_\infty\exp(\|a_{xx}\|_\infty/2)$ on any interval of length
at most one, independently of $m,\lambda$. Testing two forward
solutions with this function bounds their difference against $f$ by
a constant times $\lambda+\int\|a_m-a\|_\infty dt$. The bound tends
to zero. Hence $Z$ has laws $\bar\mu_t$.

\paragraph{Restoring the terminal sign and unit variance rate.}
Now take $\mu_0=\delta_0$, $r_*=1$. Write $Z^e=Z$ and
$w^e=\sqrt{a(t,Z^e_t)}$. Then $\E(Z^e_0)^2=o(1)$,
$\E(w^e_t)^2=1-e$ and $\E w^e_t\ge(1-e)h(t)$.
Since $\E(Z_1^e)^2\to1$, rounding
$Z_1^e$ to a sign has vanishing mean square error by boundedness.
By the martingale property at time zero, the conditional bias of
this sign given the seed tends to zero in mean absolute value.
For each seed, flip the more likely sign on a set of conditional
probability equal to half the absolute bias. A conditional quantile
of $W_1$ within that sign selects such a set, since conditioning
on an event of positive probability preserves atomlessness.
Rational cutoffs make the choice measurable. The change in the
terminal value is still $o(1)$ in $L^2$.

Take the martingale of the new sign conditional on the seed and
the Brownian past. It starts at zero and by the isometry its
integrand differs from $w^e$ by $o(1)$ in $L^2(dt\,d\Pr)$.
To make the variance derivative positive almost everywhere, use
an independent seed to select the martingale of
$\operatorname{sign}(W_1)$ with a probability tending to zero.
Gaussian conditioning shows that its coefficient is strictly
positive for $t<1$. For the resulting integrand $w$ define the clock
$\tau(t)=\int_0^t\E w_s^2\,ds$.
Then $\tau(1)=1$ and $\tau'\to1$ in $L^1$. Use
$\int_0^t\sqrt{\tau'(s)}dW_s$ as the Brownian motion at time $\tau(t)$.
The filtration is unchanged under this deterministic invertible
time change. The absolute mean speed there is
$|\E w_t|/\sqrt{\tau'(t)}$. It approximates $h$ from below in
$L^2$ as claimed. To see this, for bounded $h$ the functions
$h(\tau(t))\sqrt{\tau'(t)}$ converge to $h(t)$ in $L^2$. First check
continuous $h$ using uniform convergence of $\tau$ and
$\|\sqrt{\tau'}-1\|_2\to0$, then approximate, since the substitution
is an isometry. The positive-part norm now gives the assertion.
A deterministic sign change of the driving Brownian differential
can orient the mean speed nonnegatively at every time.

The smoothed laws converge weakly at every time. By conditional
expectation the terminal correction changes each earlier state by
$o(1)$ in $L^2$. The time change costs at most
$\|\tau-\mathrm{id}\|_\infty^{1/2}$ in $L^2$ since the new variance
rate is one. This proves marginal convergence.
\end{proof}

\paragraph{A bound at the terminal time.}
For a column pair $X=(\mu,K)$ starting at zero write $c_X=h^2$.
Let $H_{\rm bin}(p)=-p\log p-(1-p)\log(1-p)$ with continuous
endpoint values. Put $H(y)=2H_{\rm bin}((1+y)/2)$. For every
admissible column pair, Cauchy--Schwarz and \eqref{eq:fp} give
\begin{equation}\label{eq:shapetail}
 \int_s^1\frac{c_X(t)}{1-t}\,dt
 \le\int_s^1\int\frac{dK_t(y)}{1-y^2}\,dt
 =\int H(y)\,d\mu_s(y)\le 2H_{\rm bin}((1-s)/2).
\end{equation}
Indeed $\int(1-y^2)d\mu_t=1-t$. For the equality approximate
$H''=-2/(1-y^2)$ by $-2/(1-y^2+\epsilon)$ with value and slope at
zero fixed. The primitives converge uniformly, since the second
integration supplies the factor $1-|y|$ at the endpoints. Use
monotone convergence and the terminal sign law. The last bound
uses Jensen's inequality and $1-|y|\le1-y^2$.
In particular $\int_s^1 c_X=o(1-s)$ uniformly in the column law.

For the covariance problem in martingale transport \cite{BBHK,HT},
take $X\sim\mu_s$ and $w\in[s,t]$.

\begin{lemma}[Conditional Gaussian coupling]\label{lem:coupling}
For $0\le s<t\le1$, there is a martingale transition from
$\mu_s$ to $\mu_t$ of the form $X\mapsto f_X(G)$ with $G$
standard normal independent of $X$ and $f_X$ nondecreasing.
Its covariance satisfies $g=\E G f_X(G)\ge\sqrt C$ for
$C=\int_s^t h^2$. If equality holds, every intermediate law
is the conditional heat martingale of $f_X$ at relative time
$u(w)=C^{-1}\int_s^w h^2$. In particular
\begin{equation}\label{eq:conditionalcov}
 w=F(u(w)),\qquad
 F(u)=s+\sum_{k\ge1}\E f_{X,k}^2 u^k ,
\end{equation}
where $f_{X,k}$ are orthonormal Hermite coefficients.
\end{lemma}

\begin{proof}
In Lemma~\ref{lem:approx} integrate $h_j$ against $W^j$ on $[s,t]$
and divide by its $L^2[s,t]$ norm, using a normalized constant if
the norm is zero. The resulting normal $G_j$ is independent of
$X_s^j$ and has covariance $\|h_j\|_{L^2[s,t]}$ with $X_t^j$.
The states are bounded, so a joint subsequential limit preserves
independence, the martingale condition and the covariance. The
increasing conditional quantile of the final state gives
$g\ge\sqrt C$. Rational cutoffs make the quantile measurable.
In fact $g>0$. The second moment increases, so the conditional
quantile is nonconstant with positive probability. A nonconstant
increasing quantile has positive covariance with its argument.

Suppose $g^2=C$. The limiting last state equals $f_X(G)$ almost
surely by uniqueness of increasing rearrangement from an atomless
law. Also $h_j\to h$ in $L^2[s,t]$ by the one-sided approximation
and convergence of norms. Approximate $f_X(G)$ in $L^2$ by bounded
continuous $k(X,G)$. The squared errors for
$X_t^j-k(X_s^j,G_j)$ converge to the same error. Project onto the
past at $w$. For $k$ this integrates out an independent Gaussian
of variance $1-\int_s^w h_j^2/\int_s^t h_j^2\to1-u(w)$.
The projected laws therefore converge to the heat martingale
laws, first for $k$, then for $f_X$ by contraction. To compute
the second moment, take two copies of the terminal normal with
the same past and independent future increments. Their correlation
is $u(w)$. Conditional on $X$, the expected product of the two
terminal values is $\sum_{k\ge0} f_{X,k}^2 u(w)^k$ by Hermite
orthogonality. Since $f_{X,0}=X$ and $\E X^2=s$, averaging gives
\eqref{eq:conditionalcov}.
\end{proof}

\section{The scalar comparison and the first tight interval}\label{sec:cumulative}
We now ask when an optimizer of \eqref{eq:carry} switches from
initialization to rounding. We first relate the remaining variances
to a scalar control problem with a time change. The equality cases
for the columns and rows then determine the first time the variance
constraint becomes tight.

\subsection{The scalar control problem of Huang, Sellke and Sun}
We use the Ising controls of Huang, Sellke and Sun (HSS)
\cite[Definitions~1.3--1.4]{HSS}. This section derives the variance
constraints from zero expected deficit in the limit.
Section~\ref{sec:hssinit} constructs controls for the converse.
At trial load $a>0$ let $X$ represent one signing coordinate and
$Y$ one margin. Use standard Brownian motions $W,B$ with independent
initial seeds. Take deterministic nondecreasing absolutely continuous
$p:[0,1]\to[0,1]$ with $p(1)=1$ and put $q(t)=tp(t)\le t$.
On the column space take
\[
  X_t=\int_0^t w_s\,dW_s,\quad \E w_t^2=1,\quad
  X_1\in\{-1,1\}\quad\text{a.s.},\quad h(t)=|\E w_t|.
\]
On the row space take
\begin{align}
 Y_t&=\int_0^t\sqrt{p'(s)}\,b_s\,ds+
            \int_0^t\sqrt{q'(s)}\,\sigma_s\,dB_s,\qquad
            \sigma_t\ge0,\label{eq:hssrow}\\
 \E b_t^2+\frac{q'(t)}{p(t)}\E(\sigma_t-1)^2
        &\le h(t)^2/a .\label{eq:hssbud}
\end{align}
On $\{p=0\}$ both derivatives vanish almost everywhere, so take
$b=0$, $\sigma=1$ there and assign zero volatility cost.
In \eqref{eq:hssrow} the first integral adds drift and the second
controls the response to Gaussian noise. The two terms on the left
of \eqref{eq:hssbud} charge for drift and for changing the volatility
from one. Both draw on the squared mean column speed $h(t)^2$.

The controls are progressively measurable in their respective
Brownian filtrations enlarged by the initial seeds. On null time
sets take $w=1,b=0,\sigma=1$. Write $d(a)=\inf\E(Y_1)_-$
over these controls. Taking the closure in $2$-Wasserstein distance
(the least root mean square difference over couplings) preserves
this infimum since $y\mapsto y_-$ is $1$-Lipschitz.

\paragraph{Zero values of the clock.}
The infimum is unchanged if $p$ is required to be positive. Indeed
set $p_\epsilon=(p+\epsilon)/(1+\epsilon)$,
$q_\epsilon=t p_\epsilon$ and keep the controls. For $p>0$,
\[
 \frac{q_\epsilon'}{p_\epsilon}=1+\frac{t p'}{p+\epsilon}
        \le\frac{q'}p .
\]
On $\{p=0\}$ the convention above gives zero cost. For the drift,
$p_\epsilon'=p'/(1+\epsilon)$ and
$\int\sqrt{p'}\,\|b_t\|_2\,dt<\infty$. Also
$q_\epsilon'\le q'+1$ and $\int(1+q')\E\sigma_t^2dt<\infty$,
since $q'/p\ge1$ and $q'/p\ge q'$ where $p>0$.
Dominated convergence and isometry give $L^2$ convergence of the
terminal values.

\paragraph{Projection to remaining variances.}
Use $t$ as the column clock in Lemma~\ref{lem:clockproject}, with
drift $\sqrt{p'}\,b$ and diffusion $\sqrt{q'}\,\sigma$.
The projection cost is at most the left side of \eqref{eq:hssbud}.
Since the column martingale ends at a sign, it stays in the box.
It induces \eqref{eq:fp} with affinity at least $|\E w_t|$.
The projected correction therefore satisfies both quadratic bounds
in \eqref{eq:terminal}. Conditional Jensen bounds its mean deficit by
the original one. For $d(a)=0$, take a sequence of controls with
mean deficit tending to zero. The compactness argument of
Section~\ref{sec:problem} gives
\begin{equation}\label{eq:scalarnecessary}
                    d(a)=0\quad\Longrightarrow\quad\testR(a).
\end{equation}

\subsection{Choice of an optimizer}
\paragraph{Projecting the row volatility onto $[0,1]$.}
We need the following observation here and in
Appendix~\ref{sec:lower}. Consider a
square-integrable row with initial value $V$, drift $b_t$ and
possibly signed volatility $\sigma_t$. Both coefficients may
carry deterministic time weights as in \eqref{eq:hssrow}.
Retain any part $\mathcal G_0$ of the initial information. With an
independent Brownian motion $B'$ put
\[
 d\widetilde B_t=k_t\,dB_t+\sqrt{1-k_t^2}\,dB'_t,\qquad
 k_t\sigma_t=\min(1,|\sigma_t|),\quad k_t=0\ \text{if }\sigma_t=0 .
\]
This is Brownian in the enlarged filtration. Project the terminal
value onto $\mathcal G_1$, where $\mathcal G_t$ is generated by
$\mathcal G_0$ and $\widetilde B$ through $t$. Its initial term
is $\E[V\mid\mathcal G_0]$, its drift coefficient is the projection
of $b_t$, and its volatility coefficient satisfies
\begin{equation}\label{eq:volclip}
 \widetilde\sigma_t=\E[\min(1,|\sigma_t|)\mid\mathcal G_t],
 \qquad
 \E(1-\widetilde\sigma_t)^2
 \le\E(1-|\sigma_t|)_+^2\le\E(1-\sigma_t)^2 .
\end{equation}
The deterministic weights stay unchanged. For the drift, use the
independence of future increments of $\widetilde B$ from the current
filtration. For the martingale, test against stochastic integrals
in the smaller filtration and apply Brownian representation.
Jensen's inequality gives the cost bound and prevents any increase
in the expected negative part. The last inequality is strict
whenever $\sigma_t$ lies outside $[0,1]$ with positive probability.

Among the maximizers of the load, first maximize $\int_0^1 c$ and
then minimize $\int_0^1 b$. Joint concavity of the affinity allows
us to symmetrize the column laws and rates by reflection. The row
volatility $1+v$ must lie in $[0,1]$. Otherwise \eqref{eq:volclip}
with trivial initial information would preserve feasibility and
strictly reduce $\int b$. We identify the new Brownian filtration
with the canonical one.

We have $x>0$, since $x=0$ would force $Y_1=0$, $v=-1$ and
$a(1-t)\le\int_t^1 c$, contradicting \eqref{eq:shapetail} near one.

\subsection{Monotonicity on intervals with slack}
On $[s,t]\subseteq[0,1]$ with $s<t$ and $\min_{[s,t]}L>0$ we
can perturb either control. Optimality then implies, up to null sets,
\begin{equation}\label{eq:localdirections}
       c\text{ is nonincreasing and }b\text{ is nondecreasing on }[s,t].
\end{equation}

\paragraph{Columns.}
Apply Lemma~\ref{lem:coupling} on $[s,t]$ with $C=\int_s^t c$.
We show that the covariance bound $g\ge\sqrt C$ is tight.

For $C>0$ write $u(w)=C^{-1}\int_s^w h^2$ as in the lemma.
For $C=0$ take $u(w)=(w-s)/(t-s)$. Consider the conditional
expectation of $f_X(W_1)$ given $X$ and an independent Brownian
path through $u(w)$. Its second moment is $T_1(w)=F(u(w))$
and its mean speed in $w$ is $g\sqrt{u'}$. These assertions
follow by Gaussian replication and the first Hermite coefficient.
The second moment is absolutely continuous by monotone substitution
in the Hermite series, including its endpoint by monotone convergence.
This path has the prescribed laws at both ends of the interval.
Mix its laws and variance rates with the old ones in
proportions $\theta,1-\theta$ and change time by
$T_\theta(w)=(1-\theta)w+\theta T_1(w)$.
The inverse is Lipschitz. The column equation is preserved
and the new affinity satisfies
\begin{equation}\label{eq:mixtimecarry}
 \widetilde h(T_\theta(w))\sqrt{T_\theta'(w)}
          \ge(1-\theta)h(w)+\theta g\sqrt{u'(w)} .
\end{equation}
Indeed, affinity is jointly concave and bounds the mean speed
from above by conditional Cauchy--Schwarz. The factor on the left
accounts for the derivative of the time change.

For $g>\sqrt C$ the integral of the new squared affinity
on $[s,t]$ is strictly larger than $C$, also when $C=0$.
At any intermediate point its remaining integral to $t$
decreases by at most $O(\theta)$ since $h\le1$,
$\|T_\theta-\mathrm{id}\|_\infty\le\theta$ and the integrand
on the right in \eqref{eq:mixtimecarry} dominates
$(1-\theta)h$. Hence the old row data still work by the
uniform positive slack on $[s,t]$, contradicting the secondary
maximum. We conclude $C=g^2>0$.

Lemma~\ref{lem:coupling} now gives $u=F^{-1}$. The function
$F$ is strictly increasing and convex. Hence $u$ is concave
and $c=C u'$ is nonincreasing.

\paragraph{Rows.}
To remove the Brownian bridge on $[s,t]$, project $Y_1$ onto
the past through $s$, the increment $Z_t-Z_s$ and all increments
after $t$. The projection preserves nonnegativity. Before $s$ the
martingale is unchanged. After $t$ the new integrand is the
conditional average of $v$ over the bridge. Its squared norm can
only decrease at each time, first for simple integrands and then
by isometry. On $[s,t]$ the integrated cost can only decrease
because the projection retains $Z_t-Z_s$. The decrease equals
$a$ times the mean squared error of projecting $Y_t$ onto the
past through $s$ and the increment $Z_t-Z_s$. Suppose the cost
decreased strictly. A small convex
mixture of the two terminal values would remain feasible, by
uniform slack on $[s,t]$ and convexity elsewhere. This would
contradict our choice of minimum row cost. Thus $Y_t$ depends
only on the past through $s$ and the increment. Conditional on
that past, expand $Y_t-Z_t$ in Hermite polynomials of $(Z_t-Z_s)/\sqrt{t-s}$.
By replication $\E(Y_w-Z_w)^2$ has a series with nonnegative
coefficients in $(w-s)/(t-s)$. Its derivative $b(w)/a$ is
therefore nondecreasing. This proves \eqref{eq:localdirections}.

\paragraph{A single transition.}
On each component of the positive set of $L$, the derivative
$L'=b-c$ is nondecreasing. Convexity rules out a positive component
with two zero endpoints. Since $L(0)\ge ax^2>0$ and $L(1)=0$,
the positive set is $[0,Q)$ for some $0<Q\le1$.
There $L'$ is at most the slope of the chord to $(Q,0)$ wherever
the derivative exists. Hence $b\le c$ a.e. On $(Q,1)$ the slack
vanishes, so $b=c$ a.e.

Write $f$ for the increasing Gaussian quantile of $\mu_Q$ and
$\Gamma_Q=\Gamma(\mu_Q)=\E G f(G)$. On $[0,t]$ the covariance in
Lemma~\ref{lem:coupling} is $\Gamma(\mu_t)$ since $X_0=0$.
As $t\uparrow Q$ boundedness gives convergence of quantiles in
$L^2$, so $\int_0^Q c=\Gamma_Q^2$. Thus \eqref{eq:conditionalcov}
holds up to $Q$, even though $L(Q)=0$. Here $F$ is the series in
\eqref{eq:conditionalcov} for $s=0,t=Q$.
In particular
\[
        c(Q-)=\Gamma_Q^2/J,\qquad J=F'(1-),
\]
with zero interpreted for infinite $J$. For the rows,
$Y_t$ is a function of $Z_t$ whenever $0<t<Q$. This remains true
at $Q$. The conditional projections onto $Z_t$ converge strongly
to the projection onto $Z_Q$ as $t\uparrow Q$. Gaussian conditioning
gives this convergence for polynomials in finitely many observations.
Density extends it to the full space. Write
$Y_Q=U(Z_Q)$. Conditional expectations up to $Q$ are
given by Gaussian smoothing. Their spatial derivatives are
the volatility, in $[0,1]$ a.e. Thus $U$ has a nondecreasing
$1$-Lipschitz representative by passing to the limit through
such times, using the bounded second moments. It is nonnegative
since $Y_Q=\E_QY_1\ge0$.

With $\Delta(G)=U(\sqrt Q G)-\sqrt QG$ the Hermite formula
for the displacement gives
\begin{equation}\label{eq:carryleft}
  a\E\Delta^2\le\Gamma_Q^2,\qquad
  0<b(Q-)=a\E(\Delta')^2/Q\le \Gamma_Q^2/J .
\end{equation}
Strict positivity follows because $U$ cannot be an affine
function of slope one. Thus $J<\infty$, and $Q<1$ since
the symmetric sign quantile has no Gaussian square-integrable
weak derivative.

For the process after $Q$, condition on $Y_Q$ and the subsequent
increments. This preserves terminal nonnegativity and averages the
volatility, so the cost can only decrease. Rescaling time by $1-Q$
and the row variable by $\sqrt{1-Q}$ gives the continuation from
\eqref{eq:splitinit}. To derive the test on derivatives, it remains
to prove equality in the first inequality of \eqref{eq:carryleft}.

\section{The optimal initialization and its continuation}\label{sec:split}
The previous section located the switch to rounding. We show that
the first inequality in \eqref{eq:carryleft} is tight at an optimum.
This gives the derivative test. We then construct HSS controls from
any feasible split, completing Theorems~\ref{th:carry}
and~\ref{th:split}.

\subsection{Two controls with explicit slack}
For any initial column law of residual energy $r_*>0$, use the
bounded martingale
\begin{equation}\label{eq:colprocess}
                  dX_s=(1-X_s^2)dW_s .
\end{equation}
Endpoint atoms remain fixed. With $R=\E(1-X_s^2)$ and
$D=\E(1-X_s^2)^2$ we have $R'=-D$ and $R^2\le D\le R$.
Consequently $R$ decreases to zero and the time change
$R=r_*(1-u)$ yields \eqref{eq:fp} with
$dK/d\mu=(1-x^2)^2/D$. The affinity is
$R/\sqrt D\ge\sqrt{r_*(1-u)}$.

For a row $Y$ with $Y_s=D_0$ at $0\le s<1$, choose $m<D_0$.
Set $y_t=(Y_t-m)/\sqrt{1-t}$ for $s\le t<1$ and assume $y_s\ge3$.
Use $dY_t=\sigma^+(y_t)\,dB_t$ with
$\sigma^+(y)=\min(1,(y-3)_+)$ and set
$H(y)=(y/4)^2\exp((16-y^2)/2)$.
In logarithmic time the drift of $y$ is $y/2$ and the volatility
vanishes at three, so comparison keeps $y\ge3$. On this range
$H$ is decreasing and convex, dominates $(1-\sigma^+)^2$, and
\[
 \frac{H+yH'/2+H''/2}{H}=-\tfrac12+1/y^2<0 .
\]
Thus $H(y_t)/(1-t)$ is a supermartingale on compact intervals.
In particular the bounded-volatility martingale has terminal
value at least $m$ and satisfies
\begin{equation}\label{eq:protected}
 \E\big[(1-\sigma^+(y_t))^2\mid\mathcal F_s\big]\le
       \frac{1-t}{1-s}\,H(y_s),\qquad s\le t<1 .
\end{equation}

\subsection{Tightness of the initial variance test}
Since $b=c$ after $Q$ and $b\le c$ before it, the total slack
$\int_0^1(c-b)-ax^2$ equals $\Gamma_Q^2-a\E\Delta^2$.
If this slack were positive, we could increase the load by
perturbing both controls from time zero. The column flow
\eqref{eq:colprocess} from $\delta_0$ has affinity at least
$\sqrt{1-t}$. For the row use
\eqref{eq:protected} with $s=m=0$ and $D_0$ so large that
$\sqrt a\,\|1-\sigma_t^+\|_2\le\sqrt{1-t}/4$.

Mix a fraction $\theta$ of the new column laws and rates into the
old ones. On the same Brownian path mix a fraction $2\theta$ of
the new row into the old row. Both terminal constraints persist.
For $0<\theta<1/2$ and $a'=a(1+\theta/2)$ the triangle inequality
and concavity of affinity give
\begin{align*}
 \sqrt{a'}\,\|v^\theta_t\|_2
 &\le \sqrt{1+\theta/2}\,
       \big[(1-2\theta)h(t)+\tfrac12\theta\sqrt{1-t}\big]\\
 &\le(1-\theta)h(t)+\theta\sqrt{1-t}\le h^\theta(t).
\end{align*}
This proves every remaining-interval inequality at $a'$.
The total row cost, including the new mean
$(1-2\theta)x+2\theta D_0$, tends to its old value, while
$\int (h^\theta)^2\ge(1-\theta)^2\int c$. Hence the strict
total inequality also persists for small $\theta$, contradicting
maximality.

Thus $a\E\Delta^2=\Gamma_Q^2$. Substitution in \eqref{eq:carryleft}
gives $J\E(\Delta')^2\le Q\E\Delta^2$. The Gaussian Sobolev
characterization by Hermite coefficients identifies the finite
$J$ with $\E f'(G)^2$.

\subsection{Constructing the HSS controls}\label{sec:hssinit}
Fix a feasible split at load $a$. We construct controls satisfying
\eqref{eq:hssrow}--\eqref{eq:hssbud}. Write $c=\E Gf(G)$.
Then $\Delta'\ge-\sqrt Q$ and $\E\Delta=\E U(\sqrt QG)>0$.
If the latter expectation vanished, $U$ would be identically zero
and the second test would give $J\le Q$. This contradicts the strict
Gaussian Poincar\'e inequality for a nonconstant bounded odd function.
We first realize the laws of $f(G)$ and $U(\sqrt QG)$ with $p(Q)=1$.
For jointly standard normal $G_1,G_2$ of correlation $s$ let
$F(s)=\E[f(G_1)f(G_2)]$. Define
$D(v)=\E[\Delta(G_1)\Delta(G_2)]$ at correlation $v/Q$.
These have power series with nonnegative coefficients by
expansion in orthonormal Hermite polynomials. In particular
$F(0)=0$, $F'(0)=c^2$, $F'(1)=\E f'^2$,
$D(0)=(\E\Delta)^2>0$ and $QD'(Q)=\E(\Delta')^2$.
To obtain the endpoint derivatives, first apply the
Ornstein--Uhlenbeck semigroup, differentiate the Hermite series
and pass to the limit in Gaussian Sobolev space. The logarithmic
derivative $sF'(s)/F(s)$ is increasing. Indeed, its derivative
with respect to $\log s$ is the variance of the exponent under
the normalized series weights. The same argument applies to $D$.

Set $s(t)=F^{-1}(t)$ and choose $p(t)$ on $[0,Q]$ by
\begin{equation}\label{eq:sptime}
             p(t)D(tp(t))=D(Q)s(t).
\end{equation}
To verify the solution on this interval, solve for $q(t)$ from
$qD(q)=tD(Q)s(t)$. Both sides increase from zero to $QD(Q)$.
Thus $0\le q\le Q$ and $p=D(Q)s(t)/D(q)$ is absolutely continuous.
For $t>0$, the exponents $sF'(s)/F(s)$ and $qD'(q)/D(q)$
are bounded above by their respective endpoint values, so
\[
 \frac{ts'(t)}{s(t)}
   \ge\frac{Q}{\E f'^2}\ge
           \frac{\E(\Delta')^2}{\E\Delta^2}
   \ge \frac{qD'(q)}{D(q)} .
\]
Writing $e=qD'(q)/D(q)$ and differentiating \eqref{eq:sptime}
gives $(1+e)tp'/p=ts'/s-e\ge0$. Thus $p$ increases from
$p(0)=0$ to $p(Q)=1$.

On the column space put $L_t=\int_0^t\sqrt{s'(v)}\,dW_v$
and take $X_t=\E[f(L_Q)\mid L_t]$. Its variance is $F(s(t))=t$
by conditional Gaussian replication. Its martingale coefficient
has mean $c\sqrt{s'(t)}$ by the heat extension formula. Thus
$\E w_t^2=1$ and $h^2=c^2s'(t)$. On the row space set
$Z_t=\int_0^t\sqrt{q'(v)}dB_v$ and
$M_t=\E[\Delta(Z_Q/\sqrt Q)\mid Z_t]$. Use
\[
                Y_t=Z_t+p(t)M_t .
\]
Writing $M_t=m(t,Z_t)$ gives $b=\sqrt{p'}M_t$ and
$\sigma=1+p\,\partial_z m\ge0$, since $\Delta'\ge-\sqrt Q$.
Replication gives $\E M_t^2=D(q(t))$, so the isometry gives
$\E(\partial_z m)^2=D'(q(t))$ a.e. The cost in \eqref{eq:hssbud} is
\[
 p'D(q)+p q'D'(q)=D(Q)s'(t)\le h^2/a
\]
by \eqref{eq:sptime} and the first test in \eqref{eq:splitamp}.

Continue with $p=1$ at $t=Q+(1-Q)u$. Brownian increments scale by
$\sqrt{1-Q}$, so the normalized volatility is also the volatility
in the original units. Joining the two column paths gives a pair
satisfying \eqref{eq:fp} with $r_*=1$. Its affinity $\bar h$
dominates the absolute mean speed on the initial interval and equals
the continuation affinity thereafter. For the approximants in
Lemma~\ref{lem:approx}, multiply $b_t$ and $\sigma_t-1$ by
$\min(1,h_j(t)/\bar h(t))$, taking the factor to be one when
$\bar h(t)=0$. This preserves $\sigma_t\ge0$ and enforces
\eqref{eq:hssbud}. The integrated squared change in the two budget
coordinates is at most $a^{-1}\|(\bar h-h_j)_+\|_2^2$.
Cauchy--Schwarz for the drift and isometry for the noise give
convergence of the terminal rows in $L^2$. The limiting margin is
nonnegative, so $d(a)=0$.

\begin{proof}[Conclusion of Theorems~\ref{th:carry} and~\ref{th:split}]
The optimizer of \eqref{eq:carry} has the stated slack structure
and gives a split with the first test tight. Conversely any feasible
split at $a$ gives $d(a)=0$ by the preceding construction, hence
$\testR(a)$ by \eqref{eq:scalarnecessary}. Both maxima therefore
equal $\aR=\areg$ by Theorem~\ref{th:regular}.
\end{proof}

\begin{corollary}[Zero set of the scalar deficit]\label{cor:zero}
For $a>0$,
\[
 d(a)=0\quad\Longleftrightarrow\quad\testR(a)
          \quad\Longleftrightarrow\quad a\le\areg .
\]
In particular $d(a)>0$ implies the exponential obstruction
\eqref{eq:uniformsep}.
\end{corollary}
\begin{proof}
The optimal split gives $d(\aR)=0$. The same controls remain
admissible at all smaller loads by \eqref{eq:hssbud}. Use
\eqref{eq:scalarnecessary} and \eqref{eq:identify} for the reverse
implication.
\end{proof}

\section{A deterministic algorithm below capacity}\label{sec:construction}
An optimal split specifies the initial laws before the algorithm
sees the input. AMP approximates these laws, the LP raises the lowest
margins, and spectral rounding completes the signing. All three steps
use the same matrix at load $\alpha$.
\begin{center}
\begin{minipage}{0.96\linewidth}
\hrule\smallskip
\textbf{Algorithm 1.}\quad Search at a fixed $\alpha<\areg$\par
\begin{enumerate}
\setlength{\itemsep}{2pt}
\item Raise the margin profile, interpolate both profiles and tabulate
the controls of Appendix~\ref{sec:lift}.
\item Run \eqref{eq:amp} to fixed depth and let $x$ solve \eqref{eq:boxrepair}.
\item Protect small margins and freeze coordinates near signs. Choose
$v$ by the signed tests with $x^\top v=0$ and $\|v\|^2=N$.
Update $x\gets x+v/N$.
\item At sufficiently small $1-\|x\|^2/N$, apply Lemma~\ref{lem:tail}
and check all margins.
\end{enumerate}
\hrule
\end{minipage}
\end{center}
\subsection{The AMP recursion}\label{sec:amp}
AMP originated in compressed sensing \cite{DMM}. Fixed-depth state
evolution for Gaussian matrices \cite{BM,JM} extends to nonseparable
maps \cite{BMN} and to non-Gaussian inputs \cite{BLM,CL}. Here the
entries of the rectangular matrix are independent and may have
different laws. We use the result of Wang, Zhong and Fan \cite{WZF}.

At AMP load $a=\alpha$, assume Lipschitz $f,U$ pass
\eqref{eq:splitamp} strictly, $\inf U>0$ and $x\mapsto U(x)-x$ is nonconstant.
Put $\rho=\sqrt Q$, $E_\Delta=\E\Delta(G)^2$,
$J_f=J$ and $D_S=\E\Delta'(G)^2/Q$. Define
\[
  g(y)=\Delta(y/\rho)/c,\qquad
  d^2=1-a E_\Delta/c^2,\qquad
  b_{\rm AMP}=a\,\E g'(\rho G).
\]
Here $d>0$. Let $h$ be the deterministic vector of $N$ standard
normal midpoint quantiles. Set $u^1=\sqrt{E_\Delta}\,\one/c$
and $v^0=0$. For $j\ge1$ use
\begin{align}
 z^j&=A^\top u^j-b_{\rm AMP} v^{j-1},&
 v^j&=f(z^j+d h),\notag\\
 y^j&=A v^j-c u^j,& u^{j+1}&=g(y^j).\label{eq:amp}
\end{align}
Apply functions coordinatewise. At fixed depth the empirical laws
of both histories converge in quadratic Wasserstein distance to the
scalar laws below \cite[Theorem 2.21, (2.14) and (D.1)--(D.2)]{WZF}.
Capitals denote scalar counterparts and $1{:}j$ the first $j$ iterates.
Set $U^1=\sqrt{E_\Delta}/c$ and $H\sim N(0,1)$.
The $Z^j$ are jointly centered Gaussian,
independent of $H$, with $\E Z^j Z^k=a\E U^j U^k$.
Put $V^j=f(Z^j+dH)$. The $Y^j$ are jointly centered Gaussian with
$\E Y^jY^k=\E V^jV^k$. Set $U^{j+1}=g(Y^j)$.
Inductively $\Var Z^j=1-d^2$ and $\Var Y^j=Q$. Hence the mean
derivatives are $\E f'(Z^j+dH)=\E G f(G)=c$ and
$\E g'(Y^j)=b_{\rm AMP}/a$, giving \eqref{eq:amp}.

For \cite[Definition 2.18 and Theorem 2.21]{WZF}, constant variances
give decorrelation. Subgaussian tails give the moment bounds and,
by summability, an eventual almost sure operator norm bound.
Initial moments converge to those of constant and normal laws,
both with dense polynomials in $L^2$. The updates are Lipschitz.
For nonsingularity start with $U^1\ne0$. Given $H$, a nonsingular
$Z^{1:j}$ has full support. Varying one coordinate at a time shows
that the nonconstant $f$ gives a positive definite Gram matrix for
$V^{1:j}$. Repeat with $Y^{1:j}$ and $g$, retaining the constant $U^1$.

For standard normals $G,G'$ of correlation $r$, Hermite expansion
and $1-r^k\le k(1-r)$ give $\E(F(G)-F(G'))^2\le2(1-r)\E F'(G)^2$
for Lipschitz $F$. Apply this to $f$ and to $g(\rho\,\cdot)$.
For $j\ge2$ the common $dH$ cancels and state evolution gives
\[
\begin{aligned}
 \E(Y^{j+1}-Y^j)^2
 &=\E(V^{j+1}-V^j)^2\le J_f\E(Z^{j+1}-Z^j)^2\\
 &=aJ_f\E(U^{j+1}-U^j)^2
 \le \frac{aJ_fD_S}{c^2}\E(Y^j-Y^{j-1})^2 .
\end{aligned}
\]
Since $aJ_fD_S\le aE_\Delta<c^2$, the differences contract.
Thus $Av^j=y^j+c\,g(y^{j-1})$ approaches $U(y^j)=y^j+c\,g(y^j)$
in normalized norm as $N\to\infty$ and then $j\to\infty$.
The limiting laws of $v^j,Av^j$ are those of $f(G),U(\rho G)$.

\paragraph{Raising the minimum margin.}
Choose rational thresholds $0<k_1<k_0<\inf U$. By taking the
fixed depth large enough, we can make $\|(k_0\one-Av^j)_+\|_2/\sqrt N$
arbitrarily small with high probability. For any sufficiently small
fixed $\theta$, the LP \eqref{eq:boxrepair} then gives
$Ax\ge k_1\one$ and $\|x-v^j\|_2/\sqrt N\le2\theta+o(1)$.
The operator norm bound controls the change in the margins, so both
laws meet any prescribed transport tolerance.

For piecewise linear profiles, integration by parts expresses the
moments in terms of $\phi,\Phi$ at the knots. Use the bisection in
Theorem~\ref{th:repair} for the $O(\sqrt{\log N})$ quantiles.
At fixed depth the Lipschitz bounds and \eqref{eq:precision} ensure
that $o(1)$ errors in the coefficients, including the substitution of
$M/N$ for $a$, produce $o(1)$ errors in normalized norm. Clipping
to the cube before the LP preserves the tolerance.

\subsection{Spectral rounding}
Each update decreases residual energy by $N^{-2}$. For bounded
speeds $w_j\ge0$ with $\sum_j w_j^2=N$ and $\sigma_i\in[0,1]$ we
require $N^{-1}\sum_i(1-\sigma_i)^2<(N^{-1}\sum_j w_j)^2$
with fixed slack. The left side is the empirical row average times
$M/N$, the load factor in \eqref{eq:capacity}.
Appendix~\ref{sec:det} extends Lemma~\ref{lem:columncost} to signed
weights and selects one direction matching all prescribed tests.

\begin{proposition}[Implementation of a continuation]\label{prop:implement}
Let \eqref{eq:capacity} hold at $a_1>\alpha$ with $r_*>0$ and
$\nu_0$ supported on $[y_{\min},\infty)$, $y_{\min}>0$.
Assume the initial empirical laws are sufficiently close to the
prescribed laws in quadratic Wasserstein distance. Require also
a uniform positive lower bound on the initial margins. After
dividing row values by $\sqrt{r_*}$, this bound can be any fixed
positive number below $y_{\min}$. At load $\alpha$ a deterministic
polynomial-time rounding procedure followed by Lemma~\ref{lem:tail}
then returns a signing with a fixed positive margin with high probability.
\end{proposition}
Here the empirical laws are those of $x_j$ and $(Ax)_i/\sqrt{r_*}$.
Appendix~\ref{sec:lift} constructs directions whose increments reproduce
the Brownian laws used to design the tables.

\subsection{Choosing the parameters below capacity}

\begin{proof}[Proof of Theorem~\ref{th:alg}]
Take an optimizer at $a=\areg$ and fix $\alpha<a_1<a$.
Keep $Q,f$ fixed and replace $U$ by $U+b$ for small rational $b>0$.
The first test remains strict at $a_1$ by continuity. The second
becomes strict because $\E\Delta>0$ and the shift leaves the
derivative unchanged. Translating the continuation by $b/\sqrt{1-Q}$
preserves its volatility and gives positive margins.

Approximate $f$ in Gaussian Sobolev norm by odd, nondecreasing
piecewise linear functions with rational data in $[-1,1]$.
Extend by constants in the tails, interpolate on a compact interval
using cell averages of the derivative and round knot values
preserving the constraints. Do the same for $U+b$, preserving
slopes in $[0,1]$ and a lower bound $3b/4$. Then $Q,c,J$, both
initial laws in mean squared transport and both tests converge.
For the row derivative use local $L^2$ convergence of the slopes,
continuity of rescaling on compact intervals and the slope bound
in the tails.

Take the tolerance in Proposition~\ref{prop:implement} for the
shifted pair with floor $b/2$ in original units, and approximate
within that tolerance. Both updates are nonconstant since $f$
has positive variance and the row displacement grows in the
negative tail. Section~\ref{sec:amp} gives the required laws and
floor with $k_1=b/2$, $b/2<k_0<3b/4$, small $\theta$ and
sufficiently large fixed depth. Apply Proposition~\ref{prop:implement}.
\end{proof}

\section{A finite Gaussian game with an explicit error bound}
\label{sec:grid}

We approximate the capacity by a game on a finite time grid.
Sampling \eqref{eq:carry} gives an upper bound on any grid.
For a lower bound with explicit error, we interpolate the row and
column processes on different time scales.

Fix a partition $\mathcal P=\{0=t_0<t_1<\dots<t_n=1\}$ with
$d_i=t_i-t_{i-1}$.
On the column side choose a martingale $X_0,\ldots,X_n$ in
$[-1,1]$ with $X_0=0$ and $\E X_i^2=t_i$. Write
\[
    g_i=\E\left[\Gamma\big(\mathcal L(X_i\mid X_{i-1})\big)\right],
             \qquad c_i=g_i^2 .
\]
Here $\Gamma$ is the maximum Gaussian covariance of Section~\ref{sec:transport}.
Only consecutive laws matter, so a Markov chain suffices. We may
reduce any $g_i$ down to zero. Conditional Cauchy--Schwarz gives
$c_i\le d_i$.

For independent standard normals $G_1,\ldots,G_n$ let
$\mathcal F_i=\sigma(G_1,\ldots,G_i)$, $\mathcal F_0$ trivial, and
$Z_i=\sum_{j\le i}\sqrt{d_j}G_j$. For a nonnegative $Y\in L^2(\mathcal F_n)$ put
\[
  P_i=\E[Y-Z_n\mid G_1,\ldots,G_i],\qquad
          e_i=\E(P_i-P_{i-1})^2 .
\]
In particular $P_0=\E Y$. Define $A(\mathcal P)$ as the largest
load $a$ feasible under
\begin{align}
 a\left(P_0^2+\sum_{i=1}^n e_i\right)&\le\sum_{i=1}^n c_i,\notag\\
 a\sum_{i=j}^n e_i&\le\sum_{i=j}^n c_i\qquad(2\le j\le n).
                                              \label{eq:gridgame}
\end{align}
Since $\E(Y-Z_n)^2\ge\E(Z_n)_-^2=1/2$, $A(\mathcal P)\le2$.
Weak compactness of rows at positive loads and compactness of
column vectors below give attainment.

\paragraph{Attainable column vectors.}
Consider joint laws of $(X_{i-1},B_i,X_i)$ with consistent state
marginals, $\E[X_i\mid X_{i-1}]=X_{i-1}$ and $B_i$ standard normal
independent of $X_{i-1}$. These linear constraints are closed.
Tightness and uniform integrability give a compact convex set on
which each coordinate $\E B_iX_i$ is continuous. Conditional
rearrangement maximizes each coordinate. Mixing with the independent
coupling gives every smaller nonnegative value. Hence the attainable
nonnegative vectors form a compact convex lower set.

\begin{theorem}[Time discretization]\label{th:grid}
All partitions give $\alpha_{\rm reg}\le A(\mathcal P)$.
The upper bound decreases weakly under refinement. For $n\ge16$
choose
\begin{equation}\label{eq:gridgeom}
 q=n^{-2/n},\qquad t_i=1-q^i\quad(0\le i<n),\quad t_n=1,
 \qquad b=4\sqrt{\log n}/n .
\end{equation}
Then
\begin{equation}\label{eq:gridbound}
 \boxed{\displaystyle
       \frac{q^4}{(1+\sqrt2\,b)^2}\, A(\mathcal P)
           \ \le\ \alpha_{\rm reg}\ \le\ A(\mathcal P) .}
\end{equation}
Thus the relative error from time discretization is
$O((\log n)/n)$. The computational cost of solving the resulting
optimization problem is treated separately in Appendix~\ref{sec:gridpoly}.
\end{theorem}

\begin{proof}
\emph{Upper bound.}
On each grid cell, apply Lemma~\ref{lem:coupling} to the optimizer
in Theorem~\ref{th:carry}. Joining the resulting transitions preserves
the prescribed column moments and gives $g_i^2\ge\int_{t_{i-1}}^{t_i}h^2$.

Project the terminal row onto the sampled Brownian increments.
Future increments are independent of the past, so $P_i-P_{i-1}$
is the projection of $\int_{t_{i-1}}^{t_i} v_s\,dZ_s$ onto
$\mathcal F_i$. Thus $a e_i\le\int_{t_{i-1}}^{t_i} b(s)\,ds$.
Together with $P_0=x$ this proves \eqref{eq:gridgame}.

For refinement generate fine transitions by conditional quantiles
of fresh normals $B_i$ at their maximal correlations $g_i$.
On a coarse cell the normalized sum $\sum g_iB_i/(\sum g_i^2)^{1/2}$
is independent of the start. Its covariance with the last state is
$(\sum g_i^2)^{1/2}$ by the martingale property. A zero sum needs no
comparison. Rearrange conditionally and project the rows as above.

\paragraph{Interpolation for the lower bound.}
On each cell, use a fresh unit interval of Brownian time to reveal
the increasing conditional column quantile. The resulting heat
martingale has mean speed equal to the maximal $g_i>0$.
Its second moment increases from $t_{i-1}$ to $t_i$ at rate at
least $g_i^2$ by the first Hermite coefficient. Using the second
moment as the clock preserves the integral of the squared mean
speed. The affinity dominates the mean speed, so
\begin{equation}\label{eq:gridinterp}
\int_{t_{i-1}}^{t_i} h(s)^2\,ds\ge c_i .
\end{equation}
Interpolate the row by taking $G_i$ to be the normalized Brownian
increment of $Z$ on its cell and $Y_s=\E_sY$ in the Brownian filtration.
Then $Y_s=Z_s+P_0+\int_0^s v\,dZ$ in continuous time and
$\int_{t_{i-1}}^{t_i}\E v^2=e_i$ by isometry.

\paragraph{Delaying the columns.}
Set $\epsilon=1-q$, $d=q^n=n^{-2}$. Over $[0,\epsilon]$ move
a fraction $\epsilon$ of the columns from zero to signs by the
heat martingale above, then freeze them. The rest wait at zero and
follow \eqref{eq:gridinterp} at $t=\epsilon+qs$. The second moment
is $t$ and on the delayed part the state contains $q\mu_s$ while
the rate is $K_s$. Finally mix a fraction $\epsilon$ of
\eqref{eq:colprocess} from zero into this pair. Concavity gives
affinity at least
$\epsilon\sqrt{1-t}+\one_{\{t>\epsilon\}}q^{3/2}h((t-\epsilon)/q)$.
Squaring and integrating over each delayed cell supplies $q^4 c_i$
in addition to the reserve $\epsilon^2(1-t)$ per unit time.

Run the row $b+\sqrt{1-d}\,Y_s$ at the earlier times $t=(1-d)s$
until $1-d$, using Brownian scaling. Its cell costs are
$(1-d)e_i$. For each $i$ including the last,
\begin{equation}\label{eq:gridlag}
    (1-d)t_i\le\epsilon+q t_{i-1}.
\end{equation}
The right side is $t_i$ for $i<n$ and $1-d$ for $i=n$.
During row cell $i$ the remaining cost through $1-d$ is at most
$a(1-d)\sum_{j\ge i}e_j\le\sum_{j\ge i}c_j$ at the grid load $a$.
All delayed cells $j\ge i$ still lie ahead, so reducing the load
by the factor in \eqref{eq:gridbound} covers this cost.
For the total inequality write $C=\sum c_i$.
The total first-phase cost including the new mean at load $a$
is at most
\[
  a\big(\sqrt{(1-d)\E(Y-Z_n)^2}+b\big)^2
                 \le (\sqrt C+\sqrt a\,b)^2
                 \le (1+\sqrt2\,b)^2 C ,
\]
using $C\ge a/2$. This explains the extra factor in the bound.

\paragraph{Protecting the last interval.}
At $s=1-d$ the row value is at least $b$. Apply
\eqref{eq:protected} with $m=0$. The lower bound
$y_s\ge b/\sqrt d=4\sqrt{\log n}>3$ limits the expected squared
deviation of the volatility from one to $(1-t)H(b/\sqrt d)/d$.
For $n\ge16$,
\[
     2H(b/\sqrt d)/d
       =2 e^8(\log n)n^{-6}
       \le (\log n/n)^2\le\epsilon^2 .
\]
The last inequality uses $1-e^{-2x}\ge x$ for
$0\le x\le1/2$. Since $a\le2$, this bound covers the final cost.
The resulting nonnegative row and column pair satisfies
\eqref{eq:carry} at the reduced load.
Theorem~\ref{th:carry} proves the lower bound.
\end{proof}

\section{A convex formulation of the finite game}
\label{sec:gridconvex}

The constraints in \eqref{eq:gridgame} compare sums of squares over
several cells. We let the column second moments reach their targets
early. This gives an equivalent convex problem in which each cell
has its own norm constraint.

On the grid of Section~\ref{sec:grid} let $\E_i=\E[\,\cdot\mid\mathcal F_i]$. With $P_i=\E_i(Y-Z_n)$ put
\[
    u_1(Y)=\|P_1\|_2,\qquad
    u_i(Y)=\|P_i-P_{i-1}\|_2\quad(2\le i\le n).
\]
Thus $u_1^2$ includes the initial mean cost. Define $\mathcal G_+$
as in Section~\ref{sec:grid} for nonnegative column vectors $g$,
replacing the moment conditions by
\begin{equation}\label{eq:early}
      \tau_i=\E X_i^2\ge t_i\quad(1\le i<n),
                \qquad X_0=0,\quad X_n\in\{-1,1\}.
\end{equation}
With the martingale constraint retained, $\mathcal G_+$ is again compact,
convex and downward closed, with support function
$C_+(w)=\max_{g\in\mathcal G_+}w\cdot g$ for $w\ge0$.

\begin{theorem}[Early column times]\label{th:gridconvex}
For every partition and every $a\ge0$,
\begin{equation}\label{eq:gridconvex}
   a\le A(\mathcal P)
     \quad\Longleftrightarrow\quad
     \exists\,Y\ge0,\ g\in\mathcal G_+:
              \quad \sqrt a\,u_i(Y)\le g_i\quad(1\le i\le n).
\end{equation}
In particular the decision problem at fixed load is convex.
For any nonnegative square-integrable $\xi$ on the Gaussian
grid set $M_i=\E_i\xi$ and
\[
       w_1(\xi)=\|M_1\|_2,\qquad
       w_i(\xi)=\|M_i-M_{i-1}\|_2\quad(i\ge2).
\]
There is a convex minimization formula
\begin{equation}\label{eq:gridconvexdual}
      \sqrt{A(\mathcal P)}
        =\inf_{\xi\ge0,\ -\E Z_n\xi=1} C_+(w(\xi)).
\end{equation}
\end{theorem}

\begin{proof}
\emph{Retiming the columns.}
For either grid, interpolate the columns by \eqref{eq:gridinterp}.
Write $C(s)=\int_s^1 h^2$, $b_i=a u_i(Y)^2$ and
$b_{>i}=\sum_{l>i} b_l$. We can omit repeated times because their
transitions are identities. By Lemma~\ref{lem:coupling}, sampling on
a new interval gives squared covariance at least as large as the drop
in $C$ over that interval.

By \eqref{eq:gridgame}, $C(0)\ge\sum_i b_i$ and
$C(t_i)\ge b_{>i}$. Choose the last $\tau_i$ satisfying
$C(\tau_i)=b_{>i}$ for $1\le i<n$ and set $\tau_0=0,\tau_n=1$.
These times are nondecreasing and satisfy $\tau_i\ge t_i$.
The drop on each cell is $b_i$, with any surplus assigned to the
first cell.
Resampling proves \eqref{eq:gridconvex} in the forward direction.

Conversely, interpolating a feasible early grid gives
$C(0)\ge\sum_i b_i$ and $C(t_i)\ge C(\tau_i)\ge b_{>i}$.
Resample on the original grid to obtain \eqref{eq:gridgame}.
Both directions keep the same row.

\paragraph{Dual formulation.}
Decompose $L^2$ into functions of the first observation and the
successive martingale difference spaces. Let $\mathcal K$ consist
of sums of components with norms bounded by a common
$g\in\mathcal G_+$. It is convex and weakly compact by the norm
bounds and compactness of $\mathcal G_+$. Aligning each component
with the corresponding projection of $\xi$ gives support $C_+(w(\xi))$.
For $a>0$ feasibility means that $\sqrt a\,Z_n+\mathcal K$ meets
the nonnegative cone. Strict separation is equivalent to a test
$\xi\ge0$ with $\sqrt a\,\E Z_n\xi+C_+(w(\xi))<0$.
Normalizing by $-\E Z_n\xi>0$ gives \eqref{eq:gridconvexdual}.
The objective is a support function of $\xi$, hence convex. Zero load is feasible.
\end{proof}

\paragraph{A primal form for computation.}
Let $\mathcal W=\{w\ge0:\sum_i w_i=1\}$ and
\[
 R(w)=\inf_{Y\ge0}w\cdot u(Y),\qquad
        \Theta(b)=\max_{w\in\mathcal W}\{bR(w)-C_+(w)\}.
\]
Then $b^2\le A(\mathcal P)$ for $b\ge0$ exactly when $\Theta(b)\le0$.
For $b>0$, the vectors that dominate $b u(Y)$ form a convex upper
set. Bounded sequences of such vectors give weak compactness for the
row variables, so the set is closed. Separation from the compact
column set gives the equivalence. The case $b=0$ is immediate.

\subsection{Computing the capacity}
We compute the threshold by discretizing the primal problem.
For AMP followed by rounding, we take the supremum over loads
admitting a split that passes \eqref{eq:splitamp} strictly and has
a feasible continuation. Section~\ref{sec:construction} constructs
such a split at every smaller positive load.

\begin{theorem}\label{th:gridpoly}
For a positive integer $k$ one can compute a rational
interval of length at most $1/k$ containing
$\alpha_{\rm reg}$ in deterministic time polynomial in $k$
in the bit model. The same procedure approximates the
threshold for a stable AMP start and the spectral stage
of Section~\ref{sec:split}, since the thresholds are equal.
The time bound is polynomial in the inverse absolute error.
\end{theorem}

Appendix~\ref{sec:gridpoly} truncates the row using the volatility
bound of Theorem~\ref{th:carry} and rounds the states and Gaussian
inputs. The row program evaluates squared norms. Writing
$u=\inf_{s>0}(s+u^2/s)/2$ for $u\ge0$ lets us optimize the scales
$s_i$ and the weights $w_i$ together to approximate $\Theta(b)$.

\section{Two bounds on the capacity}\label{sec:bounds}
We obtain the interval in \eqref{eq:numerical} by constructing a
feasible continuation at the lower endpoint and testing feasibility
with a nonnegative martingale at the upper endpoint.

\begin{proposition}\label{prop:lower}
At $a=7624006147/10^{10}$ we have $\testR(a)$ and $d(a)=0$. Under the independent
subgaussian hypotheses of Theorem~\ref{th:alg}, at every fixed load
$0<\alpha\le a$ the construction can retain a margin in the original units of
$5\cdot10^{-7}$ with high probability.
\end{proposition}

\paragraph{Lower bound.}
Appendix~\ref{sec:lower} verifies that both initialization tests
hold strictly at $0.7624006147$. Bernstein coefficients control the
continuation on 122 intervals, with a separate estimate for the tail.
The construction in Section~\ref{sec:hssinit} gives $d(a)=0$, so
\eqref{eq:scalarnecessary} gives $\testR(a)$. The slack allows a
slightly larger load, as required by Proposition~\ref{prop:implement}.
Rounding retains half the margin reserve of $10^{-6}$.

\paragraph{Upper bound.}
For a step function $m$, let $D>0$ and $\mathcal S_a(m)$ denote
the row value and potential from Appendix~\ref{sec:upper}.
By Proposition~\ref{prop:upper},
$\mathcal S_a(m)\ge(\sqrt{a\areg}-a)D$.
At $a=0.7624262932$ the chosen $m$ satisfies
$\mathcal S_a(m)<-5.55\cdot10^{-11}$ by \eqref{eq:SD} and the
interval estimates in Appendix~\ref{app:intervals}. The strict
negativity forces $\areg<a$.

\begin{proof}[Conclusion of Theorem~\ref{th:main}]
Theorems~\ref{th:regular}, \ref{th:carry} and~\ref{th:split}
identify the capacities. Proposition~\ref{prop:lower} and the
upper bound above give \eqref{eq:numerical}. Section~\ref{sec:regular}
proves the probability bounds.
\end{proof}

\section{Why the regular capacity is below the static value}
\label{sec:comparison}

Section~\ref{sec:bounds} bounds $\areg$ numerically. The gap
between this threshold and $\akm$ also has an analytic explanation.
Concave tests recover the static value. A nonconcave test detects
a deficit in the remaining variance near time one.

Let $\mathcal J$ consist of continuous nonincreasing $J$ on $[0,1]$,
positive on $[0,1)$, with $J(1)=0$ and constant negative slope on
some final interval. Let $\mathcal J_{\rm c}$ be its concave members.
Integrating the costs in \eqref{eq:carry} against $1/J$ gives
greater weight to later times. For a column pair $X=(\mu,K)$
starting at zero with $r_*=1$ in \eqref{eq:fp}, write $c_X=h^2$.
For the Brownian motion $Z$ and row variables $x,v$ of
\eqref{eq:carry}, define
\begin{align}
 C(X,J)&=\int_0^1\frac{c_X(t)}{J(t)}\,dt,\notag\\
 D(J)&=\min_{x,v}\left\{\frac{x^2}{J(0)}
   +\int_0^1\frac{\E v_t^2}{J(t)}\,dt:
       \ x+Z_1+\int_0^1v_t\,dZ_t\ge0\ \text{a.s.}\right\}.
 \label{eq:comparison-cost}
\end{align}
Here $x$ is constant and $v$ is predictable in the Brownian filtration.
Positive rescaling of $J$ preserves $C/D$.

\paragraph{The static quantity.}
For $0\le q<1$ put $R=1-q$ and
$L_0(q)=-\E\log\Phi(\sqrt{q/R}\,G)$. Define
\begin{equation}\label{eq:KM}
 B(q)=\sup_{d\ge0}\left\{\E\log(2\cosh(dG))-\frac{Rd^2}{2}\right\},
 \qquad \akm=\inf_{0\le q<1}\frac{B(q)}{L_0(q)} .
\end{equation}
Write $q_*$ for a minimizing $q$ in \eqref{eq:KM}. Appendix~\ref{app:comparison}
proves existence and uniqueness and identifies $\akm$ with the zero of
the Krauth--M\'ezard equations \cite{DS,KM}.

At small loads, conditioning on AMP iterates yields the free energy
\cite{BNSX}. A conditional first moment argument gives the storage
upper bound $0.847$ \cite{AT}. For the predicted threshold, Ding
and Sun \cite[Theorem~1.1]{DS} prove a lower bound with positive
probability under a numerical condition. Sharpness promotes this to
high probability at smaller loads. Xu \cite{Xu} proves sharpness
for Bernoulli disorder. Nakajima and Sun \cite{NS} establish a sharp
threshold sequence and a universality result covering Gaussian inputs.
Huang \cite[Theorem~1.2]{Huang} proves the matching upper bound under
a second numerical condition. Shmalo
\cite[Theorem~1.1 and Remark~1.2]{Shmalo} reports a computer-assisted
verification of both conditions, giving $\akm=\asat$ in the interval
$[0.833078599,0.833078600]$.

\begin{theorem}[Regular and static tests]\label{th:comparison}
At zero margin,
\begin{align}
 \areg &= \max_X\inf_{J\in\mathcal J}\frac{C(X,J)}{D(J)}
    \ \le\ \inf_{J\in\mathcal J}\max_X\frac{C(X,J)}{D(J)}
    \ <\ \akm ,
       \label{eq:reg-tests}\\
 \akm
   &=\max_X\inf_{J\in\mathcal J_{\rm c}}\frac{C(X,J)}{D(J)}
     =\min_{J\in\mathcal J_{\rm c}}\max_X\frac{C(X,J)}{D(J)} .
       \label{eq:static-tests}
\end{align}
The concave problem has a unique saddle $(X_*,J_*)$ up to
scaling $J_*$. Here $J_*(t)=\min\{1-q_*,1-t\}$ and $q_*$ is
the unique minimizer in \eqref{eq:KM}. For every $0\le s<1$ one can
choose $J\in\mathcal J$ equal to $J_*$ on $[0,s]$ such that
$\max_X C(X,J)<\akm D(J)$.
\end{theorem}

\begin{figure}[ht]
\centering
\includegraphics[width=\linewidth]{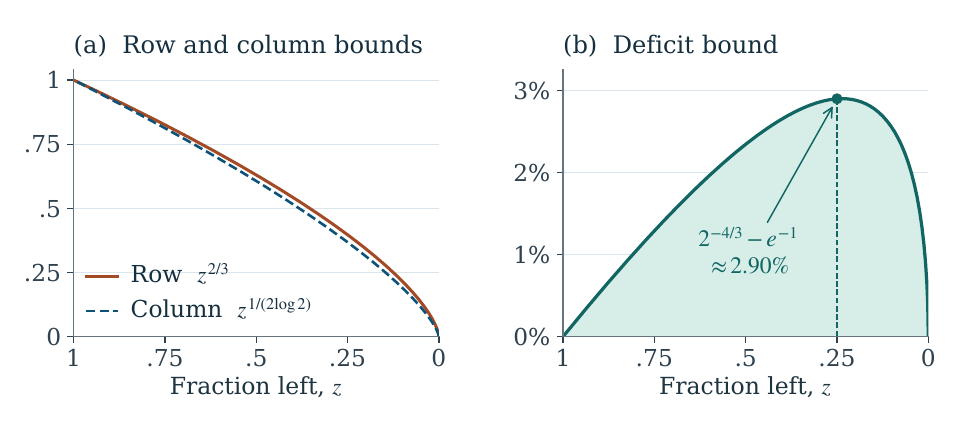}
\caption{Bounds from \eqref{eq:decay} as the remaining fraction $z$
decreases. The difference of the two curves bounds the relative
deficit $(V-U)/A_*$ from below.}
\label{fig:budget}
\end{figure}

\paragraph{Where the deficit occurs.}
For the minimizer $(x_*,v_*)$ at $J_*$ put $c_*=c_{X_*}$ and
$b_*(t)=\akm\E v_{*,t}^2$. For $q_*\le t<1$ let
\[
 U(t)=\int_t^1\frac{c_*(u)}{1-u}\,du,\qquad
 V(t)=\int_t^1\frac{b_*(u)}{1-u}\,du,\qquad
 z=\frac{1-t}{1-q_*}.
\]
At the start of this interval $U(q_*)=V(q_*)=:A_*>0$. The two
entropy bounds in Appendix~\ref{app:comparison} give
\begin{equation}\label{eq:decay}
 \frac{U(t)}{A_*}\le z^{1/(2\log 2)}
       < z^{2/3}\le\frac{V(t)}{A_*},\qquad q_*<t<1 .
\end{equation}
At $z=1/4$ this gives (Figure~\ref{fig:budget})
\begin{equation}\label{eq:quarter}
 \frac{V(t)-U(t)}{A_*}\ge 2^{-4/3}-e^{-1}>0.0289 .
\end{equation}

For concave $J$, $(1-t)/J(t)$ is nonincreasing. To emphasize
the late deficit we instead increase $1/J_*$ by a relative
factor that grows on a short interval after $q_*$. The derivative
of the optimized difference $\max_X C(X,J)-\akm D(J)$ is then
the negative average of $V-U$ on that interval
\eqref{eq:late-variation}.

\section{What remains open}\label{sec:open}
How far into the gap in Theorem~\ref{th:comparison} can
polynomial-time search succeed? Stojnic
\cite[Section 3.3.3]{Stojnic} reports numerical evidence for a
transition near $0.775$--$0.776$. A polynomial-time algorithm that
succeeded there with high probability would refute
Conjecture~\ref{conj:poly}.

\paragraph{Which solutions does an algorithm find?}
Early search methods include message passing \cite{BBBZ,BZ},
random walks \cite{HZ} and max-sum updates \cite{MaxSum}.
Local entropy describes the neighborhood of an output by counting,
on a logarithmic scale, the solutions at a given distance \cite{HK,HWK}.
Baldassi et al.\ used it to study rare dense regions \cite{Dense}
and guide search \cite{LocalEntropy}. Can the geometry of the solution
set alone determine $\areg$? A companion study \cite{GeometryPrep}
compares families of solutions at two Hamming distances from the
same reference signing.

For symmetric constraints, even where typical solutions are
frozen \cite{APZ,PX,ALS}, efficient algorithms can find rare
connected clusters at low density \cite{ALSCluster}. For the symmetric
Gaussian perceptron the threshold window was narrowed from logarithmic
\cite{Altschuler} to constant width \cite{SS}. High-margin clusters \cite{BEKZ} and
low-loss paths \cite{Barbier} give other ways to study atypical
solutions.

\paragraph{What information does search require?}
Under the stability hypothesis of Gong et al.\
\cite[Theorem 1.4]{GHLS}, a solver succeeding with high probability
selects a strongly isolated solution with vanishing probability.
Irrevocable online decisions also restrict access to isolated
solutions \cite{LSOnline}. How much information does an offline
solver retain about the instance? For Gaussian inputs near $\areg$,
a companion study \cite{NoiseQueriesPrep} asks two questions.
Given a noisy copy of $A$, how accurately can one predict the
solver's output on $A$ in Hamming distance? With unrestricted
computation, how many adaptive scalar linear measurements suffice
to find any feasible signing?

Barriers for stable search \cite{GKPX}, online discrepancy
\cite{GKPXDisc} and related optimization problems \cite{GJW}
depend on the algorithm class. For symmetric constraints, sampling
nearly uniformly among solutions \cite{EAG} places extra demands on
the solver.

\paragraph{Sampling with a witness.}
Suppose a generator produces an instance together with a feasible
signing. How does the difficulty of inverting the generator compare
with that of unrestricted search \cite{SamplingPrep}?

\paragraph{How much can spectral rounding contribute?}
Theorem~\ref{th:split} gives an optimal split between initialization
and rounding. Which features of the variance profile do all optimal
spectral rounding paths share \cite{RoundingPrep}?

Now allow the initializer to inspect the entire matrix and use
unlimited computation. How does capacity depend on the minimum
fraction of the final squared norm that spectral rounding must supply?
A companion manuscript \cite{TailPrep} studies this question and its
relation to trees of solutions with prescribed overlaps on a single
instance. For regular algorithms, success at the critical load itself
remains open.

\paragraph{Why a strict gap implies $\mathsf P\ne\mathsf{NP}$.}
Assume $\mathsf P=\mathsf{NP}$ and fix $\alpha<\asat$.
For each fixed $s,i$, $(As)_i$ is standard normal, so
$\Pr(\min_{s,i}|(As)_i|\le 2^{-2N})=O(M2^{-N})$ by a union bound
over all signings and rows. Clipping the raw entries at $\pm N$
changes the matrix with probability $o(1)$. Rounding $A$ to
entrywise error $2^{-3N}$ then changes each margin by at most
$N2^{-3N}$, preserving all signs with high probability. For this
rational input, deciding whether a prefix extends to a feasible
signing is in $\mathsf{NP}$. Under the hypothesis, $N$ successive
polynomial-time prefix tests recover a signing whenever one exists.
Thus $\apoly\ge\alpha$ for every such $\alpha$, giving $\apoly=\asat$.

\clearpage
\appendix
\addtocontents{toc}{\protect\addvspace{1em}}
\section{Implementing spectral rounding}\label{sec:lift}
To prove Proposition~\ref{prop:implement}, we construct a rounding
direction that preserves the protected margins and matches the required
row and column variances. The spectral estimate must hold uniformly
because the algorithm chooses its weights after observing the matrix.
We then show how to track the scalar laws at finite precision.

\newcommand{\cB}{\mathcal B}
\newcommand{\err}{o_{\mathbb P}(1)}
\subsection{A uniform direction estimate}\label{sec:direction}

For moving columns $F$ and protected rows $I$, write $A_{I,F}$
for the submatrix, $A_I=A_{I,:}$ (all columns) and $I^c$ for
the remaining rows. We seek $u$ supported on $F$ with $A_Iu=0$.
For nonzero $a\in[0,1]^F$ and diagonal $W$ put
\[
 A_s=N^{-1}\sum_{j\in F}a_j^s\ (s=1,2),\qquad
 \cB(a)=N A_1^2/A_2\le |F|,\qquad
 \langle W\rangle_a=\frac{\sum_{j\in F}a_j^2 W_{jj}}{NA_2}.
\]
Constant positive amplitudes maximize $\cB(a)$. Varying them
lets coordinates farther from the endpoints move faster.

For costs $0\le d_i\le L$ and $\sigma_i\in[0,1]$ on $i\notin I$, set
\[
 B_{\rm row}=|I|+\sum_{i\notin I}(1-\sigma_i)^2,\qquad
 R_N=N^{-1}\sum_{i\notin I}d_i\sigma_i^2 .
\]
We write $\err$ uniformly when a single random variable tending to
zero in probability bounds the absolute error for every choice.
The estimate controls the weighted sum even when some
$|(Au)_i|>\sigma_i/\sqrt N$.

\begin{lemma}[Directional bound]\label{lem:columncost}
Fix $\gamma>0$ and $L<\infty$. Assume
\begin{equation}\label{eq:assumptions}
 |F|-|I|\ge\gamma N,\quad A_2\ge\gamma,\quad
 B_{\rm row}\le\cB(a).
\end{equation}
Let $C$ be any diagonal matrix on $F$ with $\|C\|_{\op}\le L$.
Even after imposing up to $\lfloor\sqrt N\rfloor+20$ additional
homogeneous linear equations, there is a unit vector $u$ obeying all
constraints such that
\begin{align}
 u_F^\top C u_F+\sum_{i\notin I}d_i(Au)_i^2
 \le \langle C\rangle_a+R_N+\err .\label{eq:spectral}
\end{align}
The error is uniform over all the choices above.
\end{lemma}

\paragraph{Proof of the directional bound.}
Write $\mathrm{Id}$ for the identity, $\diag(v)$ for the diagonal matrix
with entries $v$, $\tr$ for trace, $\|\cdot\|_F$ for the Frobenius norm
and $\preceq$ for the positive semidefinite order.
We use \eqref{eq:compressed} below. Shift $C$ by a scalar to make it
positive semidefinite. Both sides of \eqref{eq:spectral} shift by the same
amount. Let $T$ have orthonormal columns spanning
$\ker A_{I,F}$. Write
\[
 B=T^\top(C+A_{I^c,F}^\top D A_{I^c,F})T,
 \quad D=\diag(d_i:i\notin I).
\]
Suppose the bound fails by $\epsilon>0$ with probability bounded
away from zero along a subsequence. Choose samples there with
bounded operator norm and vanishing error in \eqref{eq:compressed}
for every rational $s>0$, imposing the first $j$ tests to error
$1/j$ at stage $j$. For orthonormal eigenpairs $(\lambda_k,f_k)$
of $B$ pass to a weak limit $\nu$ of the positive measures
\[
 N^{-1}\sum_k\sum_{j\in F} |(Tf_k)_j|^2
                 \delta_{(\lambda_k,a_j,C_{jj})},
\]
where $k$ ranges over all eigenvectors and $j$ over $F$.
These measures have common compact support and mass at least
$\gamma$. Also take limits of $A_1,A_2,\langle C\rangle_a,R_N$,
denoted by $\bar A_1,\bar A_2,\bar C,R_*$, of $|I|/N$ and of the empirical measure
$N^{-1}\sum_{i\notin I}\delta_{d_i}$. By the variational principle
at most $o(N)$ eigenvalues lie below $\langle C\rangle_a+R_N+\epsilon$,
since the extra equations remove only $o(N)$ dimensions.
Thus $\lambda\ge\bar C+R_*+\epsilon$ on the limiting support.

For $u>0$ set
\[
 S_N(u)=\frac{|I|}{Nu}+\frac1N\sum_{i\notin I}\frac{d_i}{1+d_i u},
 \qquad S(u)=\lim_{N\to\infty}S_N(u).
\]
Identify a test $W(a,C)$ with the diagonal $W_{jj}=W(a_j,C_{jj})$.
For $z$ below the limiting spectral support put
$\mathcal L_z(W)=\int W(a,C)/(\lambda-z)\,d\nu$,
$m=\mathcal L_z(1)>0$ and $\tau=S(m)-z$.
For $W=a,a^2,a^2 C$, \eqref{eq:compressed} gives
\begin{equation}\label{eq:master}
 \lim N^{-1}\tr W=\mathcal L_z(W(C+\tau\mathrm{Id})).
\end{equation}
For $a^2 C$ the left limit is $\bar A_2\bar C$.
The identity holds first at $z=-s$ for rational $s>0$ and then
up to the support by real analyticity, since $S$ is analytic
on $(0,\infty)$.

Positivity and Cauchy--Schwarz now give
\begin{align*}
 \bar A_1^2
 &=\mathcal L_z(a(C+\tau\mathrm{Id}))^2\\
 &\le m\mathcal L_z(a^2(C+\tau\mathrm{Id})^2)\\
 &=m\bar A_2(\bar C+\tau).
\end{align*}
For $d\ge0$ the elementary identity
\begin{equation}\label{eq:min}
 \frac{d}{1+dm}=\min_{0\le s\le1}
       \left(ds^2+\frac{(1-s)^2}{m}\right)
\end{equation}
implies $S(m)\le R_*+\bar A_1^2/(m\bar A_2)$ by
\eqref{eq:assumptions}. Hence $z\le\bar C+R_*$. Taking
$z=\bar C+R_*+\epsilon/2$ contradicts the hypothesized support.

\subsection{Proof of the uniform resolvent estimate}\label{app:spectrum}

\subsubsection{A resolvent identity with bounded diagonal weights}
Deterministic equivalents \cite{HLN} and local laws for Gram
matrices \cite{AEK} treat fixed variance profiles. Our weights can
depend on $A$. We first derive a trace identity for fixed weights.
Concentration on a net then makes the estimate uniform on the
operator norm event of Section~\ref{sec:repair}.

Take a column set $F$ and nonnegative diagonal matrices $C$ on $F$
and $D=\diag(d_1,\ldots,d_M)$ on the rows, both of norm at most
a fixed $L_0$. For $s>0$ let
\[
 R_s=(C+s\mathrm{Id}+A_{:,F}^{\top}DA_{:,F})^{-1},\quad
 m_s=N^{-1}\tr R_s,\quad S_D(u)=N^{-1}\sum_i\frac{d_i}{1+d_i u}.
\]
For each fixed $L_1$, uniformly over these data and over all diagonal
tests $\|W\|_{\op}\le L_1$, we claim
\begin{equation}\label{eq:uncompressed}
 \frac{\tr W}N=
 \frac1N\tr\big[W(C+(s+S_D(m_s))\mathrm{Id})R_s\big]+\err.
\end{equation}

\paragraph{Fixed deterministic choices.}
Let $z_i=\Xi_{i,F}^\top$ and define the inverse with row $i$
omitted by $R_s^{(i)}=(R_s^{-1}-d_i z_i z_i^\top/N)^{-1}$.
The Sherman--Morrison formula gives
\[
 0\preceq R_s^{(i)}-R_s
 =\frac{(d_i/N)(R_s^{(i)}z_i)(R_s^{(i)}z_i)^\top}
        {1+(d_i/N)z_i^\top R_s^{(i)}z_i}
 \preceq R_s^{(i)}\preceq s^{-1}\mathrm{Id}.
\]
The difference has rank at most one, so replacing $R_s^{(i)}$
by $R_s$ in a normalized trace against $W$ costs at most
$\|W\|_{\op}/(Ns)$. Taking the trace of $WR_s^{-1}R_s$ gives
\[
 \frac{\tr W}N=\frac{\tr W(C+s\mathrm{Id})R_s}N+
 \frac1N\sum_i d_i\,
 \frac{z_i^\top R_s^{(i)} W z_i/N}{1+d_i z_i^\top R_s^{(i)} z_i/N}.
\]
Conditionally on the other rows, for $J=R_s^{(i)}W$ or $R_s^{(i)}$
the form $z_i^\top Jz_i$ has mean $\tr J$ and variance at most
$C_K\|J\|_F^2=O(N)$ by independence and bounded fourth moments.
The trace bound above thus lets us replace the numerator of the
fraction by $\tr(R_sW)/N$ and $z_i^\top R_s^{(i)}z_i/N$ by $m_s$,
each with mean absolute error $O(N^{-1/2})$. Replace the numerator
first. Its replacement is bounded by $L_1/s$, and both denominators
are at least one. The mean absolute residual in \eqref{eq:uncompressed}
is therefore $O(N^{-1/2})$.

\paragraph{Uniform concentration.}
To handle adaptive choices, express $N^{-1}\tr(WR_s)$ as a
derivative. Put
\[
 J_t=C+s\mathrm{Id}+tW,\qquad
 f(t)=N^{-1}\log\det(J_t+A_{:,F}^\top D A_{:,F}).
\]
For $|t|\le s/(2(1+L_1))$, $J_t\succeq (s/2)\mathrm{Id}$,
$f'(0)=N^{-1}\tr(WR_s)$ and $|f''(t)|\le4L_1^2/s^2$.
Subtract $N^{-1}\log\det J_t$ from $f(t)$. The difference is the
normalized sum of $g(x)=\log(1+x^2)$ over the singular values $\xi_i$ of
\[
 D^{1/2}\Xi_{:,F}J_t^{-1/2}/\sqrt N .
\]
Since $g(0)=g'(0)=0$ and $g''$ is integrable, write $g=g_+-g_-$
with $g_\pm(x)=\int_0^\infty(x-r)_+(\pm g''(r))_+\,dr$ convex,
nondecreasing and Lipschitz. Their spectral sums are convex.
Indeed $\sum_i(\xi_i-r)_+$ is the maximum over $j$ of the sum
of the largest $j$ singular values minus $jr$. The Euclidean
distance of two singular-value lists is at most the Frobenius
distance of the matrices by the trace inequality. Thus each
normalized sum is $O(N^{-1})$-Lipschitz in the raw entries,
using Cauchy--Schwarz for the sum and the $N^{-1/2}$ scaling.

Clip the raw entries at $K\sqrt{10\log N}$, changing any of them
with probability at most $2MN\,N^{-10}$. For independent bounded
coordinates, Talagrand's inequality \cite{Talagrand,Tao} gives tails
$C\exp(-cN^2/\log N)$ at each fixed tolerance about the clipped
expectations. Integrating the median bound gives this mean bound.
Apply it at $0$ and at a sufficiently small fixed increment. The
bound on $f''$ controls the error in the difference quotient, giving
the same concentration for the clipped trace. Since the traces are
bounded by $L_1/s$, clipping changes their expectations by $o(1)$.

Take a union bound over the column sets and meshes of spacing $N^{-1}$
for $C,D,W$. There are $\exp(O(N\log N))$ choices. On the common
event where clipping changes no entry, the three normalized traces
with tests $\mathrm{Id},W,W(C+s\mathrm{Id})$ differ from their
expectations by at most $\err$ uniformly. Substituting these
expectations leaves a deterministic residual of $o(1)$ uniformly,
by boundedness, the estimate for fixed weights and the uniform
Lipschitz bound on $S_D$. The identity
$R-R'=R((R')^{-1}-R^{-1})R'$ extends the estimate off the mesh
on the operator norm event. It also allows perturbations of $A$
of size $o(1)$ in operator norm at fixed $s$.

\subsubsection{Imposing the protected row constraints}
We impose $A_Iu=0$ by a quadratic penalty. For $I,F,T$ as in
the proof of Lemma~\ref{lem:columncost}, put $P_0=TT^\top$.
To control small positive singular values, use $s_0>0$,
$D=\diag(\one_I)$, $C=0$ and $W=\mathrm{Id}$ in
\eqref{eq:uncompressed}. With
$B_0=A_{I,F}^\top A_{I,F}$ and
$m_0=N^{-1}\tr(B_0+s_0\mathrm{Id})^{-1}$, the nullity gives
$m_0\ge\gamma/s_0$. The identity becomes
\[
 s_0m_0=\frac{|F|-|I|}{N}+
           \frac{|I|/N}{1+m_0}+\err.
\]
Since $s_0(B_0+s_0\mathrm{Id})^{-1}-P_0$ is positive semidefinite and
$\tr P_0\ge |F|-|I|$, its normalized trace norm is at most
$O(s_0/\gamma)+\err$.

Shift the diagonal $C$ in the lemma so $0\preceq C\preceq2L\mathrm{Id}$.
With $D=\diag(d_i:i\notin I)$ set $J=C+A_{I^c,F}^\top D A_{I^c,F}+s\mathrm{Id}$ for fixed $s>0$.
On the operator norm event $s\mathrm{Id}\preceq J\preceq L_2\mathrm{Id}$
for fixed $L_2$. Compare
\[
 R=T(T^\top JT)^{-1}T^\top,\qquad
 R_\lambda=(J+\lambda B_0)^{-1}
 =J^{-1/2}(\mathrm{Id}+\lambda J^{-1/2}B_0J^{-1/2})^{-1}J^{-1/2}.
\]
At fixed matrix, $R_\lambda$ decreases to $R$, since the middle inverse
converges to the orthogonal projection onto $J^{1/2}\ker A_{I,F}$.
The positive eigenvalues of $J^{-1/2}B_0J^{-1/2}$ equal those of
$A_{I,F}J^{-1}A_{I,F}^\top$ and dominate the corresponding positive
eigenvalues of $A_{I,F}A_{I,F}^\top/L_2$. With $s_0=L_2/\lambda$,
\[
 0\le N^{-1}\tr(R_\lambda-R)
 \le\frac{1}{sN}\tr\left[s_0(B_0+s_0\mathrm{Id})^{-1}-P_0\right]
 \le O_{s,\gamma,L_2}(1/\lambda)+\err.
\]
This bounds the error in the normalized trace against every
bounded test matrix. Also,
$N^{-1}\tr R_\lambda\ge m=N^{-1}\tr R\ge\gamma/L_2$.
Give rows in $I$ weight $\lambda$ in \eqref{eq:uncompressed}.
For $u\ge\gamma/L_2$ their summand $\lambda/(1+\lambda u)$
differs from $1/u$ by at most $L_2^2/(\lambda\gamma^2)$.
Taking $\lambda$ large at fixed tolerance and then $N$ large yields
\begin{equation}\label{eq:compressed}
 \frac{\tr W}N =
\frac1N\tr\big[W(C+(s+S_N(m))\mathrm{Id})R\big]+\err.
\end{equation}
Both the nullity bound and the regularized trace estimate apply
directly to a perturbed matrix, even if its kernel changes.

\subsection{Signed diagonal tests}\label{sec:det}
We extend Lemma~\ref{lem:columncost} to signed row weights and
match several tests with one direction. Take moving columns $F_0$,
protected rows $I$,
amplitudes $a_j\in[0,1]$ on $F_0$ and row targets $\sigma_i\in[0,1]$
equal to zero on $I$. Assume
\begin{equation}\label{eq:spec}
 \frac1N\sum_i(1-\sigma_i)^2\le
 \frac{(N^{-1}\sum_{F_0}a_j)^2}{N^{-1}\sum_{F_0}a_j^2}-\gamma,
 \qquad N^{-1}\sum_{F_0}a_j^2\ge\gamma
\end{equation}
for a fixed $\gamma>0$. Fix a finite list of bounded real row
diagonals $d^{(k)}$ and column diagonals $w^{(k)}$. We can find a
vector $v$ of norm $\sqrt N$ supported on $F_0$ satisfying $A_Iv=0$
and $o(\sqrt N)$ extra homogeneous equations, with
\begin{align}
 \frac1N\sum_i d_i^{(k)} (Av)_i^2
   &= \frac1N\sum_i d_i^{(k)}\sigma_i^2+o_{\mathbb P}(1),
 \notag\\*
 \frac1N\sum_j w_j^{(k)}v_j^2
   &= \frac{\sum_{F_0}w_j^{(k)}a_j^2}{\sum_{F_0}a_j^2}
        +o_{\mathbb P}(1).\label{eq:test}
\end{align}

The errors are uniform over adaptive choices.

\paragraph{Allowing signed row weights.}
To extend Lemma~\ref{lem:columncost} to bounded signed row weights
$d_i$, set $d_i=0$ on $I$ and $D_\pm=\diag((d_i)_\pm)$.
Work in the kernel of the protected rows restricted to $F_0$.
Take the span of the lowest $k=\lfloor\sqrt N\rfloor$ eigenvectors
of the compression of $C+A^\top D_+ A$ to this kernel, where $C$
is a bounded column diagonal. Impose orthogonality to the first
$k-1$ eigenvectors in Lemma~\ref{lem:columncost}. This bounds the
$k$th eigenvalue by the target for $C,D_+$ up to $\err$.

For fixed sets and diagonals its projection $P$ can be chosen
independently of the negative rows. Uniformly on meshes of step
$N^{-1}$ for $C,d$, and over all sets, one has
\[
   k^{-1}\tr(P A^\top D_- A)=N^{-1}\tr D_-+o_{\mathbb P}(1).
\]
Indeed condition on the other rows and apply Hanson--Wright
\cite{RV} to the independent raw entries of the negative block.
The block diagonal quadratic form before normalization has
operator norm $O(1)$ and squared Frobenius norm $O(kN)$.
The probability of a deviation beyond any fixed tolerance is
$\exp(-\Omega(kN))$, enough for a union bound over
$\exp(O(N\log N))$ choices. Round the diagonals before taking
the eigenspace, preserving signs and zeros. This costs $O(N^{-1})$
in quadratic forms, even if the eigenbasis changes discontinuously.
For \eqref{eq:precision} quantize each entry separately. Form $P$
from the quantized nonnegative and protected rows, apply the bound
to the independent original negative rows and transfer it by the
operator norm estimate. Intersecting with the extra equations removes only $o(k)$
dimensions and changes the
average by $o(1)$ on the bounded operator norm event. Some unit
vector in the intersection has
negative-block quadratic form at least this remaining average.
Since $N^{-1}\sum (D_-)_{ii}\sigma_i^2\le N^{-1}\tr D_-$,
subtracting proves the signed assertion.

\paragraph{Matching all tests with one direction.}
Index the tests in \eqref{eq:test} by $j$, with targets $t_j$.
Let $W_j$ be the column diagonal or $A^\top D_j A$ for row
diagonal $D_j$. For $v=\sqrt N u$, $\|u\|=1$, the discrepancy is
$e_j(u)=u^\top W_j u-t_j$. Normalize each test diagonal to
sup norm at most one, then scale test $j$ and its target by
$2^{-j}$. This keeps $\|e(u)\|\le C$ and the diagonal weights for
every unit linear combination uniformly bounded, even for a list
of $O(\log N)$ tests. For this step include zero-target rows in $I$
and remove zero-speed columns from $F_0$. Neither operation
changes \eqref{eq:spec}.

Start at $g_0=0$ and put $S_r=(S_{r,j})_j$, where $S_{r,j}=g_r^\top W_j g_r-r t_j$.
At step $r$ choose an admissible unit vector $u$ minimizing
$S_r^\top e(u)$ with the additional equations
\begin{equation}\label{eq:crosscancel}
 u^\top g_r=0,\qquad u^\top W_j g_r=0\quad\text{for all }j .
\end{equation}
These equations are replaced at every step, so they cost only
$O(\log N)=o(\sqrt N)$ dimensions.
With $g_{r+1}=g_r+u$ all cross terms vanish. Hence
$\|g_r\|^2=r$ and $S_{r+1}=S_r+e(u)$. The signed bound applied
to weights $S_r/\|S_r\|$ when $S_r\ne0$ gives, for a common
$\epsilon_N=o_{\mathbb P}(1)$,
\[
 \|S_{r+1}\|^2\le\|S_r\|^2+2\epsilon_N\|S_r\|+C^2 .
\]
The same bound holds at zero. Induction gives
$\|S_r\|\le r\epsilon_N+C\sqrt r$. At $m_0=\lfloor N^{1/4}\rfloor$
take $v=\sqrt{N/m_0}\,g_{m_0}$. Its discrepancy vector
$S_{m_0}/m_0$ tends to zero, also after undoing the scaling for
each fixed test.

\subsection{From scalar controls to finite tables}
We next convert the scalar controls into a finite table of variance
targets. Assume \eqref{eq:capacity} holds at $a=a_1>\alpha$.
Decrease $y_{\min}$ if necessary to accommodate the empirical floor.
Fix all tolerances before taking $N$ to infinity.

\paragraph{Maintaining a positive row margin.}
Set $m=y_{\min}/2$ and freeze the row until a fixed $s<1$ with
$(y_{\min}-m)/\sqrt{1-s}\ge3$. Apply \eqref{eq:protected} from
that time, conditionally on the starting value. The resulting
strategy $\sigma^+$ has terminal reserve $m$ and
$\|1-\sigma^+_u\|_2\le C_0\sqrt{1-u}$ throughout, increasing $C_0$
to cover the frozen interval. The column flow \eqref{eq:colprocess}
from the prescribed initial law has affinity at least
$\sqrt{r_*(1-u)}$.

Mix a small fixed proportion of this column flow into the proposed
one. Affinity is jointly concave, so its new value is at least
the same mixture of the two affinities. Mix the row integrand
on the same Brownian path with a still smaller positive proportion
of $\sigma^+$. The triangle inequality and $\sqrt{\alpha/a}<1$
give a fixed $b_0>0$ and a fixed $\gamma_0>0$ such that
\begin{equation}\label{eq:slack}
 Y_u\ge b_0\quad(0\le u\le1),\qquad
 h(u)-\sqrt\alpha\,\|1-\sigma_u\|_2
             \ge\gamma_0\sqrt{1-u}\quad\text{a.e.}
\end{equation}
Indeed take column fraction $\theta<1-\sqrt{\alpha/a}$ and row
fraction $\lambda$ with $\sqrt\alpha\,\lambda C_0<
\theta\sqrt{r_*}/2$. Then $\gamma_0=\theta\sqrt{r_*}/2$
works, and conditional expectation gives $b_0=\lambda m$.
Both are independent of the time horizon.

\paragraph{Columns away from the endpoints.}
As in Lemma~\ref{lem:approx}, we smooth only in space. This leaves
a common time grid on which to average the row and column speeds
over $[0,T]$ for any fixed $T<1$. We first separate the endpoint atoms.

The measures $\mu_u$ have at least the original mass at each
endpoint. For example apply \eqref{eq:fp} to increasing smooth
convex approximations of $(x-1+\eta)_+/\eta$ and then take
$\eta\downarrow0$, and use reflection at $-1$. Hence the pair
with the original endpoint atoms subtracted from $\mu_u$, and
unchanged $K_u$, still satisfies \eqref{eq:fp} in finite measures.
The rate assigns zero mass to the endpoints for almost every time.
To see this, choose a test whose second derivative is a continuous
function between zero and one. Take it equal to one at the endpoint
and zero beyond distance $\eta$ from that endpoint. Integrating
twice gives a test with sup norm $O(\eta)$. Apply the weak equation
and let $\eta$ tend to zero. Deleting the original atoms therefore
leaves the affinity unchanged.
Apply the smoothing of Section~\ref{par:realize} with parameter $e$
to the remaining mass $p=1-\mu_0(\{-1,1\})>0$. Divide both
measures by $p$ before smoothing, then restore the weight $p$.
The variance ratio is unchanged by this division. Keep the original
atoms fixed. For the remaining starts couple $Z_0$ to $X_0$ by
adding smoothing noise, except on the added component of mass $pe$,
which uses its own initial law. Discard that component and the
remaining starts with $|X_0|>1-\ell$ by setting their speeds to zero.
Their combined mass tends to zero as $\ell,e\downarrow0$.
By Cauchy--Schwarz the loss of mean speed is uniformly $o(1)$,
since the mean squared speed before discarding is $1-e$.
The integrated loss of squared speed is $O((\ell+e)/r_*)$.
Indeed conditional on the initial data the expected integrated
square is at most $((1+2e)^2-Z_0^2)/r_*$, by the isometry.

For a small contraction parameter $\kappa>0$ use the column path
$X_0+(1-\kappa)(Z-Z_0)$ on the other coordinates. Taking
$e<\kappa\ell/8$ ensures this path stays at distance at least
$\kappa\ell/2$ from the boundary. The path starts at the actual
initial coordinate. Before contraction, both the integrated variance
loss and the additive error in the affinity lower bound on $[0,T]$
can be made arbitrarily small.

\paragraph{Finite controls.}
Use nested partitions of $[0,T]$ common to both processes.
Let $w_j,\sigma_j$ be the averages of the retained column speed
before contraction and of the row volatility on block $J_j$.
Condition each average on its own finite history at the start of
the block. Include the discard indicators. Use boxes in the initial
variables, independent labels and past Brownian observations, with
boundaries of probability zero. Include each observation time in the
partition. As the partitions generate the predictable information,
the projections converge in $L^2(dt\,d\Pr)$. Cylinder approximation
proves this for predictable rectangles, and density gives the general
case. The projections preserve the mean column
speed on the block and decrease its second moment. Moreover
$\|1-\sigma_j\|_2\le |J_j|^{-1}\int_{J_j}\|1-\sigma_u\|_2\,du$.
Averaging \eqref{eq:slack} on this very block now gives
for some fixed $\gamma>0$ depending on $T$
\begin{align}
 g_j&=(\E w_j^2)^{1/2}\le1,\qquad
 \E w_j\ge\sqrt\alpha\|1-\sigma_j\|_2+\gamma,
 \qquad g_j\ge\gamma, \label{eq:blocks}\\
 &\sum_j |J_j|(1-g_j^2)\ \text{arbitrarily small}.\notag
\end{align}
The martingale maximal inequality now gives convergence in maximal
$L^2$ to the contracted column path and the row path for the simple
integrands $(1-\kappa)\sqrt{r_*}w_j$ and $(1-\kappa)g_j\sigma_j$.
For the rows use $(1-g_j)^2\le1-g_j^2$ in \eqref{eq:blocks}.

The order of choices matters here. For fixed $T$, first take
$\kappa,\ell,e$ small enough to meet the row tolerance and
\eqref{eq:blocks}. This fixes a bound on the smoothed column speed.
Next reduce the error of the simple controls. For a column intended
to move, the probability of approaching the inner boundary can now
be made arbitrarily small even after multiplication by the squared
speed bound. The row margin $b_0$ is independent of these choices.

\paragraph{Implementing the controls on the original matrix.}
On block $j$ take $\lfloor r_*N^2 |J_j|(1-\kappa)^2g_j^2\rfloor$
steps $x\gets x+v/N$ with $\|v\|^2=N$. Each step adds $N^{-2}$
to $\|x\|^2/N$ by orthogonality. Write $w_{j,i}$ and $\sigma_{j,i}$
for the table values on the history of column or row $i$.
Normalize the available column speeds to empirical mean square one,
counting frozen columns as zeros. Keep discarded columns fixed.
Freeze a moving coordinate within $\kappa\ell/4$ of a sign.
Protect a row permanently when its normalized margin comes within
$b_0/2$ of zero, in units of $\sqrt{r_*}$. If necessary begin
protection a small fixed distance earlier. The initial lower
bound and step size then keep each margin positive. Impose
$x^\top v=0$.

Let $L_w$ bound the smoothed speeds. Before freezing, take
$a_i=w_{j,i}/L_w$ in \eqref{eq:spec}. The limiting ratio is
$(\E w_j/g_j)^2$, so \eqref{eq:blocks} gives strict slack
including the second moment condition. Below we show this
persists after freezing and protection.

\paragraph{Driving signals.}
One step represents $du_j=1/(r_*N^2(1-\kappa)^2g_j^2)$ units of
table time. Start each signal $B_i$ at zero. For an active column
of normalized speed $w>0$ or an unprotected row of target
$\sigma>0$, respectively, use
\[
 \Delta B_i=\sqrt{du_j}\,v_i/w,\qquad
 \Delta B_i=\sqrt{du_j}\,(Av)_i/\sigma .
\]
Thus the row increment $(Av)_i/(N\sqrt{r_*})$ is exactly
$(1-\kappa)g_j\sigma\,\Delta B_i$. For the remaining signals use the
auxiliary increments below. Stop rounding
if the variance slack falls below its prescribed minimum or if
the fractions needing extra protection or the normalization errors
exceed their tolerances. Continue the auxiliary simulation to the
end of the tables even in this case. We show below that the
probability of stopping early tends to zero.

\subsection{Deterministic tracking of the signals}
Each control uses the past of its driving signal. To implement the
tables, we choose the increments deterministically so that the
empirical signal laws converge to the Brownian laws used to construct
the tables. Write $n_z=N$ for columns and $n_z=M$ for rows.

\paragraph{Simulating scalar paths.}
Represent each initial law by its quantile at a uniform rank $U$
and use an independent uniform label $V$ for any extra randomness.
The finite controls can use rational boxes in $(U,V)$ by the
same density argument as before. Enlarge the discard intervals
in the rank and mixture variables to rational intervals at
arbitrarily small cost in mass and integrated squared speed. Assign midpoint ranks by sorting
the empirical starts, breaking ties by index. Within successive
groups of $\lfloor\sqrt{n_z}\rfloor$ ranks cycle once through a
uniform midpoint grid of labels. This gives the product uniform
law in the limit by rectangle counts. The prescribed quantiles
at the ranks are reference values for the proof only. Denote the
signal increments by $\Delta B_i$ and their time step by $du=du_j$ on block $j$.
The following two relations can be imposed for each of a list
of bounded real coefficients $c_i$ known before the step.
\begin{equation}\label{eq:detmom}
 \frac1{n_z}\sum_i c_i\Delta B_i=o(du),\qquad
 \frac1{n_z}\sum_i c_i((\Delta B_i)^2-du)=o(du).
\end{equation}
The errors are uniform for fixed tests on the same event as the
spectral bound. For the actual velocities, divide the coefficients
of the first tests by the prescribed positive speeds. Impose these
tests as homogeneous equations. For the second tests divide by
the squared speeds and use signed diagonal matching. For fixed
tables the active speeds stay bounded away from zero up to the
stopping tolerances.

For the remaining signals take a vertex $z$ of the cube on those
indices intersected with the kernel of the first-order tests.
This set contains zero. The number of fractional coordinates
is at most the rank of the tests, since otherwise a nonzero
kernel direction supported on them would allow motion both ways.
Take the auxiliary increments $\sqrt{du}\,z_i$. They satisfy
all first-order tests exactly. Each second-order error in
\eqref{eq:detmom} is bounded by $du\,\|c\|_\infty$ times the
rank divided by $n_z$, hence is $o(du)$ even for a small set of indices.
All jumps are $O(N^{-1/2})$ and the empirical squared jumps are
$O(du)$. After a global stop use this construction for every signal.

Use a countable dense grid of times including the block endpoints.
For rational frequencies multiply each characteristic function
factor for $(U,V)$ and past observations by $\exp(\mathrm i\theta B_i)$
at frequency $\theta$. Test the real and imaginary parts in
\eqref{eq:detmom}. Between observations the empirical mean $\varphi$ of the products
satisfies $\Delta\varphi=-\theta^2\varphi\,du/2+o(du)$ by Taylor's
formula, uniformly since the largest jump vanishes and the
average squared jump is $O(du)$. Iteration gives the Gaussian
increment factors, independent of the initial labels. Rounding
observation times to the nearest step has vanishing effect.

\paragraph{Tightness of the empirical path laws.}
Fix a dyadic mesh and a positive rational threshold $\epsilon$.
In each block track $D_i=B_i-B_i(\mathrm{start})$ until its
absolute value first crosses $\epsilon$. Set the test coefficients
to zero after that crossing. On the remaining indices use
$D_i,D_i^3$ in the first relation and $1,D_i^2$ in the second.
Expanding the stopped second and fourth powers
in \eqref{eq:detmom}, their means at the end of a block of length
$l$ are at most $l+o(1)$ and $3l^2+o(1)$, respectively.
Indeed the second moment up to elapsed time $v$ is at most
$v+o(1)$ and the fourth-order increment is bounded by
$6(v+o(1))du+o(du)$. Take a union bound over a uniform mesh of
width $l$, allowing a shorter last block. The limiting fraction of
signals that cross in at least one block is at most $3l/\epsilon^4$.
This proves tightness for the linearly interpolated paths.
Every subsequential limit now has the Brownian characteristic
functions at all frequencies by continuity. Thus table lookups
converge jointly with the paths and labels. Quantile maps have
only countably many discontinuities. For path crossings we use
closed enlarged events and the upper bound under weak convergence.

\paragraph{Protection and accuracy.}
Let $\delta$ bound the initial quadratic Wasserstein distances.
The mean squared difference from the reference quantiles is at
most $2\delta^2+o(1)$ on each side. Indeed the midpoint step
approximations converge in $L^2$ to a monotone square-integrable
quantile, by truncation and bounding each squared tail midpoint
by twice its cell average. Thus this coupling also covers
matrix-dependent starts on any sequence of designs with vanishing
uniform spectral errors.

Until permanent protection each row follows its table increments
up to numerical error, including blocks with $\sigma_{j,i}=0$.
A row reaching the protection floor must have initial error at least
$b_0/8$ or a reference path descending to $3b_0/4$ or below.
Markov's inequality, empirical convergence and the maximal $L^2$
estimate make this fraction arbitrarily small.

For columns let $e_N(t)$ be the additionally frozen fraction by
time $t$ and $\widehat g_j$ the current empirical root mean square
of the available speeds. Before a global stop,
$|\widehat g_j^2-g_j^2|\le o(1)+L_w^2 e_N(t)$ by table convergence,
using the continued signals even on frozen coordinates. The normalized
speed on a moving column is $w_{j,i}/\widehat g_j$ in place of
$w_{j,i}/g_j$. Simulate the table path from the empirical start.
The difference $E_i$ between the iterate and this path starts at
zero and has observable increments $\gamma_i\Delta B_i$, where
\[
 \gamma_i=(1-\kappa)\sqrt{r_*}\,w_{j,i}(g_j/\widehat g_j-1).
\]
Stop each error at freezing or its first crossing of
$|E_i|\ge\kappa\ell/10$. Use $E_i\gamma_i$ and $\gamma_i^2$ on
the unstopped indices in the first and second tests of
\eqref{eq:detmom}. Since $\widehat g_j\ge\gamma/2$ until the
global stop, expanding the square gives, up to and including
the stopping step,
\[
 N^{-1}\sum_i E_{i,\rm stopped}^2
 \le o(1)+C\int_0^t e_N(s)\,ds .
\]
Indeed the linear contribution sums to $o(1)$ and the quadratic
one is bounded by integrating $C|\widehat g_j^2-g_j^2|^2+o(1)$.
For a newly frozen column, either the initial error or the
displacement error reached $\kappa\ell/10$, or its reference
path came within $0.47\kappa\ell$ of a sign.
Writing $p_{\rm hit}$ for the latter probability among intended
moving columns gives
\[
 e_N(t)\le p_{\rm hit}+o(1)+
 \frac{100}{(\kappa\ell)^2}\left(2\delta^2+C\int_0^t e_N(s)\,ds\right).
\]
The constant depends on the fixed speed bound and slack, uniformly
over refinements. Choose $p_{\rm hit}$ small by the order following
\eqref{eq:blocks}, then $\delta$ small. Gronwall's inequality keeps
$e_N$ below tolerance. The mean speed drops by at most $L_w e_N$,
and each newly protected row adds at most $1/N$ to the normalized
cost. These bounds and \eqref{eq:blocks} exclude a global stop.
The initial residual energy is $r_*+O(\delta)$ by the quantile
coupling. Subtracting $N^{-2}$ per step leaves
$r_*[1-(1-\kappa)^2\sum_j|J_j|g_j^2]+O(\delta)+o(1)$.
The row margin is at least $b_0\sqrt{r_*}/3$ in original units
for large $N$. Since $b_0$ is independent of $T$, first choose
a residual threshold for Lemma~\ref{lem:tail} to lose less than
half this margin. Then take $T$ near one and the approximations
accurate enough to reach that threshold by \eqref{eq:blocks}.

\subsection{Finite-precision implementation}
Choose rational entries and cut points within the slack, preserving
zeros and $0\le\sigma_j\le1$. Moving cuts at continuity points
changes the finite controls arbitrarily little in $L^2$. Use positive
rational approximations to the block durations, $r_*$ and $g_j$.
Use the same parameters for step counts and signal clocks. Rounding
the step counts to integers changes each duration by $O(N^{-2})$.
The stopped estimate absorbs fixed parameter errors in the same
way as $\delta^2$. Fix the tolerances for freezing and protection.

Store signals to accuracy $N^{-10}$ and cube coordinates on
a dyadic mesh at most $N^{-30}$. With \eqref{eq:precision}, the
per-step norm error for the point and its image is $O(N^{-29})$
on the operator norm event. Over $O(N^2)$ steps both signal and
rounding errors sum to $o(1)$.

\paragraph{Computing the direction.}
Approximate the bounded test coefficients and targets to $N^{-10}$,
keeping the factors $2^{-j}$. This costs $o(1)$ in quadratic tests
and $O(N^{-10}\sqrt{du})=o(du)$ in linear tests by Cauchy--Schwarz.
For \eqref{eq:crosscancel} minimize $Q_0=\sum_j S_{r,j}W_j$
on the unit sphere of the current subspace with rational basis $T$.
Bisect in $[-L,L]$, $L=1+\sum_{i,j}|(Q_0)_{ij}|$. The minimum
is below $\tau$ exactly when $T^\top(Q_0-\tau\mathrm{Id})T$
has a negative direction. Eliminate positive diagonal pivots by
completing squares. A negative diagonal supplies a direction.
If the remaining diagonal vanishes, any nonzero off-diagonal
entry gives a signed sum of two basis vectors with negative form.
A zero remainder proves nonnegativity. Back substitution recovers
a rational ray. Keep the upper-end ray until the bracket has
width $1/N$. Determinant bounds give polynomial bit lengths,
and the search adds at most $2/N$ to the squared discrepancy
recurrence.

Round each new sum $g_{r+1}$ to the same grid and compute the next
constraints and weights from the stored sum. Before rounding,
\eqref{eq:crosscancel} cancels the cross terms exactly. Rounding
therefore adds $O((1+\sqrt r)N^{-29})$ to the norm-squared and
discrepancy updates, using $\sum_j\|W_j\|_{\rm op}^2=O(1)$.
These errors sum to $o(1)$ even in the squared recurrence since
$\|S_r\|=O(1+r)$. Project the final sum back onto the original
admissible subspace and normalize. The projection changes it by
at most $O(m_0N^{-29})$, the sum of the grid errors. This gives
the same asymptotic bounds and exact linear cancellations before
rounding the cube point.

Use the first $\lfloor\log_2 N\rfloor$ auxiliary tests in a fixed
enumeration, delaying tests so bounds and description lengths
grow at most polynomially. Every fixed test eventually occurs.
Evaluate trigonometric factors to the required accuracy on
polynomially bounded inputs. For the auxiliary vertex, maximize
coordinates successively on the optimal face. All vertices
remain vertices of the original rational polytope, of polynomial
bit length. Abort on inputs exceeding the prescribed bounds.
This proves Proposition~\ref{prop:implement}.

\section{Computing the threshold to prescribed accuracy}
\label{sec:gridpoly}

We prove Theorem~\ref{th:gridpoly} by discretizing the convex
problem of Section~\ref{sec:gridconvex}. We first bound the error
from truncating the row variable. Each iteration then requires two
rational linear programs, one for the columns and one for the rows.

\subsection{Time mesh and bounded row variables}

Fix an integer $m\ge16$, set
$q=1-1/m$ and take $n$ minimal with $q^{n-1}\le m^{-4}$. Put
$t_i=1-q^i$ for $i<n$ and $t_n=1$. Then
\[
       n=O(m\log m),\quad
       d_{\min}=\min_i(t_i-t_{i-1})\ge \tfrac12 m^{-5},
       \qquad 1-t_{n-1}\ge \tfrac12 m^{-4}.
\]
The same proof as Theorem~\ref{th:grid} gives
\begin{equation}\label{eq:polygrid}
       \frac{q^4}{(1+\sqrt2/m)^2}\, A(\mathcal P)
             \le\alpha_{\rm reg}\le A(\mathcal P).
\end{equation}
Indeed take the last protection interval $d=q^n$
and initial margin $b=1/m$ in \eqref{eq:gridlag}.
We have $b/\sqrt d\ge m$, $d\ge q^2m^{-4}$, so the
bound $2H(b/\sqrt d)/d\le m^{-2}$ follows from
the exponential test in \eqref{eq:protected}.

From now on $b\in[1/2,2]$ denotes the square root of the trial load.
For $L=16m$ let $\Theta_L$ be $\Theta$ with $0\le Y\le L$.
Separating the row set from $\mathcal G_++\rho\one$ as in
Section~\ref{sec:gridconvex} shows that $\Theta_L(b)\le\rho$ exactly
when one such $Y$ and one $g\in\mathcal G_+$ satisfy
$bu_i(Y)\le g_i+\rho$ for every $i$.

\paragraph{Truncating the continuous optimizer.}
For the upper endpoint of our interval it suffices to prove
\begin{equation}\label{eq:polyrowcap}
    b^2\le\areg\quad\Longrightarrow\quad\Theta_L(b)\le 4m^{-9}.
\end{equation}
Use the optimizer of Theorem~\ref{th:carry}. Its row starts at
$x\le1/\sqrt{\areg}\le2$ and has volatility in $[0,1]$. Thus
$\Pr(Y_1>2+v)\le e^{-v^2/2}$ for $v>0$. Take
$Y=\E[Y_1\mid G_1,\ldots,G_n]$ as in Theorem~\ref{th:grid}.
The forward direction of Theorem~\ref{th:gridconvex} preserves
this very row and supplies $g$ with $b u_i(Y)\le g_i$.
By conditional Jensen and tail integration,
$\|(Y-L)_+\|_2^2\le \E(Y_1-L)_+^2\le2e^{-(L-2)^2/2}$.
Clipping $Y$ at $L$ therefore changes each $u_i$ by at most
$m^{-10}$, since each component is an orthogonal projection.
This proves \eqref{eq:polyrowcap}.
\paragraph{A quantitative converse.}
There is a common column point $g^*$ with
$g_i^*\ge m^{-5}/4$ for every $i$. Indeed reveal a sign
at one random step chosen with probabilities $d_i$,
using the sign of the fresh Gaussian there. The earlier
values are zero, the moments are exactly $t_i$ and the
individual correlations are $\sqrt{2/\pi}\,d_i$.
If $\Theta_L(b)\le\rho$ with $\rho\ge0$, take the common
$Y,g$ above. For $\delta=4m^5\rho\le1$ mix $\delta$
of $g^*$ into $g$. The new vector dominates
$(1-\delta)b u(Y)$, so
\begin{equation}\label{eq:polybuffer}
             (1-4m^5\rho)^2 b^2\le A(\mathcal P).
\end{equation}

\subsection{Linear programs for the column and row problems}
For tolerance $\epsilon>0$, both linear programs have size
polynomial in $m$, $1/\epsilon$ and the input bit lengths. We
first replace the Gaussian input by a finite rational variable.

\paragraph{Normal input.}
Take $0<\delta<1/4$ with integer reciprocal. Couple a symmetric
rational variable $B$ to a standard normal $G$ with
$\|B-G\|_2\le\delta$. Clip at $16/\delta$ and round to mesh
$\delta/8$. The squared tail error is at most
$\E G^4/(16/\delta)^2$. Approximate the bin probabilities
from below to total error $\delta^4/10^6$ and move the remaining
mass to zero, preserving symmetry. The added $L^2$ error is at
most $32\delta/10^3$. These probabilities need only polynomial
work in $1/\delta$. Integrate the normal density by rectangles
using its bounded derivative, with the two outer masses found by
symmetry and subtraction. Taylor's formula on the clipped range
gives inverse-polynomial accuracy with polynomial degree and bit
length. Use independent copies at each step and rationals
$|a_i-\sqrt{d_i}|\le\delta$.

\paragraph{A common transition program.}
At each step use joint probabilities for the preceding state $x$,
the fresh bin $B_i$ and the next state $y$. Start at zero and
identify state marginals across adjacent steps. The $(x,B_i)$
marginal is the state law times the bin probabilities. Use grids
of spacing at most $\delta$ including the endpoints and zero.
Impose $|\E[y-x\mid x]|\le2\delta$, multiplied by the mass of
$x$ to give two linear constraints. Omit this condition at the
first row step, where the mean is free.

First round the states of a true martingale and couple the Gaussian
innovations to the bins. The two state errors give the allowed drift
even after conditioning on the rounded preceding state. Conversely,
simulate the transitions using fresh coupled inputs and independent
uniforms. If $S_i$ is the simulated state and $\mathcal H_i$ the
history, set $X_i=\E[S_n\mid\mathcal H_i]$. Then
$X_i-S_i=\sum_{j>i}\E[S_j-S_{j-1}\mid\mathcal H_i]$ has magnitude
at most $2n\delta$ by the drift constraints. This holds from $i=0$
for columns and $i=1$ for rows. The next Gaussian is independent
of $\mathcal H_i$.

\paragraph{Columns.}
Use a symmetric grid on $[-1,1]$ with terminal signs. Require
$\E y^2\ge t_i-3\delta$ and symmetry under simultaneous reflection
of $(x,B_i,y)$. Maximize $\sum_i w_i\E B_i y$.
Symmetrizing an optimal Gaussian chain preserves the value.
Symmetric rounding gives feasibility and costs at most $3\delta$
for $w\in\mathcal W$ by Cauchy--Schwarz.

Conversely $X_0=0$ by symmetry. The common estimate yields
$\E X_i^2\ge t_i-(4n+3)\delta$ and changes the correlations by at
most $(2n+1)\delta$. Mix in a proportion
$\eta=(4n+3)\delta/(1-t_{n-1})\le1$ of the chain revealing a
sign at step one. This restores \eqref{eq:early} since
$\eta(1-t_i)\ge(4n+3)\delta$, changing correlations by at most
$2\eta$. Conditional rearrangement and downward closure allow
their positive parts. Thus the positive parts $\widehat g_i$
of the program correlations are within $(2n+1)\delta+2\eta$
in maximum norm of an admissible vector. Taking $\delta$ inverse
polynomial makes this distance and $|w\cdot\widehat g-C_+(w)|$
at most $\epsilon$.

\paragraph{Rows.}
Use $[0,L]$ with no extra constraints. Minimize
$\sum_i\lambda_i e_i^{\rm lp}$ for given nonnegative rational
weights, where $e_i^{\rm lp}=\E(y-x-a_iB_i)^2$. The squared
quantity is constant at each triple, so the objective is linear.
For any $0\le Y\le L$ round its conditional means at positive
times, using $x=0$ at the first step. Then
$|\sqrt{e_i^{\rm lp}}-u_i(Y)|\le5\delta$ by the coupling and
the two state errors.

Conversely project the simulated terminal state onto the Gaussian
inputs alone, obtaining a common $Y\in[0,L]$. Each residual is
the projection of the corresponding residual of $X$ because
future inputs are independent of the past. The first uses $X_1$
in full. Contraction, the two errors of at most $2n\delta$ and
$\|a_iB_i-\sqrt{d_i}G_i\|_2\le3\delta$ give
\begin{equation}\label{eq:rowlperr}
 u_i(Y)\le\sqrt{e_i^{\rm lp}}+(4n+3)\delta .
\end{equation}
Both programs use polynomially many triples and rational
coefficients of polynomial bit length.
\subsection{Simultaneous optimization of the scales and weights}

Set $D=L+3$, $0<\epsilon<1$, and let $s\in[\epsilon,D]^n$,
$w\in\mathcal W$. For $0\le Y\le L$ define
\[
 H_i(Y,s)=\tfrac12(s_i+u_i(Y)^2/s_i),\qquad
 F(s,w)=b\min_Y w\cdot H(Y,s)-C_+(w).
\]
The function $F$ is convex in $s$ by joint convexity of the
perspectives in $(Y,s)$, and concave in $w$ as an infimum of
linear functions. Let $V=\min_s\max_w F(s,w)$. Then
\begin{equation}\label{eq:rowreturn}
                 \Theta_L(b)\le V\le\Theta_L(b)+2\epsilon .
\end{equation}
Indeed $H_i\ge u_i$. For the reverse bound take the common row
and column at $\rho=\Theta_L(b)$ and put
$s_i=\max(\epsilon,u_i(Y))$. Then $H_i\le u_i+\epsilon$
simultaneously, so these scales work for every $w$.

\paragraph{Two linear programs per step.}
Let $Y_*$ minimize $w\cdot H(Y,s)$ and let
$\lambda_i=w_i/(2s_i)$. A subgradient of $F$ in $s$ has entries
$p_i=b w_i(1-u_i(Y_*)^2/s_i^2)/2$. This follows from the joint
tangent inequality because its $Y$ term is nonnegative by
optimality. Use the row program with weights $\lambda$.
Write $\widehat H,\widehat p$ for the expressions using
$e_i^{\rm lp}$ in place of $u_i^2$, and use the column program
to obtain $\widehat g$ at tolerance $\epsilon$.
Put $r=b\widehat H-\widehat g$ and $\widehat F=w\cdot r$.

The estimate must allow zero weights and nonunique row minimizers.
Recall $P_i=\E_i(Y-Z_n)$ from Section~\ref{sec:gridconvex} and put
$A_1(Y)=P_1$, $A_i(Y)=P_i-P_{i-1}$ for $i\ge2$, so
$\|A_i(Y)\|_2=u_i(Y)$. For the common projected row $Y$ set
$\tau=40nD\delta/\epsilon$. The two approximation bounds give
\[
 \left|\sum_i\lambda_i(e_i^{\rm lp}-u_i(Y_*)^2)\right|\le\tau,\quad
 \sum_i\lambda_i|e_i^{\rm lp}-u_i(Y)^2|\le3\tau,\quad
\sum_i\lambda_i\|A_i(Y)-A_i(Y_*)\|_2^2\le2\tau .
\]
Indeed all norms are at most $D$. Rounding $Y_*$ bounds the
program minimum from above. Equation~\eqref{eq:rowlperr} bounds
the weighted negative part of $e_i^{\rm lp}-u_i(Y)^2$ by $\tau$,
giving the first two bounds by optimality. Expanding the weighted
squares at $Y_*$ and dropping the nonnegative linear term gives
the third. Cauchy--Schwarz now gives
\[
 \|\widehat p-p\|_2\le (b/\epsilon)
       \left(3\tau+2D\sqrt{2\tau\sum_i\lambda_i}\right).
\]
Choose $\delta$ inverse polynomial so that this is at most
$\epsilon/(1+D\sqrt n)$, $\tau\le\epsilon$ and
$(4n+3)D\delta/\epsilon\le\epsilon$, as well as meeting the column
tolerance. Then $|\widehat F-F|\le3\epsilon$.
By \eqref{eq:rowlperr}, $H_i(Y,s)\le\widehat H_i+\epsilon$.
The nearby admissible column therefore gives
$F(s,w')\le w'\cdot r+3\epsilon$ for every $w'$.
Together with the subgradient bound this yields, for all $s',w'$,
\[
 F(s,w)-F(s',w)\le\widehat p\cdot(s-s')+\epsilon,\qquad
 F(s,w')-F(s,w)\le r\cdot(w'-w)+6\epsilon .
\]

\paragraph{Iteration count and bit lengths.}
Both feasible sets have diameter at most $R=2+nD$. Project
$s-\gamma\widehat p$ onto the box and $w+\gamma r$ onto the simplex.
Before projecting, round each direction to a fixed rational mesh
with norm error at most $\epsilon/(1+R)$. The rounded directions have
norm at most $K=10nD^2/\epsilon^2$. Choose the step size
$\gamma=\epsilon/K^2$ and run $J=\lceil R^2 K^2/\epsilon^2\rceil$ rounds.
For either rounded direction $h$ and Euclidean projection $\Pi$,
the step $x^+=\Pi(x-\gamma h)$ satisfies, for each feasible $z$,
\[
  2\gamma h\cdot(x-z)\le
  \|x-z\|^2-\|x^+-z\|^2+\gamma^2K^2 .
\]
Summing over $J$ rounds bounds the mean linear error by
$R^2/(2\gamma J)+\gamma K^2/2\le\epsilon$. Rounding costs at most
another $\epsilon$. For the box, compare with a minimizer of
$\max_w F(s,w)$. For the simplex, compare with a maximizing weight
at the average scale and use convexity in $s$. Together these bounds
place the mean of $F$ between $V-8\epsilon$ and $V+3\epsilon$.
The mean of $\widehat F$ therefore approximates $\Theta_L(b)$
within $16\epsilon$ by \eqref{eq:rowreturn}.

Projection onto the box clips each coordinate. Projection onto the
simplex subtracts a common offset found by sorting and takes positive
parts \cite{WCP}. Start from rational points with a small common
denominator. With the mesh and step size fixed, each simplex
projection increases the common denominator by a factor of at most
$n$. Its bit length stays polynomial, as do the input and output
bit lengths of both linear programs.

\begin{proof}[Completion of the proof of Theorem~\ref{th:gridpoly}]
Scan rational $b$ from $1/2$ to $2$ in steps $1/(2m)$, taking
$\epsilon=m^{-9}/16$ to approximate $\Theta_L(b)$ within $m^{-9}$.
By \eqref{eq:polyrowcap} all grid points up to $\sqrt{\areg}>1/2$
pass the test that the reported value is at most $5m^{-9}$.
The largest passing point $\widehat b$ satisfies
$\Theta_L(\widehat b)\le6m^{-9}$, so
\eqref{eq:polybuffer} and \eqref{eq:polygrid} give
\[
 \frac{q^4(1-24m^{-4})^2}{(1+2/m)^2}\widehat b^2
      \ \le\ \alpha_{\rm reg}\
      \le\ (\widehat b+1/(2m))^2 .
\]
Its length is at most $64/m$ by elementary expansion
or the inequalities $1-q^4\le4/m$ and
$1-(1+2/m)^{-2}\le4/m$. Take $m=64k$.
All the inverse tolerances and sizes are polynomial in
$k$. Rational linear programs can be solved in time polynomial
in their bit length \cite{GLS}, which proves the theorem.
\end{proof}

\section{Lower bound at density 0.7624006147}\label{sec:lower}
To prove Proposition~\ref{prop:lower}, we construct the row and column
laws from the integer tables and verify the continuation test. The
reserve in the initial row law gives a positive margin in every row.

\paragraph{Initialization.}
At $a=0.7624006147$ we use a positive nondecreasing Lipschitz $U$
whose slopes may exceed one. We still have $\E\Delta>0$ for
\eqref{eq:sptime} and $\Delta'\ge-\sqrt Q$ for nonnegative volatility.
Strict tests in \eqref{eq:splitamp} give AMP contraction.

\subsection{A forward equation for the rows}\label{sec:forward}
Fix columns with affinity $h$ in \eqref{eq:fp}. Take weakly continuous
normalized row laws $\nu_u$ of finite second moment and nonnegative
rates $L_u$ of uniformly bounded mass satisfying
\begin{equation}\label{eq:twofp}
   \frac d{du}\int f\,d\nu_u=\frac12\int f''\,dL_u
\end{equation}
weakly for smooth compactly supported tests. Assume $\nu_1$ is
supported on the nonnegative half-line and
\begin{equation}\label{eq:rowD}
 a\,\mathcal D(\nu_u,L_u)\le h(u)^2,\qquad
 \mathcal D(\nu,L)=\int
      (\sqrt{d\nu}-\sqrt{dL})_+^2 .
\end{equation}
For densities $p,q$ in a common measure, the cost
$(\sqrt p-\sqrt q)_+^2=\sup_{z\ge0}\{zp/(1+z)-zq\}$ is convex
and homogeneous of degree one. These hypotheses imply \eqref{eq:capacity}.
\paragraph{Realizing the row laws.}
For $R>0$, project onto the circle of circumference $2R$.
A cutoff argument permits periodic tests because the state and
space-time rate measures are finite. Convolve both measures with
the same smooth approximate identity. Then replace a fraction
$\epsilon$ of the state law by uniform mass and multiply the rate
by $1-\epsilon$. These operations preserve \eqref{eq:twofp}.
The common Markov kernel cannot increase the convex homogeneous
cost. Since the uniform mass has zero rate, the resulting cost is
at most $\mathcal D(\nu_u,L_u)+\epsilon$ almost everywhere.

Let $\sigma_u^2$ be the ratio of the smoothed rate and state
densities evaluated along the lifted martingale $Z$, with periodic
extension. The state density is bounded below and the spatial
derivatives are bounded, so Section~\ref{par:realize} gives such
a $Z$ projecting to the smoothed laws. Its expected integrated
variance is bounded by the original integrated rate mass, and
$\E(1-\sigma_u)_+^2$ equals the smoothed cost.

Couple the initial representative $Z_0\in[-R,R)$ to $Y_0\sim\nu_0$ by
wrapping after adding smoothing noise of vanishing support,
using an independent uniform point for the added mass.
For $R\to\infty$ and $\epsilon R^2\to0$ this gives
$\|Z_0-Y_0\|_2\to0$ by square integrability. Likewise the
terminal representative has vanishing expected negative part
since $\nu_1$ is supported on $[0,\infty)$. The lift has the
same property since the mean winding error is at most
$2\E[|Z_1|\one_{\{|Z_1|\ge R\}}]=O(1/R)$ by the variance bound.

Apply \eqref{eq:volclip} with $\mathcal G_0=\sigma(Y_0)$.
The projected volatility lies in $[0,1]$ with mean squared distance
to one at most $\mathcal D(\nu_u,L_u)+\epsilon$. Replacing
$\E[Z_0\mid Y_0]$ by $Y_0$ costs at most $\|Z_0-Y_0\|_2$ in $L^2$,
so the expected terminal deficit still tends to zero.

On the common space of $Y_0$ and an independent Brownian motion,
take a weak $L^2$ subsequential limit of the volatilities.
Predictability and the interval constraint are weakly closed.
The stochastic integral is bounded linear and expected deficit is
convex continuous, so weak lower semicontinuity gives a nonnegative
endpoint. Applying it to the squared distance to one integrated
against each nonnegative continuous time weight gives the a.e.\
bound in \eqref{eq:capacity} by \eqref{eq:rowD}.

\subsection{Column masses and the Green kernel}\label{sec:flow}
For $Q\le t<1$ put $r_*=1-Q$, $R=1-t$, $u=(t-Q)/r_*$
and $\tau=\log(r_*/R)$. Dots denote $\tau$-derivatives.
Set $\omega(x)=1-x^2$ on $[-1,1]$ and choose even positive densities
$\lambda_\tau$ with $\int\omega\lambda_\tau=1$.
Interpolate them by cubics in $\tau$ on a finite grid and
hold the last density fixed thereafter. Require
$r_*\int\lambda_0=1$. Put
\begin{align}
 D_\tau&=\lambda_\tau-\partial_\tau\lambda_\tau,\qquad
 K_\tau(x)=\int_{-1}^1(1-|x-y|-xy)D_\tau(y)\,dy,\label{eq:green}\\
 \mu_t&=R\lambda_\tau(x)\,dx+
        \left(1-R\int\lambda_\tau\right)
                         (\delta_{-1}+\delta_1)/2 .\label{eq:mu}
\end{align}
In \eqref{eq:mu}, $t$ is original time and $K_\tau(x)\,dx$ is
$K_u$ in \eqref{eq:fp}. We verify $K_\tau>0$ in the interior and $\int D_\tau>0$.
Since $d\tau/dt=1/R$, the interior mass starts at one and has
derivative $-\int D_\tau$. The kernel in \eqref{eq:green} vanishes
at the endpoints, integrates to $1-y^2$ in $x$ and has second
derivative $-2\delta_y$. Thus $\int K_\tau=\int\omega D_\tau=1$.
Integration by parts, including the two endpoint atoms, gives
\begin{equation}\label{eq:flowfp}
     \frac d{dt}\int f\,d\mu_t=\frac12\int f''K_\tau\,dx
                   \qquad(f\in C^2([-1,1])).
\end{equation}
In particular the intended squared speed and normalized budget are
\begin{equation}\label{eq:flowbudget}
 W(t,x)=\frac{K_\tau(x)}{R\lambda_\tau(x)},\qquad
 \frac{(\int\sqrt W\,d\mu_t)^2}{R}
      =\left(\int\sqrt{\lambda_\tau K_\tau}\,dx\right)^2 .
\end{equation}
Set $W(t,\pm1)=0$. Here $W$ denotes a scalar variance function.
On each time interval use the same Bernstein basis for both
densities. On rescaling to $z\in[0,1]$, its degree-$d$ elements
$\binom dj z^j(1-z)^{d-j}$ are nonnegative and sum to one.
We use standard subdivision and degree elevation \cite{Farouki}.
Suppose all coefficients of both densities
are nonnegative. Joint concavity of the geometric mean then gives
a lower bound on the integral. For each index, integrate the
geometric mean of the two corresponding coefficients and interpolate
the resulting values in the same Bernstein basis.

\paragraph{Spatial cells.}
On the positive half, use grid points
$0=x_0<\cdots<x_n=1$, intervals of widths $d_i=x_{i+1}-x_i$,
and $A_i=1-(x_i^2+x_i x_{i+1}+x_{i+1}^2)/3$.
Let $u_i=u_i(\tau)>0$ sum to one and set
$\lambda_\tau=u_i/(2d_i A_i)$ on cell $i$ and its reflection.
Put $k_i=u_i-\dot u_i$, $P_i=\sum_{j<i}k_j/A_j$ and
$v_i=2K_\tau(x_i)$. The quadratic Bernstein coefficients of
$2K_\tau$ and the recursion for $v_i$ are
\[
        v_i,\quad v_i-d_iP_i,\quad v_{i+1},\qquad
        v_i=v_{i+1}+2d_iP_i+d_i k_i/A_i,\quad v_n=0 .
\]
Indeed the derivative of $2K_\tau$ at $x_i$ is $-2P_i$.
The check requires the first two coefficients to be strictly
positive and $P_n>0$ at every time Bernstein coefficient, including
the constant continuation. The last coefficient is nonnegative.
Concavity of the square root in the spatial Bernstein weights
gives the explicit affinity lower bound
\begin{equation}\label{eq:afflb}
 \int\sqrt{\lambda_\tau K_\tau}\,dx
 \ge \frac13\sum_{i=0}^{n-1}\sqrt{d_i u_i/A_i}
       \left(\sqrt{v_i}+\sqrt{v_i-d_iP_i}+\sqrt{v_{i+1}}\right).
\end{equation}
\subsection{A row density with two exit points}
Write the original margin as $Y=b+\sqrt R\,y$ for fixed $b>0$.
After leaving a bounded interval, the mass follows the same diffusion
regardless of which end it crossed. Let $n_\tau$ be the law of $y$
and $l_\tau$ the pushforward of the variance rate measure under this
change of coordinates. These measures must satisfy
\begin{equation}\label{eq:jrow}
    \partial_\tau n_\tau
          =-\tfrac12\partial_y(y n_\tau)
                     +\tfrac12\partial_{yy}l_\tau .
\end{equation}
Indeed $dt=R\,d\tau$, and scaling a second derivative contributes
$1/R$. At normalized time $u$ the margin $(Y-b)/\sqrt{r_*}$
satisfies the row equation of Appendix~\ref{sec:forward}. The common pushforward
leaves the cost in \eqref{eq:rowD} unchanged at each time.

Fix a switch time $T>0$ and $.300<m<B$. Until $\tau=T$ use
a population of density $R\eta_\tau(y)$ supported on $[m,B]$.
It can lose mass over time. Write its rate as
$l_\tau^{(0)}=R k_\tau(y)\,dy$ and define on this interval
\begin{equation}\label{eq:flux}
 P_\tau(y)=2\int_m^y(\dot\eta_\tau(z)-\eta_\tau(z))\,dz,\qquad
 k_\tau(y)=\int_m^y(z\eta_\tau(z)+P_\tau(z))\,dz .
\end{equation}
Use zero to the left. To the right extend $k_\tau$ linearly
to zero at $C=B+L$, $L>0$, then by zero. We require
\[
    \eta_\tau\ge0,\qquad k_\tau\ge0,\qquad
                       P_\tau(B)+k_\tau(B)/L\le0.
\]
The two exit points $B$ and $C$ receive mass at rates per unit
logarithmic time
\begin{equation}\label{eq:outflow}
   \frac R2[-P_\tau(B)-k_\tau(B)/L],
           \qquad \frac R{2L}k_\tau(B),
\end{equation}
respectively. To verify the equation, on $(m,B)$
the flux $k_\tau'-y\eta_\tau$ is $P_\tau$ and has no
jump at any internal density discontinuity. It vanishes at $m$.
On $(B,C)$ it equals $-k_\tau(B)/L$. Thus the right side of
\eqref{eq:jrow} for the first population has precisely two
additional atoms, with the displayed nonnegative coefficients.
These atoms supply the two new populations. Their total rate
equals the rate of decrease of $R\int\eta_\tau$. Continuity of
$k_\tau$ rules out derivatives of point masses.

\paragraph{Diffusion after exit.}
The continuation table specifies the volatility $\sigma_1$ and a positive
$C^1$ piecewise quintic $H$ on the 170 cells with knots $z_i=.275+.025i$.
For $\sigma_1$, divide the volatility entries by $10^7$ and interpolate
linearly. This gives zero through $.300$ and one from $y_*=4.525$ on.
For $H$, divide the coefficient array by $10^{15}$
and read six consecutive numbers $b_0,\ldots,b_5$ starting at
index $4i$ for cell $i$. Its Bernstein coefficients are
\[
    (b_0,b_0+b_1,b_2,b_3,b_4-b_5,b_4).
\]
For the final cell the trailing $b_5$ is supplied by
$b_4(2/y_*-y_*)\cdot.025/5$. Extend $H$ to the right by
$H(y_*)(y/y_*)^2\exp((y_*^2-y^2)/2)$. Both matching conditions
follow from the formula for the endpoint derivatives.
Using these coefficients we check
\begin{equation}\label{eq:stationary}
 H\ge(1-\sigma_1)^2,\qquad
 H+y H'/2+\sigma_1^2H''/2\le0 .
\end{equation}
On each bounded cell, we check the first inequality coefficient by
coefficient and the second at both zero and the prescribed volatility.
This entails $2\cdot170\cdot6=2040$ comparisons of differential
coefficients in exact rational arithmetic. On the unbounded interval,
the second left side divided by $H$ is $-1/2+1/y^2$. Hence for
the diffusion $dy=y\,d\tau/2+\sigma_1(y)\,dW_\tau$ driven by Brownian motion $W$,
$e^\tau H(y_\tau)$ is a supermartingale. Piecewise It\^o applies
because the derivatives match at the knots. The zero-volatility
boundary at $.300$ is inward pointing.

Start the stationary rule upon exit, at time zero for the initial
atom at $B$, and at $T$ for the remaining density in place.
Integrating these laws against the entry fluxes \eqref{eq:outflow}
adds exactly the two source atoms of \eqref{eq:jrow}. The total law is continuous at the switch and has mass
one. The rate mass is uniformly bounded by compactness in the
first phase and $\sigma_1\le1$ afterwards. After $T$ the original
margin is a bounded-volatility martingale above $b$ by the barrier,
so its terminal law exists and is supported on $[b,\infty)$.

The function under the integral defining $\mathcal D$ in
\eqref{eq:rowD} is convex and homogeneous of degree one, hence
subadditive. A population starting at $z$ at log time $s$
contributes at most $e^{s-\tau} H(z)$ per unit starting mass
to $\mathcal D$ at $\tau\ge s$, by the stationary test.
Use $B\ge4.525$, so that $H(C)\le H(B)$.
At most unit mass reaches the exits, including the initial atom.
With $\epsilon_{\rm out}=a e^T H(B)/r_*$ this gives
\begin{align}
 \frac aR\mathcal D(n_\tau,l_\tau)&\le
    \epsilon_{\rm out}+
   \begin{cases}
    a\displaystyle\int_m^B
       (\sqrt{\eta_\tau}-\sqrt{k_\tau})_+^2\,dy,&\tau<T,\\
    a\displaystyle\int_m^B H(y)\eta_T(y)\,dy,&\tau\ge T.
   \end{cases} \label{eq:jcost}
\end{align}
On $(B,C)$ the first population has zero state mass, so its
rate costs zero in \eqref{eq:rowD}. Appendix~\ref{sec:forward}
converts these data into an admissible row control.

\subsection{Initialization from the mass tables}
Divide the grid points and masses in the initialization table
by $10^{22}$. For the initial absolute column masses $m_i$
put $r_*=\sum_i m_i A_i$, $Q=1-r_*$ and $u_i=m_i A_i/r_*$.
Let $f$ be the Gaussian quantile of $\mu_Q$. Each column cell and its
reflection each have mass $m_i/2$. Write $M_i(\tau)$ for the mass
of row cell $i$ under $\eta_\tau$. Initially the law of $y$ assigns
mass $n_i=r_* M_i(0)$ to the corresponding cell and mass $1-\sum_i n_i$ to $B$.
If $D$ is its Gaussian quantile, set $U(\sqrt QG)=b+\sqrt{r_*}D(G)$.

Both quantiles $F=f,D$ are continuous, monotone and Lipschitz.
A uniform cell of width $d$ and mass $p$ corresponds to Gaussian
cuts $l,r$ obtained by applying $\Phi^{-1}$ to the cumulative
probabilities. There $F'=(d/p)\phi$, while on an atom $F'=0$.
With $[g(x)]_l^r=g(r)-g(l)$ and $\operatorname{erf}(x)=2\Phi(\sqrt2\,x)-1$,
integration of $\phi^2$ and $\phi^3$ gives
\[
 c_F=\E GF(G)=\sum\frac{d}{4\sqrt\pi\,p}
   [\operatorname{erf}(x)]_l^r,\quad
 J_F=\E F'(G)^2=\sum\frac{d^2}{4\sqrt3\,\pi p^2}
   [\operatorname{erf}(\sqrt{3/2}\,x)]_l^r .
\]
The sums run over the uniform cells. For the column, $c=c_f$.
With $M_j^*=\E D(G)^j$ computed by uniform integration and the
atom, the tests use
\begin{align*}
 E_\Delta&=b^2+2b\sqrt{r_*} M_1^*+r_* M_2^*+Q
                         -2\sqrt{Qr_*}\,c_D,\\
 D_S&=\E(\Delta')^2/Q=1-2\sqrt{r_*/Q}\,c_D+(r_*/Q)J_D .
\end{align*}

\subsection{Finite checks and numerical bounds}
We take reserve $b=10^{-6}$, switching time $T=17$ and exit spacing
$L=100$. The grid has 920 positive column cells and 1784 row cells,
the latter spanning $m=.35$ to $B\in(8.449,8.451)$. Dividing the
integer time array by $1000$ and retaining the even indices gives
61 intervals from $0$ to $19$. The continuation table specifies the
remaining Bernstein controls in units of $10^{-22}$. Adjacent intervals
share endpoints.
Use cubics for columns and quadratics for rows before $T$.

On an interval of length $\ell$, degree-$d$ coefficients $P_j$
give derivative coefficients $d(P_{j+1}-P_j)/\ell$.
Degree elevation from $e-1$ to $e$ gives
$(j/e)P_{j-1}+(1-j/e)P_j$, omitting zero-weight terms. Elevate
masses and derivatives to degree three, then bisect each interval
by de Casteljau's algorithm. Apply the column Green kernel and
row flux formulas coefficientwise.

On row cell $[y_i,y_{i+1}]$ put $d_i=y_{i+1}-y_i$ and
$\eta_\tau=M_i/d_i$. At each time Bernstein coefficient, obtain
$\dot M_i$ by differentiation and elevation to degree three.
Write $P_i,k_i$ for the corresponding coefficients of
$P_\tau(y_i),k_\tau(y_i)$ in \eqref{eq:flux}. From $P_0=k_0=0$ compute
\begin{align*}
 P_{i+1}&=P_i+2(\dot M_i-M_i),\\
 k_{i+1}&=k_i+(y_i+d_i/2)M_i+d_i(P_i+P_{i+1})/2,\\
 k_{i,0}&=k_i,\qquad
 k_{i,1}=k_i+(y_i M_i+d_iP_i)/2,\qquad k_{i,2}=k_{i+1}.
\end{align*}
These are the exact spatial Bernstein coefficients of the
quadratic $k_\tau$ by \eqref{eq:flux}. Check positivity of all
cell masses on $[m,B]$, nonnegativity of the rate coefficients
and the exit inequality at each time coefficient. Convexity in
the spatial and temporal Bernstein weights bounds the first cost
in \eqref{eq:jcost}, excluding $\epsilon_{\rm out}$, by a cubic
in time with coefficients
\[
     \frac a3\sum_{i,j}
          (\sqrt{M_i}-\sqrt{d_i k_{i,j}})_+^2 .
\]
For the second cost integrate the Bernstein polynomials of $H$
on each intersection with a row cell, using the mean of the
restricted coefficients. Above $4.525$ use the decreasing
analytic continuation of $H$, bounding its integral by 128
left rectangles on the part of each cell there.

For \eqref{eq:afflb} and the row bound, bisect twice in space.
Each bisection replaces $(l,z,r)$ by $(l,(l+z)/2,w)$ and
$(w,(z+r)/2,r)$, where $w=(l+2z+r)/4$. Average the subcell
bounds using the original cell mass and width. On each half
interval, square the cubic affinity lower bound and subtract the
cubic row cost bound (including $\epsilon_{\rm out}$) elevated to
degree six. Check every coefficient on both sides of the switch.
There are 122 polynomial comparisons and a final constant comparison.
\begin{figure}[!t]
\centering
\includegraphics[width=\linewidth]{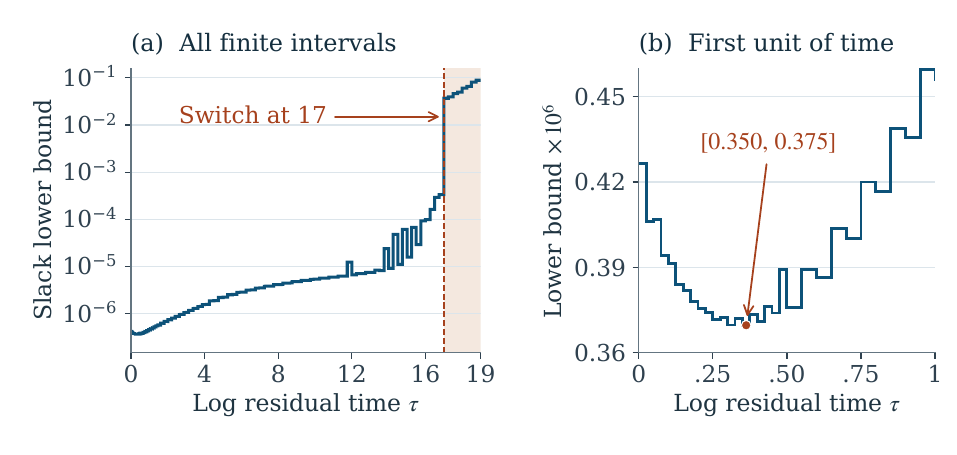}
\caption{Lower bounds on normalized slack at $0.7624006147$.
Each segment shows the least of seven Bernstein coefficients on
a half interval. The right panel enlarges the first unit of log
residual time. The constant tail after $\tau=19$ is checked
separately.}\label{fig:slack}
\end{figure}
At $a=0.7624006147$ the normalized slack exceeds
$3.69\cdot10^{-7}$ before $T$ and $0.001436$ afterwards.
The tightest lower bound occurs on $[0.350,0.375]$
(Figure~\ref{fig:slack}). The normalized row cost after $T$ is
below $5.481823$. With exact rational arithmetic and 192-bit Arb
balls we also obtain
\begin{align*}
 0.25402081&<r_*<0.25402082,&
                  \epsilon_{\rm out}&<5.53\cdot10^{-8},\\
 0.76240061478&<c^2/E_\Delta<0.76240061479,&
 0.99999899990&<J_fD_S/E_\Delta<0.99999899991.
\end{align*}

\begin{proof}[Proof of Proposition~\ref{prop:lower}]
The two ratios above give the strict initialization tests.
By \eqref{eq:flowbudget} the normalized column budget is $h^2/R$.
The comparisons with \eqref{eq:jcost} therefore give \eqref{eq:rowD}
for $(Y-b)/\sqrt{r_*}$. Appendix~\ref{sec:forward} supplies a control
with nonnegative endpoint. Adding $b/\sqrt{r_*}$ to this normalized
row recovers the initial law \eqref{eq:splitinit} without changing its
volatility. Section~\ref{sec:hssinit} gives $d(a)=0$.

All strict tests, including the constant tail, persist at some
$a_1>a$ by continuity. Compute the Lipschitz quantiles by Gaussian
probabilities and linear interpolation. Choose the LP floor in
Section~\ref{sec:amp} strictly between $b$ and $b+\sqrt{r_*}\,m$.
For rounding, use $(Ax-b\one/2)/\sqrt{r_*}$ and translate the
prescribed law by the same amount. The translation preserves the
increments and leaves a reserve of $b/(2\sqrt{r_*})$.
Proposition~\ref{prop:implement} gives a positive final margin in these
coordinates, hence a margin of at least $b/2$ in the original units
for every $\alpha\le a$.
\end{proof}

\section{Upper bound from a nonnegative martingale}\label{sec:upper}
A nonnegative martingale turns the constraints in \eqref{eq:carry}
into a scalar inequality. Two coupled Gaussian recursions evaluate
the two sides and yield the upper bound in Section~\ref{sec:bounds}.
Appendix~\ref{app:intervals} bounds the numerical errors.

\subsection{Testing the inequalities on remaining intervals}

Let $Z$ be standard Brownian motion and $0<T<1$. For constant $x$
and square-integrable predictable $w$ of either sign, suppose
$H_T=x-\int_0^T w_s\,dZ_s\ge0$ almost surely. Put $v(s)=\|w_s\|_2$.
On a separate space take a standard normal $G$ and an independent
Brownian motion $W$. Define $\mathcal Z_T=xG+\int_0^T v(s)\,dW_s$.
Let $P$ range over terminal signs in the filtration of $W$ with
$G$ known at time zero, and write $P_s=\E_s P$. For continuous
nondecreasing $\gamma$ on $[0,T]$ put
\[
      \mathcal V(x,v,\gamma)=\sup_P\left\{
\E P\mathcal Z_T-\tfrac12\int_{(0,T]}(1-\E P_s^2)\,d\gamma(s)
                                     \right\}.
\]
Extra independent randomness cannot improve the supremum.
Reveal it at time zero to increase the conditional second moments,
then average over the seed.

For every feasible load $a$ in \eqref{eq:carry},
\begin{equation}\label{eq:matchbound}
  \sqrt a\int_0^T\E w_s\,ds
       \le \mathcal V(x,v,\gamma)
                   +\frac12\int_{(0,T]}(1-s)\,d\gamma(s).
\end{equation}
Write the feasible row as $\bar Y_s=\bar x+Z_s+\int_0^s\bar v_l\,dZ_l$
and put $b(s)=a\E\bar v_s^2$. Since $\bar Y_T=\E_T\bar Y_1\ge0$,
the isometry gives
\[
 0\le\E[H_T\bar Y_T]
    =x\bar x-\int_0^T \E[w_s(1+\bar v_s)]\,ds .
\]
By Cauchy--Schwarz the left side of \eqref{eq:matchbound} is at
most $x\sqrt a\,\bar x+\int_0^T v(s)\sqrt{b(s)}\,ds$.
Partition $[0,T]$ at $0=s_0<\dots<s_l=T$ with
mesh $\delta=\max_i(s_i-s_{i-1})$.
As in Theorem~\ref{th:gridconvex}, take the last $\tau_i\ge s_i$
with $\int_{\tau_i}^1 c=\int_{s_i}^T b$. Such times exist by
\eqref{eq:carry}. Thus $\tau_l=1$ and $\int_0^{\tau_0} c\ge a\bar x^2$.

Use Lemma~\ref{lem:coupling} to generate the successive column
states. Use $G$ on the initial interval, then the normalized
integrals of $v\,dW$ on the partition cells (the normalized
Brownian increment at zero variance). Equal column times give
identity transitions. For the terminal sign $P$, the conditional
means at $s_i$ are the states, so $\E P_{s_i}^2=\tau_i\ge s_i$.
Their respective covariances with the fresh normals are at least
$\sqrt a\,\bar x$ and $\sqrt{\int_{s_{i-1}}^{s_i} b}$.
Cellwise Cauchy--Schwarz gives $\E P\mathcal Z_T\ge
x\sqrt a\,\bar x+\int_0^T v\sqrt b\,ds$.
Between knots $\E P_s^2\ge s-\delta$ by monotonicity.
Letting $\delta\downarrow0$ proves \eqref{eq:matchbound}.

\subsection{Two coupled Gaussian recursions}
The row and column recursions share a sequence of slopes. Both
use the logarithmic Gaussian averages of the Parisi functional
\cite{AC,JT}.
Let $0=t_0<\cdots<t_n=1$ and let $m(t)=m_i$ on $(t_{i-1},t_i)$
with $m_1=0$, $m_i\ge0$, and $m_n=L>0$. Put $T=t_{n-1}$ and
$J(t)=\int_t^1 m(u)\,du$. For slope $m>0$ and variance $d\ge0$ use
\[
 \mathcal H_{m,d} f(y)=m^{-1}\log\E e^{m f(y+\sqrt d\,G)}
\]
with ordinary heat averaging at $m=0$. The row value $R(t,y)$ has
terminal data $R(1,y)=0$ for $y\ge0$ and $-\infty$ for $y<0$.
Run it backwards on each interval by $\mathcal H_{m_i,d}$ for elapsed time $d$.
In particular $R(T,y)=L^{-1}\log\Phi(y/\sqrt{1-T})$.
Let $D=-2R(0,0)>0$. Starting at $F_0=0$, define the row field by
\[
  dF_t=dZ_t+m(t)H_t\,dt,\qquad H_t=R_y(t,F_t),\qquad
                 w_t=-R_{yy}(t,F_t).
\]
On each piece the transition from $y$ at $s$ to $z$ at $t$ has
density relative to the free Brownian transition equal to
$\exp(m_i[R(t,z)-R(s,y)])$. For a trial load $a>0$ write
$U(t)=a\E H_t^2$ for accumulated variance and $\beta(t)=a\E w_t$.
From $C(T,y)=L^{-1}\log(2\cosh Ly)$ run the column recursion
backwards with the same slopes and variance increments of $U$. Thus
$C(t_{i-1},\cdot)=\mathcal H_{m_i,U(t_i)-U(t_{i-1})}C(t_i,\cdot)$
for $i<n$. Define the centered column value and the test by
\begin{align}
  \mathcal V_L&=\E C(0,\sqrt{U(0)}G)-\tfrac12\int_0^T m\,dU,
                                                        \notag\\
  \mathcal S_a(m)&=\mathcal V_L-\tfrac12\{aD+\beta(0)\}.
                                                 \label{eq:SD}
\end{align}

\begin{proposition}[A one-sided comparison]\label{prop:upper}
For every such finite list,
\begin{equation}\label{eq:potential}
      \mathcal S_a(m)\ \ge\ (\sqrt{a\areg}-a)D.
\end{equation}
In particular, a negative value excludes the trial load for regular
algorithms.
\end{proposition}

\begin{proof}
\emph{Row identities.}
The equation $R_t+\tfrac12R_{yy}+\tfrac12mR_y^2=0$ and its
first two spatial derivatives give
\[
 dH_t=-w_t\,dZ_t,\qquad U'=a\E w_t^2,\qquad \beta'=m U'.
\]
The row gradient is positive and $0\le w_t\le1/J(t)$. On the
final interval this follows from the truncated normal variance.
For a backward step of length $d$ at slope $m>0$, tilt the
$N(y,d)$ density by $e^{m R(t,\cdot)}$. Its negative log has
curvature between $1/d$ and $1/d+m/J(t)$. By integration by parts,
the covariance of the variable with the negative log derivative
is one. Bounding the secant slopes using an independent copy
therefore puts its variance $V$ between $(1/d+m/J(t))^{-1}$
and $d$. The new curvature $(d-V)/(md^2)$ is in
$[0,1/(J(t)+md)]$. At zero slope simply average. Thus the
identities hold on compact intervals below one by localization
and linear growth of $H$.

We claim
\begin{equation}\label{eq:hierD}
         aD=\int_0^1 m U\,dt=\int_0^1\beta\,dt,\qquad
                         U(1-)=\infty .
\end{equation}
On the final piece, conditional on $F_T=y$, the field is Brownian
motion conditioned on a nonnegative endpoint. Write $r=1-t$,
$\ell=\log\Phi$. Then $H_t=\ell'(F_t/\sqrt r)/(L\sqrt r)$
and $Y_t=F_t+J(t)H_t$ is the conditional mean of this endpoint.
Since $0<\ell'(z)(z+\ell'(z))=-\ell''(z)<1$, the product
$H_tY_t$ lies in $[0,1/L]$ and tends to zero almost surely.
Also $\E R(t,F_t)\to0$. For fixed $F_T$, the conditioned
density puts the bounded factor $-\Phi\log\Phi$ into the numerator
of the expectation of $-LR$, which tends to zero by dominated
convergence. Average over $F_T$ using the integrable bound
$-R(T,F_T)$ from the submartingale property.
The drift of $R(t,F_t)$ is $mH_t^2/2$, giving the first equality.
Hence $(1-t)U(t)\to0$ by monotonicity. Extend $Y_t=F_t+J(t)H_t$
back to zero. The drift cancels, so $dY=dZ+J\,dH$ and
\[
 a\E H_tY_t=J(0)U(0)+\int_0^t(JU'-\beta)\,ds .
\]
Since $J'=-m$, the right side equals
$J(t)U(t)+\int_0^t(mU-\beta)\,ds$. Letting $t\uparrow1$ gives
the second equality. Finally $H_t\to0$ almost surely but
$\E H_t=H_0>0$ for $t<1$, precluding a bounded second moment.

\emph{Column identity.}
For $T<S<1$, write $V(S)$ for the preceding supremum over signs
with field $\mathcal Z_S=\sqrt{U(0)}G+\int_0^S\sqrt{U'}\,dW$ and weight $\beta$.
Apply \eqref{eq:matchbound} at the feasible load $\areg$ to $H_S$
with $\gamma=\beta/\sqrt a$. Multiplying by $\sqrt a$ gives
\[
   \sqrt{a\areg}\int_0^S\E w_t\,dt
\le V(S)+\tfrac12\int_0^S(1-t)\,d\beta(t).
\]
Here $V(S)$ is the expected backward recursion with terminal $|y|$ at $S$
and variance function $U$, less $\tfrac12\int_0^S m\,dU$.
To verify the recursion, take adapted controls $|u_t|\le1$.
Add $\int m u\,dU$ to the field with cost $\tfrac12\int m u^2\,dU$.
It\^o's formula bounds the value by the heat recursion. Equality
holds for the feedback control given by the spatial
derivative. Smooth the absolute value by convex smooth functions
of slope at most one and vanishing uniform error to justify the
feedback. Equivalently write the terminal absolute value as the
supremum over terminal signs $P$. For fixed $P$ the best drift
is $u_t=\E_tP$. Subtracting the centering term gives precisely the
sign supremum, since $d\beta=m\,dU$.

On the final piece the centered terminal datum at $T$ is
\[
 L^{-1}\log\E \exp(L|y+\sqrt d G|)-Ld/2,\qquad d=U(S)-U(T).
\]
Splitting at zero rewrites it as
\[
 L^{-1}\log\!\left(e^{Ly}\Phi(L\sqrt d+y/\sqrt d)
              +e^{-Ly}\Phi(L\sqrt d-y/\sqrt d)\right).
\]
As $d\to\infty$ this tends to $L^{-1}\log(2\cosh Ly)$ and lies
between $|y|$ and that limit since $e^{L|x|}=\max e^{\pm Lx}$.
Dominated convergence gives $V(S)\to\mathcal V_L$.
By \eqref{eq:hierD}, $(1-S)\beta(S)\le\int_S^1\beta\to0$.
Integration by parts gives limit $(aD-\beta(0))/2$ for the
weighted term. The left side tends to $\sqrt{a\areg}D$,
giving \eqref{eq:potential}.
\end{proof}

\subsection{Excluding density 0.7624262932}
The upper-bound table specifies one zero slope
followed by 173 positive slopes. At $a=7624262932/10^{10}$ the
outward-rounded bounds in Appendix~\ref{app:intervals} give
\[
\begin{aligned}
 D&>1.06371340850029,& \E w_0&>0.62554047159328,\\
 \mathcal V_L&<0.64396578698118,&
 \mathcal S_a(m)&<-5.55\cdot10^{-11}.
\end{aligned}
\]
Multiplying all slopes by $c>0$ divides $R,H,w$ and the potential
by $c$ and divides $U$ by $c^2$, leaving the forward field unchanged.
When the last slope is normalized to one, the potential is still
below $-1.42\cdot10^{-15}$. Proposition~\ref{prop:upper} therefore
gives $\areg<0.7624262932$.

\section{Interval arithmetic for the upper bound}\label{app:intervals}
We bound the quadrature and truncation errors at each step of the
two recursions in \eqref{eq:SD}. As in Appendix~\ref{sec:lower},
we use interval arithmetic \cite{Moore} with 192-bit Arb balls \cite{Arb}.

Fix $a=0.7624262932$. The slope is zero up to $Q=0.7454814523228$,
so the initial column variance $U(0)$ and the first heat increment
$U(Q)-U(0)$ combine to $U(Q)$. Reindex the positive slopes as
$m_j$ on $(t_j,t_{j+1})$ for $0\le j\le n=172$, with $t_0=Q$,
$t_n=T$, $t_{n+1}=1$. The upper-bound table gives $r$, the ratios
$\eta_j$ and the coefficients $A_j$ in units of $10^{-13}$.
Then $\tau_j=1-t_j$, $\tau_0=r$, $m_j=A_j/r$ and $m_n=L$.
For $j<n$, $\tau_{j+1}=\eta_j^2\tau_j$ and $d_j=m_j/m_{j+1}\in(1,2)$.
We compute the variances directly from the row gradients.

The integrands have Gaussian decay up to polynomial or linear
exponential factors. Suppose an integrand is analytic in the strip
$|\Im z|\le B$ and has absolute integral at most $C$ on each boundary.
The infinite trapezoidal sum with $N$ nodes per unit length then has
error at most $2C/(e^{2\pi BN}-1)$. To see this, shift each nonzero
Fourier mode to the corresponding boundary and sum the geometric
series. We measure relative errors against the unrounded integral.

\subsection{Positive row kernels}
The row kernels are nonnegative, so they propagate lower bounds
on the second moments of the gradients.
Put $s_n=1$ and $s_j=\sqrt{1-\eta_j^2}$ for $j<n$. In the coordinate
$x=y/\sqrt{\tau_j}$ define $p_j$ at each knot and $K_j$ for $j<n$ by
\[
  p_j(x)=e^{m_j R(t_j,\sqrt{\tau_j}x)},\qquad
  K_j F(x)=\int\frac{\eta_j}{s_j}\phi\left(\frac{\eta_j z-x}{s_j}\right)F(z)\,dz .
\]

Starting at $p_n=\Phi$, differentiation and Gaussian scaling give
\[
   p_j=K_j(p_{j+1}^{d_j}),\qquad
   p_j'=(d_j/\eta_j)K_j(p_{j+1}^{d_j-1}p_{j+1}').
\]

For $0\le j\le i\le n$ put $F_{j,i}(x)=p_j(x)\E[H_{t_i}^2\mid
F_{t_j}=\sqrt{\tau_j}x]$. The tilted kernels give
\[
 F_{i,i}=\frac{(p_i')^2}{p_i m_i^2\tau_i},\qquad
 F_{j,i}=K_j(p_{j+1}^{d_j-1} F_{j+1,i})\quad(j<i).
\]
With $z_0=\sqrt{Q/r}$ we get $\E H_{t_i}^2=\E[F_{0,i}(z_0G)/p_0(z_0G)]$.
Transposing the nonnegative discrete kernels gives all later
lower sums in one pass.

Take $B=.38$, $N=24$ and $\mathcal T=e^{2\pi BN}-1$. For
$|b|\le B$,
\begin{equation}\label{eq:hstrip}
 \frac15 e^{b^2/(2s_j^2)}
   \le \frac{|p_j(x+\mathrm i b)|}{p_j(x)}
   \le e^{b^2/(2s_j^2)} .
\end{equation}

Indeed weight the Gaussian in $K_j$ by $p_{j+1}^{d_j}$ and normalize.
The ratio is the Gaussian exponential factor times the modulus of
the resulting characteristic function. The standardized tilted
variance is at most one by log concavity,
as in Proposition~\ref{prop:upper}. The real part of the centered
characteristic function is at least $1-B^2/(2s_j^2)>1/5$.
The last layer uses the normal truncated to a half-line.
This proves zero-freeness and justifies the analytic powers.
The derivatives $p'_j$ and the off-diagonal $F_{j,i}$ are Gaussian
convolutions of positive functions, so the upper estimate also
holds for them. At the last level $p_n'=\phi$.
For either $p_j$ or $p'_j$ the resulting relative quadrature error is
at most
\[
  e_j=\frac2{\mathcal T}
       \exp\left\{\frac{B^2}{2}
              \left(\frac{\eta_j^2}{s_j^2}+\frac{d_j}{s_{j+1}^2}\right)\right\},
\]

with $s_n=1$ as above. For $F_{j,i}$
use $5e_j$ to account for the denominator in $F_{i,i}$.
For a positive integral $I$ and its infinite sum $S$ the
estimate $|S-I|\le e I$ gives $S/(1+e)\le I\le S/(1-e)$.
Use $e=e_j$ or $5e_j$ as appropriate. This order matters when
only a lower sum is available.

\paragraph{Tail sums.}
We retain the nodes in $[-23,23]$. Since $K_j\Phi=\Phi$, Jensen's
inequality gives $\Phi^{m_j/m_n}\le p_j\le\Phi$ by induction.
Differentiating the identity gives $K_j\phi=\eta_j\phi$, hence
$0<p_j'\le(m_j/m_n)\phi$. For $C_0=m_0/m_n<10^7$, outside the grid
$p_{j+1}^{d_j}$ lies in $[0,\Phi(-23)]$ on the left and
$[1-C_0\Phi(-23),1]$ on the right. Bound the derivative integrand
before its prefactor by $C_0\phi(23)$ there. For the two-sided
bounds on $p_j,p_j'$ we sum at least over the standardized range
$[-26,26]$. Monotonicity bounds the omitted tails by $2\Phi(-26)$
times the global integrand bound. For lower bounds on $F_{j,i}$ we
may drop any nonnegative terms. Interval checks validate the
summation limits proposed in floating point for the two-sided bounds.

For the initial averages retain $|x|\le15$. By \eqref{eq:hstrip}
the relative quadrature error for $\E H_{t_i}^2$ is at most
$50\exp(B^2/(2z_0^2))/\mathcal T$. For $D$ use the lower bound from
$-2\E\log p_0(z_0G)/m_0$, dropping the nonnegative real tails.
The absolute quadrature error on the log average is at most
$2\cdot10^{10}/\mathcal T$. Indeed
$\Lambda(x)=-\log p_0(x)\le10^7(x^2+2)$ by integrating the normal
density over $[|x|,|x|+1]$. The tilted standardized mean has
magnitude at most $\sqrt{2\Lambda}$ by the Gaussian exponential
moment bound, since the log likelihood ratio is at most $\Lambda$.
After centering, the characteristic function has modulus at
most one and real part above $1/5$. Its continuous logarithm has
modulus at most $\log 5+\pi/2$. Thus the shifted log is bounded
by $\Lambda+2\sqrt{2\Lambda}+5$. Integrating against the shifted Gaussian
with $1<z_0<2$ gives the stated error.

Heat propagation before $Q$ and integration by parts give
\[
  \E w_0=-\E \frac{G H_{t_0}}{\sqrt Q},\qquad
  H_{t_0}=\frac{p_0'(z_0G)}{m_0\sqrt r\,p_0(z_0G)} .
\]

Direct evaluation gives $J(0)>1/2$ and $H_{t_0}<2$ at $G=0$.
The curvature bound then gives $H_{t_0}\le2+4|G|$ on the real axis.
Using \eqref{eq:hstrip} for the denominator and the strip bound
for $p_0'$ gives absolute error below $10^4/\mathcal T$ in
$\E w_0$. For $z=15/z_0$, the omitted real nodes are controlled
by the decreasing Gaussian second-moment tail
$2(z\phi(z)+\Phi(-z))$, multiplied by 12 for $GH_{t_0}/\sqrt Q$
and 36 for $H_{t_0}^2$.

\subsection{Choosing upper and lower bounds on the variances}
To bound the column recursion from above, we round the first variance
up and all subsequent variances down. To justify the directions,
write $p_i^{\rm c}=a\E H_{t_i}^2$ and let $q_i$ denote the second
moment of the column gradient at this knot under the forward tilted
kernel for $C$. The centered value satisfies
\[
     2\partial_{p_i^{\rm c}}\mathcal V_L
                   =(m_i-m_{i-1})(1-q_i),\qquad m_{-1}=0 .
\]

Increasing $p_i^{\rm c}$ lengthens the preceding variance step and
shortens the following one. Differentiating the two heat averages
gives the tilted difference of $C_{yy}+m C_y^2$ at slopes
$m_{i-1},m_i$. The $C_{yy}$ terms cancel and centering adds $m_i-m_{i-1}$.
At the last knot use $C_{yy}=L(1-C_y^2)$.
Since $|C_y|\le1$ and the positive slopes decrease, the derivative is nonnegative at the first
knot and nonpositive thereafter. The substituted variances are
strictly increasing by interval evaluation. The segment to the
true vector therefore stays ordered. Integration along this segment proves
that the simultaneous substitutions give an upper bound.

\subsection{Centered column kernels}
With the variance bounds fixed, we evaluate the centered column
recursion and bound the error in its final Gaussian average.
Let $h_i^2$ be the substituted variance, $h_i>0$, and put $b_i=m_i h_i$.
For $i<n$ set $c_i=h_{i+1}/h_i$ and $\sigma_i=\sqrt{c_i^2-1}$.
Write $V_i(x)$ for the column value at $h_i x$ less the remaining
centering terms, divided by $h_i$. Then $Z_i=e^{b_i V_i}$ satisfies
\[
  Z_n(x)=2\cosh(b_nx),\qquad
  Z_i(x)=e^{-b_i^2\sigma_i^2/2}\,
      \E Z_{i+1}((x+\sigma_i G)/c_i)^{d_i}.
\]

Write $\E_{\rm tilt}$ for expectation under the standard normal law
weighted by $Z_{i+1}((x+\sigma_i G)/c_i)^{d_i}$ and normalized.
The unit slope bound and integration by parts give
$\E_{\rm tilt}G^2\le 1+b_i\sigma_i\sqrt{\E_{\rm tilt}G^2}$. Define
\[
 \kappa_i=\frac{b_i\sigma_i+\sqrt{b_i^2\sigma_i^2+4}}2,\qquad
 B_i=1.25\,\sigma_i/\kappa_i\quad(i<n),\qquad B_n=1.4/b_n .
\]

In the strip of width $B_i$ the uncentered characteristic
function has real part at least $1-1.25^2/2>0$. Thus $Z_i$
has no zeros there and its modulus is at most the real-axis
value times $\exp(B_i^2/(2\sigma_i^2))$. At the last layer use
the explicit hyperbolic cosine. Let $1/N_i$ denote the grid spacing
in coordinate $i$. The relative error at the next layer is at most
\[
    \frac{2\exp\{B_{i+1}^2(c_i^2/\sigma_i^2+d_i/\sigma_{i+1}^2)/2\}}
         {e^{2\pi B_{i+1}N_{i+1}}-1},
\]

where $1/\sigma_n^2=0$ by convention. Each mesh is verified separately.
Evenness, convexity and the unit slope bound give the upper
extension $V_i(15)+|x|-15$ outside $[-15,15]$.
Retain standardized Gaussian nodes $|G|\le13+b_i\sigma_i$.
For $x\ge0$ bound the integrand using
$V_{i+1}(y)\le V_{i+1}(0)+|y|$.
After centering and division by $e^{b_i x}$, completing the square
bounds each omitted summand by $e^{b_i c_i V_{i+1}(0)}$ times
the two Gaussian weights shifted by $\pm b_i\sigma_i$.
The last retained nodes already lie beyond both cutoffs.
Monotone tail integration thus gives
$4e^{b_i c_i V_{i+1}(0)}\Phi(-13)$.

Finally integrate $h_0\E V_0(G)$. Direct evaluation gives $V_0(0)<3$,
$b_0>1$ and $B_0<1$. The shifted logarithm adds at most the
Gaussian exponent $B_0^2/(2\sigma_0^2)$ and the modulus of the
logarithm of a characteristic function with the stated positive
real-part bound. The resulting strip error before multiplying by
$h_0$ is below $200/(e^{2\pi B_0 N_0}-1)$. The omitted real tail
is at most $2(V_0(0)\Phi(-15)+\phi(15))$. Substitution in
\eqref{eq:SD} places the computed upper bound on the potential
in an interval with midpoint $-5.5564198445222640452\cdot10^{-11}$
and radius below $3\cdot10^{-31}$. Its upper endpoint is negative,
as required in Appendix~\ref{sec:upper}.

\section{Proof of the comparison theorem}\label{app:comparison}

Varying $1/J$ recovers the constraints on every remaining interval.
We then compare the rates at which $U,V$ from Section~\ref{sec:comparison}
decay. Two entropy estimates show why changing $J$ near time one
improves the concave bound.

\subsection{Weighting the remaining intervals}
Recall $H(y)=2H_{\rm bin}((1+y)/2)$ from \eqref{eq:shapetail}.
Since each $J\in\mathcal J$ is comparable to $1-t$, the functional
$C(X,J)$ is finite and upper semicontinuous in $X$ by
Section~\ref{sec:closedness} and the uniform tail estimate
\eqref{eq:shapetail}. The row problem is a projection onto a closed
convex set in the Hilbert space with squared norm
\eqref{eq:comparison-cost}. Indeed, the terminal map is continuous
into $L^2$. We construct a feasible point of finite cost for all
these norms below, independently of the test characterization.
The bound $D(J)\ge1/(2J(0))$ follows from the squared distance
of $Z_1$ to the nonnegative cone.

Fix $X$ and $a>0$. Multiply the total inequality in \eqref{eq:carry}
by the initial value of $\min\{1/J,n\}$ and integrate the other
inequalities against its increments. Passing to the limit gives
$aD(J)\le C(X,J)$.

Conversely suppose $aD(J)\le C(X,J)$ for all $J$. Fix a finite
list of remaining intervals with starts $s_i<1$. Weight the total
constraint by $\lambda>0$ and these intervals by $\lambda_i\ge0$.
For $t<1$ set
\[
 w_k(t)=\lambda+\sum_i\lambda_i\min\{1,k(t-s_i)_+\},\qquad
 J_k(t)^{-1}=\max\{w_k(t),1/[k(1-t)]\}.
\]
With $J_k(1)=0$ this belongs to $\mathcal J$. The extra column
cost above the ramp weight is at most $2\log(2)/k$ by
\eqref{eq:shapetail}. The minimizing rows are bounded in ordinary
$L^2$ by the constant weight. For any fixed earlier ramp use weak lower
semicontinuity, then let the ramp index tend to infinity. With
$w=\lim_k w_k$, monotone convergence gives
\[
 a\inf_{x,v}\bigg(\lambda x^2+\int_0^1 w\,\E v_t^2\,dt\bigg)
     \le\int_0^1 w c_X\,dt .
\]
The infimum uses feasible rows, and the initial weight is
$\lambda$ even when $s_i=0$.

The vectors dominating the total and selected interval costs of
a feasible row form a convex upper set. It is closed because a
bounded total cost gives a weakly convergent subsequence of rows,
and each cost is weakly lower semicontinuous. If the column budgets
lay outside this set, strict separation would give nonnegative
multipliers violating the last inequality. A zero total multiplier
can be increased slightly since the costs are nonnegative.
Thus every finite list is feasible. Weak compactness under the
total bound gives a common row by the finite intersection property.
Theorem~\ref{th:carry} proves the first equality in \eqref{eq:reg-tests}.

\subsection{The static parameters and the maximizing column}
The minimizer in \eqref{eq:KM} selects a concave test $J_*$
constant up to time $q$ and linear thereafter. We determine $q$
and construct the unique maximizing column law.
For $0<q<1$ put $R=1-q$. The derivative in $d$ of the objective
in \eqref{eq:KM} is $d(\E\sech^2(dG)-R)$. Write $\psi$ for the
square of the unique maximizing $d$, so $q=\E\tanh^2(\sqrt\psi G)$.
At $q=0$ take $\psi=0$. Let
\[
 g_t(y)=\partial_y\log\Phi\big(y/\sqrt{1-t}\big).
\]
The envelope identity and the heat equation give
$2B'(q)=\psi$ and $2L_0'(q)=\E g_q(\sqrt q G)^2$, with right
derivatives at zero. For the latter, apply the heat operator
$\partial_t+\partial_{yy}/2$ to $-\log\Phi(y/\sqrt{1-t})$.
The derivatives have polynomial growth locally in $t<1$ by the
normal tail bounds.

The ratio $B/L_0$ is one at zero with negative right derivative.
As $R\downarrow0$, $R B(q)\to1/\pi$ by replacing
$\log(2\cosh y)$ by $|y|$ at cost at most $\log 2$.
Also $R L_0(q)\to1/4$ by dominated convergence, using
$-\log\Phi(y)\le C(1+y_-^2)$ and the normal tail asymptotic.
Thus the ratio tends to $4/\pi>1$, and an interior minimizer exists.
Fix such a minimizer $q$ and set $a=\akm$. For the row Brownian
motion $Z$ we have $Z_q\sim N(0,q)$ and
\begin{equation}\label{eq:join-parameters}
 q=\E\tanh^2(\sqrt\psi G),\qquad
 \psi=a\E g_q(Z_q)^2,\qquad B(q)=a L_0(q).
\end{equation}
These are the zero-margin equations of \cite[Eqs.~(2)--(4)]{DS}.
The argument below applies to every interior solution of these
three equations and shows that it gives the same $a$ and $q$.
For uniqueness of the saddle equations at fixed load over a wider
range see \cite{Nakajima}.

For $J_*(t)=\min\{R,1-t\}$ the Gaussian coupling used in
Section~\ref{sec:grid} and \eqref{eq:shapetail} give, with
$U_0\sim\mu_q$ increasingly coupled to $G$,
\begin{align}
 C(X,J_*)&\le\frac{(\E G U_0)^2}{R}+\E H(U_0)
     \le 2B(q). \label{eq:shapeup}
\end{align}
Indeed write the first term as the supremum of
$2d\E G U_0-Rd^2$ for $d\ge0$. Maximizing
$2dGy+H(y)$ over $|y|\le1$ gives $2\log(2\cosh(dG))$
uniquely at $\tanh(dG)$. Equality therefore requires
$U_0=\tanh(\sqrt\psi G)$.

To attain equality, construct $X_*$ in two stages. Write
$(P_s f)(x)=\E f(x+\sqrt s G)$ for the heat semigroup. On a Brownian
motion $W$ take $\E[\tanh W_\psi\mid W_u]$ for $0\le u\le\psi$,
using its second moment as time $t$. Its volatility
$\sigma_u=P_{\psi-u}(\sech^2)(W_u)$ is positive, depends only
on time and state, and has mean $R$. Thus
$dt/du=\E\sigma_u^2$ and $c_*(t)=R^2/\E\sigma_u^2$.
The denominator is nondecreasing because $\sigma_u$ is a
martingale. In particular $\int_0^q c_*(t)\,dt=\psi R^2$.

After $q$ use an independent Brownian motion $W'$ in time $z$ and run
\begin{equation}\label{eq:shapecol}
       dD_z=dW'_z+\tanh(D_z)\,dz,\qquad D_0=W_\psi,
       \qquad X=\tanh D_z,\quad l=1-X^2 .
\end{equation}
Then $dX=l\,dW'_z$. Set $r=1-t=\E l$ and $M=\E l^2$.
Here $dt/dz=M\ge r^2$ so time increases to one.
The squared affinity is $c_*(t)=r^2/M$, continuous at
the transition at $q$, and the entropy bound is exact. This proves
equality in \eqref{eq:shapeup}.

\paragraph{Uniqueness at intermediate times.}
Equality in \eqref{eq:shapeup} fixes $\mu_q$ and forces
$\int_0^q c_X=\Gamma(\mu_q)^2$. By Lemma~\ref{lem:coupling},
$\mu_s$ is then the heat martingale law at the unique time giving
second moment $s$. This fixes the rate almost everywhere by
\eqref{eq:fp}, since the second derivative of the test can be
any continuous function.
On $[q,1]$, equality in Cauchy--Schwarz forces
$dK_t=(1-y^2)^2d\mu_t/M(t)$, $M(t)=\int(1-y^2)^2d\mu_t$.
With $dz=dt/M(t)$ the weak equation is that of
\eqref{eq:shapecol}. Extend $1-y^2$ smoothly with bounded
derivatives outside the interval. Uniqueness follows from the
backward test in Section~\ref{par:realize} on each compact
noise-time interval. The second moment recovers $t$.

\subsection{The minimizing row}
Use the row field $F$, gradient $H_t$ and curvature $w_t$
of Proposition~\ref{prop:upper} at slope zero before $q$ and one
thereafter, so $J=J_*$. Write $S=F$, $M_t=H_t$, $k_t=-w_t$ and
$Y=S+J_*M$. Then $dM=k\,dZ$ with
$M_t=\E[g_q(Z_q)\mid Z_t]$ through $q$ and $M_t=g_t(S_t)$
thereafter. After $q$ the field is Brownian motion conditioned
on a nonnegative endpoint. Its drift is Lipschitz on compact
time intervals below one. The conditional mean $Y_t$ of the
square-integrable endpoint $S_1\ge0$ satisfies $dY=dZ+J_*\,dM$.
Thus $x_*=RM_0$, $v_{*,t}=J_*(t)k_t$. With $b_*(t)=a\E v_{*,t}^2$ the
isometry and \eqref{eq:join-parameters} give
\begin{equation}\label{eq:budget-join}
 ax_*^2+\int_0^q b_* = aR^2\E M_q^2=\psi R^2=\int_0^q c_*.
\end{equation}
Before $q$, $k_t=\E[g_q'(Z_q)\mid Z_t]$ by heat differentiation,
so $b_*$ is nondecreasing. For $q\le t<1$ write $r=1-t$.
The conditional version of the drift calculation in
\eqref{eq:hierD}, starting at $(t,S_t)$ and then averaging, gives
\begin{equation}\label{eq:row-entropy}
 \int_t^1\E M_u^2\,du=-2\E\log\Phi(S_t/\sqrt r).
\end{equation}
Indeed the terminal expectation of the log probability vanishes
by the same bounded $-\Phi\log\Phi$ argument. Hence
$r\E M_t^2\to0$ by monotonicity. Integration by parts gives
\begin{equation}\label{eq:row-residual}
 V(t)=a\int_t^1(1-u)\,d\E M_u^2
   =a\E\big[-2\log\Phi(S_t/\sqrt r)-rM_t^2\big].
\end{equation}
Together with \eqref{eq:budget-join}, this gives a row cost of
$2L_0(q)$ under $J_*$.

Take a competing feasible row $\widetilde Y$ with parameters
$(\widetilde x,\widetilde v)$ of finite cost. The inner product of $(x_*,v_*)$ with
$(\widetilde x-x_*,\widetilde v-v_*)$ in the weighted space is
\[
 \lim_{t\uparrow1}\E\big[M_t(\widetilde Y_1-Y_1)\big].
\]
This follows by the isometry and weighted Cauchy--Schwarz.
The competing term is nonnegative. For the other term,
$\E M_tY_1=\E M_tY_t\to0$ by the bound $0\le M_tY_t\le1$
and almost sure convergence proved in Proposition~\ref{prop:upper}.
This proves the projection inequality. Consequently
$D(J_*)=2L_0(q)$ with a unique minimizer. Equations
\eqref{eq:shapeup} and \eqref{eq:budget-join} now give
$C(X_*,J_*)=aD(J_*)$ and $U(q)=V(q)=:A_*$.

\subsection{Two entropy bounds}
At time $q$ the remaining weighted column variance $U(q)$ equals
the remaining row cost $V(q)$. To see which decreases faster, we
use binary entropy on the column side and the entropy of a conditioned
Gaussian law on the row side.

\paragraph{Column entropy.}
For the optimizing column after $q$ write
$l=1-X^2=\sech^2 D_z$ as in \eqref{eq:shapecol}. Here $z$ denotes
the Brownian time of that equation. Since \eqref{eq:shapetail}
is sharp on every interval $[t,1]$,
\[
 U(t)=\E H(X),\qquad c_*(t)=\frac{(\E l)^2}{\E l^2}.
\]
We show $U(t)\le (2\log 2)c_*(t)$. For a start at $y_0$ the
transition density of $D_z$ is the Brownian density times
$e^{-z/2}\cosh(y)/\cosh(y_0)$, as follows by the identity
$(\cosh)^{\prime\prime}=\cosh$. Bias the law of $D_z$ by $l$ and normalize to a
probability $\nu$. Its density is proportional to $\sech(y)u(y)$,
where $u$ is the Gaussian convolution at time $z$ of
$e^{-y^2/(2\psi)}\sech y$. Thus $u$ is even and nonincreasing on
the positive axis, by decomposing the initial function into
indicators of centered intervals.

Put $s=\tanh^2 y$ and $f(s)=H(\sqrt s)/(1-s)$.
Then $f(0)=2\log2$ and $(f(s)-f(0))/s$ increases on $[0,1)$.
Indeed $H(\sqrt s)=2\log2-
\sum_{j\ge1}s^j/(j(2j-1))$ and the positive coefficients
being subtracted sum to $2\log2$. Under the reference density
$\sech(y)/\pi$ the expectations of $s$ and $f$ are $1/2$
and $2$. For the latter, integrate
$\cosh(y)H(\tanh y)$ by parts, obtaining the
integral of $2y\tanh(y)\sech y$ and hence $2\pi$.
Bias the reference measure by $s$. The increasing ratio
above is negatively correlated with $u$, both considered
as functions of $|y|$. Equivalently, the ratio
$(\nu(f)-f(0))/\nu(s)$ is at most $(2-f(0))/(1/2)$.
Since $\nu(f)=U/\E l$ and $1-\nu(s)=\E l^2/\E l$,
with $p=\nu(s)$ this gives
\[
           \nu(f)\le 2\log2+(4-4\log2)p,\qquad
           U/c_*=\nu(f)(1-p)\le2\log2 .
\]
Here $4-4\log2<2\log2$ since $\log2>2/3$.

\paragraph{Row entropy.}
For $y=S_t/\sqrt r$ let $m(y)=\phi(y)/\Phi(y)$,
$W(y)=m(y)(y+m(y))$ and $K(y)=-2\log\Phi(y)-m(y)^2$.
Then $m(y)=\sqrt r M_t$ and $W(y)=-r k_t$. Thus
\eqref{eq:row-residual} gives $V(t)=a\E K(y)$ and
$b_*(t)=a\E W(y)^2$. We prove $W^2\le (2/3)K$ pointwise.

Write $u=y+m$ and $d=1-W$, the mean and variance of a $N(y,1)$
variable conditioned to be positive. Its survival function
$F(s)=\Phi(y-s)/\Phi(y)$ for $s\ge0$ has strictly increasing
hazard, since $m'=-mu<0$. Thus $F(s+t)<F(s)F(t)$ for $s,t>0$.
Integrating in both variables shows that the second moment is
strictly below $2u^2$, so $d<u^2$. Consequently $u'=d$ and
$d'=m(u^2-d)>0$.
Consider
\[
             T=\frac{u d'}{d}=W(u^2/d-1).
\]
As $y\to-\infty$ we have $T\to0$. To see this, condition a standard
normal on exceeding $b=-y>0$ and multiply its excess over $b$ by $b$.
The resulting density on the positive axis is proportional to
$e^{-x-x^2/(2b^2)}$. The law and its first two moments converge to
those of an exponential variable of mean one. Differentiation gives
\[
  \frac{dT}{d\log d}=(W+T)(2d/T-1)-\frac{d\cdot T}{W}.
\]
At $T=2/3$ the right
side is $2-3W^2-2/(3W)\le2-9^{1/3}<0$. A first crossing
is impossible. Since $K'=-2md$ and $(W^2)'=T K'$, and
both $K$ and $W^2$ vanish at $+\infty$, integration gives $W^2\le(2/3)K$.

\subsection{Uniqueness of the saddle and strict separation}
The inequality $V(t)>U(t)$ has two consequences. It gives optimality
among concave tests and identifies a perturbation that lowers the
ratio even after we reoptimize the column law.

On $q\le t<1$, both $U$ and $V$ are positive since $l>0$ and $W>0$.
With $\rho=1/(2\log2)>2/3$ the two bounds just proved yield
\[
 \frac{d}{dt}\log U(t)=-\frac{c_*(t)}{(1-t)U(t)}
       \le-\frac{\rho}{1-t},\qquad
 \frac{d}{dt}\log V(t)=-\frac{b_*(t)}{(1-t)V(t)}
       \ge-\frac{2}{3(1-t)}.
\]
Integration from $q$ gives \eqref{eq:decay}, and setting
$1-t=R/4$ proves \eqref{eq:quarter}. At the transition time
$c_*(q)\ge\rho A_*>(2/3)A_*\ge b_*(q)$.
The one-sided values agree there by the volatility formulas.
Before $q$ $c_*$ is nonincreasing and $b_*$ is nondecreasing.
Consequently \eqref{eq:budget-join} gives
\[
 \int_0^q\frac{c_*-b_*}{J}\,dt\ge \frac{a x_*^2}{J(0)}
\]
for any $J\in\mathcal J$, with equality only for a constant prefix.

For $J\in\mathcal J_{\rm c}$ put $f(t)=(1-t)/J(t)$. Concavity
makes $f$ nonincreasing, and the final linear segment makes it
bounded. Since $(V-U)'=(c_*-b_*)/(1-t)$, integration by parts gives
\[
 \int_q^1\frac{c_*-b_*}{J}\,dt
     =-\int_q^1 (V-U)\,df\ge0.
\]
Both boundary terms vanish. Since $V-U$ is strictly positive in
the interior, equality requires $f$ to be constant on $[q,1]$.
Testing the row minimum with $(x_*,v_*)$ gives
$C(X_*,J)\ge aD(J)$, with equality only at a multiple of $J_*$.
The opposite saddle inequality follows from \eqref{eq:shapeup}.
This proves \eqref{eq:static-tests} and uniqueness of both
strategies. Each interior solution of \eqref{eq:join-parameters}
would give a saddle. Uniqueness fixes its transition time $q$,
which in turn determines $\psi$ and $a$.

\paragraph{Changing the test after a prescribed time.}
Fix $0\le s<1$ and take $\max\{s,q\}<s_0<s_1<1$.
Let $g$ be zero through $s_0$, one from $s_1$ onward and linear
between them.
For $\epsilon>0$ put $J_\epsilon=J_* /(1+\epsilon g)$.
This test belongs to $\mathcal J$ and agrees with $J_*$ through $s$.
The right derivative is strictly negative, as we now show.
\begin{align}
 &\left.\frac{d}{d\epsilon}\right|_{0+}
 \big\{\max_X C(X,J_\epsilon)-aD(J_\epsilon)\big\}
   =\int_q^1g(t)\frac{c_*(t)-b_*(t)}{1-t}\,dt \notag\\
 &\hspace{40mm}=-\frac{1}{s_1-s_0}\int_{s_0}^{s_1}(V-U)(t)\,dt<0 .
 \label{eq:late-variation}
\end{align}
Write $C(X,J_\epsilon)=C(X,J_*)+\epsilon B_X$, where
$B_X=\int_q^1 g c_X/(1-t)$. Both coefficients are upper
semicontinuous by \eqref{eq:shapetail}, and $B_X$ is bounded.
Compactness and uniqueness at zero give $X_\epsilon\to X_*$ for
any maximizers. The difference quotient of the maximum lies
between $B_{X_*}$ and $B_{X_\epsilon}$. Upper semicontinuity
therefore gives the derivative $B_{X_*}$.

For the row, write $\|\cdot\|_*$ for the norm at $J_*$ and $r_\epsilon$
for the minimizer at $J_\epsilon$. The projection inequality gives
$\|r_\epsilon-r_0\|_*^2\le\|r_\epsilon\|_*^2-D(J_*)\le\epsilon D(J_*)$
by testing the new norm at $r_0$. The same two evaluations now give
the derivative of the minimum. The last equality in \eqref{eq:late-variation} is
integration by parts. The value at zero vanishes, so all sufficiently
small positive $\epsilon$ give the strict bound even with $X$
chosen after the test. This proves Theorem~\ref{th:comparison}.

\section{A joint spectral bound for drift and row variance}\label{sec:joint}

Here and in Appendix~\ref{sec:revpath}, $M/N\to a\in(0,\infty)$.
Identify $\R^{MN}$ with $M$-by-$N$ matrices with the Frobenius norm.
For $x\in\R^N$ and $V:\R^{MN}\to\R^N$ put
\[
 \mathsf M_x(U)=Ux/\sqrt N,\qquad b(V)_i=N^{-1/2}\sum_j V_{j,(ij)} .
\]
In particular $\|b(V)\|^2\le\|V\|_F^2$. When a Brownian matrix
multiplies a martingale vector, their quadratic covariation contributes
the drift $b(V)$. The next bound shows that this drift and the
reduction in row variances draw on the same column variance. It holds
uniformly, so we can choose the weights after observing the whole path.

\begin{lemma}[Joint bound on drift and row variances]\label{lem:joint}
Let $A=G/\sqrt N$ with $G$ standard Gaussian. There are events
of probability tending to one on which the following implication
holds for every sequence of choices, including choices depending on $A$. Let $I$ be an interval of length
$P\le1$, $\|x\|^2/N=\tau=O(1)$ and let $V_s$ be square
integrable linear maps from $\R^{MN}$ to $\R^N$. Set
\[
 W=\int_I V_s V_s^\top ds,\quad T=\tr W/N=O(1),\quad
 R_i=\int_I\|(A V_s+\mathsf M_x)_{i,:}\|^2ds,\qquad
 b_I=\int_I b(V_s)\,ds .
\]
If $\|W\|_{\rm op}=o(N)$, then
\begin{equation}\label{eq:joint}
 \frac{\|b_I\|^2}{NP}
    +\frac1N\sum_i\left(\sqrt{T+\tau P}-\sqrt{R_i}\right)_+^2
       \le \left(\frac1N\sum_j\sqrt{W_{jj}}\right)^2+o(1).
\end{equation}
A term with $P=0$ is zero. The bound also holds for
$A_s=W_s^0/\sqrt{sN}$ simultaneously over Brownian times
$s$ in any fixed compact subset of $(0,1]$, with $W^0$ a
standard matrix Brownian motion.
\end{lemma}

\begin{proof}
We first record three uniform estimates. Take diagonal $B$
with entries bounded above and away from zero, $\tr B/N=1$,
and $D=\diag(d_i)$ with $0\le d_i\le C_D$. Put
\[
  \lambda_i=d_i/(1+d_i),\qquad b_0=N^{-1}\sum_i\lambda_i,\qquad
  F=I-b_0B+B^{1/2}A^\top D A B^{1/2}.
\]
Suppose for a fixed $\delta>0$ that
\begin{equation}\label{eq:stablediag}
        (N^{-1}\tr B^2)(N^{-1}\sum_i\lambda_i^2)\le1-\delta .
\end{equation}
There exist $c>0$ and a fixed integer $k$ such that
simultaneously for all these diagonals, on events of probability
tending to one,
\begin{align}
  &\#\{\text{eigenvalues of } F<c\}\le k,\notag\\
  &N^{-1}\tr L=1+o(1),\qquad
       N^{-1}\tr(D-DALA^\top D)=b_0+o(1),
       \qquad L=B^{1/2}(F\vee cI)^{-1}B^{1/2}.
                  \label{eq:jointres}
\end{align}
Here the maximum is in the spectral calculus. All constants
may depend on the bounds and $\delta$. We prove these estimates
in two steps. Deletion is used only in the first, with the diagonals
fixed independently of the matrix.

\paragraph{A gap for fixed diagonals.}
Fix deterministic arrays and pass to a subsequence on which the
empirical laws of $B$ and $C=\diag(\lambda_i)$ converge. In expectations
we also use $B,C$ for the scalar variables with these limiting laws.
Write $R=\E B=1$, $b=a\E C$ and $C\preceq(1-\zeta)I$ for a fixed
$\zeta>0$. Thus $b_0=b+o(1)$ and $a\E B^2\E C^2\le1-\delta$.
For $0\le t\le1$ put
\[
 D_t=\frac{tC}{I-tR C},\qquad
 F_t=I-t b B+B^{1/2} A^\top D_t A B^{1/2}.
\]
Quotients of diagonal matrices are entrywise.
We will show that with high probability
\begin{equation}\label{eq:tapedge}
     F_t\succeq 3c I\qquad(0\le t\le1),
\end{equation}
also after deleting any one row of $A$ and the associated
entry of $C$, with the same constants in $F_t$. Choose $c>0$ small enough in terms of
the prescribed bounds and stability margin.

We use Gordon's one-sided Gaussian comparison
\cite[Theorem~II.1(i)]{CGMT}. Consider a minimum over $x$ of a maximum
over $w$ on fixed compact sets. The payoff is a continuous deterministic
function plus $2w^\top Gx/\sqrt N$. The probability that the value
falls below a threshold is at most twice the probability that the
auxiliary value is at most that threshold.

Here we minimize over the image of the unit sphere under $B^{1/2}$.
Write $x=B^{1/2}v$ and maximize over $w$ in a sufficiently large
fixed ball. The expression to maximize is
$2w^\top Ax-w^\top D_t^{-1}w$. We set the components corresponding
to zero diagonal entries to zero and invert only on the remaining
coordinates. Dropping the ball constraint gives the quadratic term
in $v^\top F_t v$, so the restricted problem gives a lower bound.
For $t>0$, with independent standard normal vectors $g_0,h_0$ in the
auxiliary problem, take
\[
      w=t\|x\|C g_0/\sqrt N.
\]
This choice lies in the ball simultaneously for all $v$ with
probability tending to one. The auxiliary terms are
$2\|x\|g_0^\top w/\sqrt N+2\|w\|h_0^\top x/\sqrt N$.
At the trial point, the first auxiliary term minus
$w^\top D_t^{-1}w$ is
$\|x\|^2g_0^\top(tC+t^2R C^2)g_0/N$.
Its linear part cancels $-tb\|x\|^2$ up to a vanishing error. With $d=(a\E C^2)^{1/2}$, uniformly in $v$,
the result is
\begin{align*}
  1+t^2 R d^2\|x\|^2
       +2td\|x\|h_0^\top x/\sqrt N+o_{\mathbb P}(1)
   =\|v+td\|x\|B^{1/2}h_0/\sqrt N\|^2+o_{\mathbb P}(1).
\end{align*}
The norm inside the last expression is bounded away from zero.
Indeed applying $B^{1/2}$ shows it is at least
$\|x\|(1-td\|Bh_0\|/\sqrt N)/\sqrt{C_B}$, with $B\preceq C_B I$.
The parenthesis is bounded below by a positive constant with
high probability since $d^2\|Bh_0\|^2/N\to a\E C^2\,\E B^2\le1-\delta$
in probability. Also $\|x\|$ is bounded below by the prescribed
lower bound on $B^{1/2}$.
Thus the same strictly positive lower bound, reduced by a
fixed factor, holds for the minimum of the primary problem
with high probability. The case $t=0$ is immediate. The
comparison and estimates are uniform in the choice of one
deleted row. To make them simultaneous, at fixed cutoff the
smallest eigenvalue is $O_\zeta(1/\sqrt N)$-Lipschitz in the raw
matrix on the operator norm ball. Extend a real $L$-Lipschitz
function from this ball by $\inf_y(f(y)+L\|\cdot-y\|_F)$ over
points $y$ of the ball. Gaussian concentration about a median
then permits a union bound over deletions. Indeed the mean and
median differ by at most $L\sqrt{2\log 2}$ by the two one-sided
tails \cite[Proposition~5.34]{Vershynin}. Use a finite sufficiently fine
$t$-mesh and the uniform operator norm bound on the derivative
at fixed cutoff. This proves \eqref{eq:tapedge}.

\paragraph{Two traces.}
On these events put
\[
 L_t=B^{1/2}F_t^{-1}B^{1/2},\qquad
 T_t=D_t-D_t A L_t A^\top D_t,\qquad
 s_N=N^{-1}\tr L_t,\quad e_N=N^{-1}\tr T_t .
\]
Here $s_N,e_N$ depend on $t$. We use $B_j,D_{t,i}$ for
diagonal entries and a superscript $(-j)$ for column deletion. Norms and derivatives are bounded
uniformly in $t$ at fixed cutoff. The same bounds apply after
any one row or column deletion, since deleting a column gives
a principal submatrix of $F_t$. We record
\begin{align}
  (A L_t A^\top)_{ii}
    &=\frac{s_N}{1+D_{t,i}s_N}+o_{\mathbb P}(1),
    & e_N&=\frac1N\sum_i\frac{D_{t,i}}{1+D_{t,i}s_N}
                  +o_{\mathbb P}(1),\label{eq:taptrrow}\\
  (F_t^{-1})_{jj}
    &=\frac1{1+B_j(e_N-tb)}+o_{\mathbb P}(1),
    &s_N&=\frac1N\sum_j\frac{B_j}{1+B_j(e_N-tb)}
                   +o_{\mathbb P}(1). \label{eq:taptrcol}
\end{align}
For the first line remove row $i$. Its quadratic form in the
deleted version of $L_t$ is its normalized trace up to $o(1)$
by conditional Gaussian concentration. This trace differs by
$O(1/N)$ from $s_N$ by the rank-one update and the norm
bounds. The update for the quadratic form gives the displayed
fraction. For the second line remove column $j$ and take the
Schur complement. Its exact denominator is
$1-tb B_j+B_j A_{:j}^\top T_t^{(-j)}A_{:j}$.
In fact, writing $v=A_{:j}$ and $T^-=T_t^{(-j)}$, block
inversion gives
\[
 T_t=T^--\frac{B_j T^-vv^\top T^-}{1-tbB_j+B_jv^\top T^-v}.
\]
The exact denominator is at least $c$. Thus the deleted normalized
trace differs from $e_N$ by $O(1/N)$ by rank and norm bounds.
Conditional on the other columns, $v$ is independent of $T^-$.
Thus $v^\top T^-v=e_N+o(1)$ on the concentration event, using
\eqref{eq:tapedge} and a fixed high probability bound on the operator
norm of $A$. In both concentration arguments we first impose the norm
bounds on the deleted matrix. This event is measurable without the
omitted row or column. Gaussian quadratic forms have exponential tails,
so a union bound on a fixed fine mesh followed by refinement gives
uniform errors over the indices and $t$.

We show that $s_N\to R$ and $e_N\to tb$ uniformly in probability.
The uniform derivative bounds give continuous subsequential limits
along realizations with the stated bounds and vanishing errors.
By \eqref{eq:taptrrow}--\eqref{eq:taptrcol}, every such limit satisfies
\[
 e=a\E\frac{t C}{1+tC(s-R)},\qquad
 s=\E\frac{B}{1+B(e-t b)} .
\]
The solution $(s,e)=(R,t b)$ starts at the unique solution
at $t=0$. The derivative product at this branch is
$t^2a\E B^2\,\E C^2<1$. The implicit function theorem
gives local uniqueness at each point, so any continuous
solution starting there stays on the branch by openness and
closedness. This proves convergence.

At $t=1$, $D_1=D$ and replacing $b$ by $b_0$ changes the matrix
by $o(1)$ in operator norm. This gives a gap $2c$ and both trace
estimates for each deterministic sequence with probability tending
to one. The failure probabilities at fixed tolerance tend to zero
uniformly over deterministic choices. Otherwise an offending sequence
has an empirically convergent subsequence to which the proof applies.

\paragraph{Simultaneous estimates.}
To allow adaptive choices, restrict $A$ to a large operator norm ball.
The average of the $k$ smallest eigenvalues of $F$ is
$O(1/\sqrt{kN})$-Lipschitz in the raw matrix. Indeed, this average
is the minimum of $\tr(HF)/k$ over rank-$k$ orthogonal projections
$H$. Each satisfies $\|H\|_F=\sqrt k$, and $F$ is
$O(1/\sqrt N)$-Lipschitz in Frobenius norm. Extend the average from
the ball with the same Lipschitz constant. For each deterministic
choice the median of this extension is at least $2c$ for large $N$.
A sufficiently
fine net in sup norm with centers among the allowed diagonals
has size at most $\exp(C_1 N)$. Perturbing within a net cell
changes $F$ by $O(\mathrm{mesh})$ in operator norm, say at most
$c/4$. For a net point the probability of a drop of $c/2$
in the extended function is at most $2\exp(-C_2 kN)$ by Gaussian
concentration, with $C_2>0$ independent of $k$.
Fix $k>C_1/C_2$ before taking $N\to\infty$. The average then
exceeds $c$ for every pair of diagonals with high probability,
which bounds the count below $c$. The two
regularized normalized traces have Lipschitz constants $O(1/N)$
in the raw matrix on the ball. Indeed $Z\mapsto Z\vee cI$ is
a Frobenius contraction by projection onto a convex set, the
inverse is Lipschitz there and a normalized trace costs another
$O(1/\sqrt N)$ in Frobenius norm. For the second trace the
additional bounded factors satisfy the same product estimates.
Sup norm perturbations in the diagonals change these traces by
$O(\mathrm{mesh})$. Use the same argument at arbitrary fixed
tolerance, this time with concentration exponent of order $N^2$.
The medians at net points are within that tolerance of the target
traces by the uniform deterministic estimates. The target $b_0$
also changes by $O(\mathrm{mesh})$.
A diagonal choice now gives \eqref{eq:jointres}. All choices use the
same operator norm event, so its failure probability enters only once.

To make the estimates uniform in time, we use fixed fine meshes and
allow a small reserve in the gap. On a time interval of length $h$ the
supremum of the change in $W_s^0/\sqrt N$ has operator norm
at most $C\sqrt h$ with failure probability $e^{-\Omega(N)}$.
This follows from the scalar Brownian maximal inequality on fixed
$1/4$-nets of the two spheres. We can therefore include any fixed
mesh in the diagonal argument. For each finite list of rational
bounds, positive tolerances, gap parameters and compact time intervals
with rational endpoints, the estimates hold simultaneously with
probability tending to one. Letting the list grow sufficiently
slowly with $N$ covers a countable exhaustion.

\paragraph{Completing a square.}
Take $l\in\R^M$ with $P\|l\|^2/N=O(1)$, and let $J_l$
be the matrix defining the linear form
$\langle J_l,V\rangle_F=l^\top b(V)$. Then
\[
 \mathsf M_x \mathsf M_x^\top=\tau I,\qquad
 J_l J_l^\top=\|l\|^2 I/N,\qquad J_l \mathsf M_x^\top=x l^\top/N .
\]
Consider the integral of
\[
  \tr V^\top(B^{-1}-b_0I)V+
   \tr (AV+\mathsf M_x)^\top D(AV+\mathsf M_x)-2\langle J_l,V\rangle_F.
\]
The coefficient of the quadratic form is
$B^{-1/2}FB^{-1/2}$. Raising $F$ to $F\vee cI$ changes
the integral by at most $O(k\|W\|_{\rm op})=o(N)$.
The inverse of the raised coefficient is $L$.
Completing the square gives a lower bound, up to $o(N)$, of
\[
  P\left\{\tau\tr D-
       \tr(J_l-A^\top D \mathsf M_x)^\top L(J_l-A^\top D \mathsf M_x)\right\}.
\]
The cross term is $O(P\|x\|\|l\|/N)=O(1)$ by the rank-one
identity. The pure $J_l$ term is $P\|l\|^2\tr L/N$ before
its minus sign. The two terms containing only $\mathsf M_x$
combine to $P\tau\tr(D-DALA^\top D)$. Thus \eqref{eq:jointres}
bounds the integral below by $P(N\tau b_0-\|l\|^2)+o(N)$.
Expanding the original integral and moving terms gives
\[
 2l^\top b_I-P\|l\|^2+Nb_0(T+\tau P)-\sum_i d_iR_i
        \le\tr(B^{-1}W)+o(N).
\]
Set $l=b_I/P$ when $P>0$, permissible by
$\|b_I\|^2\le PNT$. Division by $N$ gives
\begin{equation}\label{eq:jointtest}
   \frac{\|b_I\|^2}{NP}+
   \frac1N\sum_i\{\lambda_i(T+\tau P)-d_i R_i\}
         \le \frac1N\tr(B^{-1} W)+o(1).
\end{equation}

\paragraph{Removing the stability restriction on the tests.}
If $T\to0$, the drift term is at most $T$, and the noise
deficit is at most $2(M/N+\|A\|_{\rm op}^2)T$. Indeed
$\sqrt{T+\tau P}-\sqrt{\tau P}\le\sqrt T$ and the change
in each row norm from $\sqrt{\tau P}$ is at most the space-time
norm of the corresponding row of $AV_s$. Square using
$(x+y)^2\le 2x^2+2y^2$ and sum. Otherwise take a
subsequence with $T$ bounded below, put
$w_j=\sqrt{W_{jj}/T}$, and suppose
$\bar w\to h$ and $N^{-1}\sum_i u_i^2\to J$ with
\[
     u_i=(1-\sqrt{R_i/(T+\tau P)})_+ .
\]
Here and below the bar is the column average. Take
$z_j=\min(L_0,\max(\eta,w_j))$ and $B_j=z_j/\bar z$.
Then $\overline{z^2}\le1+\eta^2$,
$\bar w-1/L_0\le\bar z\le\bar w+\eta$, and
$\overline{w^2/z}\le\bar w+1/L_0$.
Use $\lambda_i=\theta u_i$ for fixed $\theta<1$, $\theta>0$.
For $u_i=1$ interpret the value at one by its left limit.
The term in braces in \eqref{eq:jointtest} is at least
$(T+\tau P)\theta u_i^2$ by concavity in $\lambda_i$ and
optimality at $u_i$.

For $h>0$ every $\theta$ with $\theta^2 J<h^2$ is permissible
for large fixed $L_0$ and small fixed $\eta$. Let $N$ tend
to infinity first, then remove these cutoffs. The right side
is at most $Th^2$ in the limit, since it equals
$T\bar z\,\overline{w^2/z}$. Here we take subsequential limits
of the bounded scalar terms. If $J>h^2$, sending $\theta$
to $h/\sqrt J$ would give $Th\sqrt J\le Th^2$, impossible.
Thus $J\le h^2$ and we can send $\theta$ to one, obtaining
\eqref{eq:joint}. For $h=0$, at fixed cutoffs $z_j$ tends
empirically to the constant $\eta$. Thus a sufficiently small
positive $\theta$ with $(a+1)\theta^2<1/2$ works for every
fixed pair of cutoffs, while the right side tends
to zero as the cutoffs are removed. Both nonnegative terms
vanish. This completes the proof.
\end{proof}

\section{From a matrix martingale to remaining variance}\label{sec:revpath}

The proof of Lemma~\ref{lem:endpoint} uses two clocks. One measures
the quadratic variation accumulated by the columns. The other records
physical time. We keep both until the final projection and use the
notation $b$ and $\mathsf M$ from Appendix~\ref{sec:joint}.

\subsection{Clocks and empirical equations}
Write $W^{\rm Br}$ for the driving matrix Brownian motion and set
$A_s=W^{\rm Br}_s/\sqrt N$, $Y_s=A_s X_s$. The product rule gives
\begin{equation}\label{eq:revito}
 dY_s=R_s\,dW^{\rm Br}_s+b(V_s)\,ds,\qquad
 R_s=A_s V_s+\mathsf M_{X_s}.
\end{equation}
In particular the rows have a drift even though the matrix has none.
At the endpoint $\|X_1\|^2/N\to1$ and $M^{-1}\|(Y_1)_-\|_1\to0$
in probability by the assumed sign approximation. Indeed the change
in average deficit on replacing $\sigma$ by $X_1$ is at most
$\|A_1\|_{\op}\|X_1-\sigma\|/\sqrt M$.

\paragraph{Stopping and time change.}
Put
\[
 t_0=\|X_0\|^2/N,\qquad t=t_0+\tr\Gamma_s/N,\qquad
 p=s,\qquad u=t+p,\qquad q=pt .
\]
Stop at the first of time one, $\tr\Gamma_s=2N$ and $\|A_s\|_{\op}=C$.
For a sufficiently large fixed $C$, the last event has vanishing
probability by the Brownian net estimate in Appendix~\ref{sec:joint}.
Invert $u$ up to the stopping time and extend all processes and
clocks constantly before $t_0$ and after the stop on $[0,4]$.
For fixed $u$ the inverse is a stopping time, since it is the first
crossing capped at the stop. Both $p,t$ are nondecreasing and
1-Lipschitz. On a block of
$u$-length $\Delta$, both martingale parts have bracket trace at
most $C_1 N\Delta$, since
$\|R_s\|_F^2\le2\|A_s\|_{\op}^2\|V_s\|_F^2+2M$.
The row bracket also has operator norm $o_{\mathbb P}(N)$.
Indeed freeze $A_s$ on a fixed physical mesh with $m$ intervals.
The frozen contribution is bounded in operator norm by
$C^2 m\|\Gamma_1\|_{\op}$, the error covariance by $2N$ times
the squared operator norm modulus of $A$, and the integrated
$\mathsf M_X\mathsf M_X^\top$ by $I$. Use the square-of-a-sum
bound, first sending $N$ to infinity and then refining the mesh.

For $Z=X,Y$ with martingale part $M^Z$, let $D_s$ denote its
increment from the left endpoint of a clock block $I$. Then
$\E\sup_{s\in I}\|D_s\|^4=O(N^2\Delta^2)$, uniformly in dimension.
Indeed the finite-variation term for $\|D_s\|^4$ is bounded by
$6\|D_s\|^2\,d\tr\langle M^Z\rangle_s$. Apply It\^o's formula
after localization and Doob's inequality, using
$\E\sup_{s\in I}\|D_s\|^2\le4C_1N\Delta$.
The drift displacement divided by $\sqrt N$ is $O(\sqrt\Delta)$
by Cauchy--Schwarz and $\int\|b(V)\|^2\,ds=O(N)$.
Thus a union bound gives a vanishing modulus. We also need
the sum over blocks of block length times the coordinate
average of squared oscillations to vanish. For the martingale
part its expectation is $O(\Delta)$ by scalar Doob and the
trace bound, and the drift satisfies the same bound pathwise.

For a smooth test $\varphi$ with bounded first two derivatives
let $n=N$ or $M$, $H=\langle M^Z\rangle$ and
$w_i=\varphi'(Z_i)$. Freeze $w$ at each block start.
For $m$ blocks and $\omega_Z$ the maximum within-block
oscillation of $Z/\sqrt n$ in Euclidean norm,
\[
 \left\langle\frac1n\int w^\top dM^Z\right\rangle_{\rm end}
 \le C_\varphi\left(\frac{m\|H_{\rm end}\|_{\op}}n
                   +\omega_Z^2\,\frac{\tr H_{\rm end}}n\right).
\]
Indeed the frozen vector has squared norm $O(n)$ and the
difference has squared norm $O(n\omega_Z^2)$. Use the operator
norm on each frozen term and the trace on the differences.
First let $N\to\infty$ at fixed mesh, then refine. Stopping
when the bracket reaches a small constant makes the martingale
term uniformly negligible on paths with small bracket. In particular
the column test $x^2$ gives $\|X\|^2/N=t+o(1)$ uniformly,
excluding the trace cutoff.

\paragraph{Taking limits.}
To select deterministic realizations, control the moduli of continuity
on nested dyadic meshes. At mesh $\Delta$, the fourth moment bound
shows that the maximum normalized martingale oscillation exceeds
$\Delta^{1/8}$ with probability $O(\Delta^{1/2})$.
The same probability bound holds for the length-weighted average of
squared coordinate oscillations exceeding $\Delta^{1/2}$. Start with
a mesh fine enough that the sum of the failure probabilities is less
than $1/4$.

Intersect these events with the preceding high probability events,
the event in Lemma~\ref{lem:joint} and the Brownian mesh bounds.
Use a diagonal sequence for countably many meshes, cutoffs and a dense
family of smooth tests. Include both terminal estimates and
$\|\Gamma_1\|_{\op}/N\to0$. The cutoffs then never trigger.
The moduli and uniform second moment bounds give, on a subsequence,
uniform convergence of the clocks and uniform weak convergence of
the empirical laws of columns and rows to continuous curves
$\mu_u,\nu_u$. Use the same symbols for the limiting clocks.
On $[t_0,2]$, where $t_0$ now denotes the limiting initial moment,
$(p,t)$ goes from $(0,t_0)$ to $(1,1)$, $p+t=u$ and $q=pt\le t$.
The initial rows have law $\delta_0$, the terminal rows are
nonnegative and the terminal columns are supported on the signs.
For columns the second moment at all times equals $t$.

For $X$ weight the atom at coordinate $X_j$ by $d\Gamma_{jj}/N$.
For $Y$ use the analogous weights $d\langle Y_i\rangle/M$.
Express these measures in time $u$, writing $p'=dp/du$ and $t'=dt/du$. The trace bounds give subsequential limits
$t' K_u(dx)\,du$ and $L_u(dy)\,du$, with $K_u$ a probability measure and $L_u$ a finite measure of
uniformly bounded mass. Compactify the row line and keep
only the finite part for compactly supported tests.
For the signed row drift put weight $b_i(V_s)\,ds/M$ at $Y_i$.
Its total variation on a block is at most
$\sqrt{(N/M)\Delta p\,\Delta t}$ by Cauchy--Schwarz.
The resulting measures have a further subsequential limit
$g_u\,d\nu_u\,du$ with
\begin{equation}\label{eq:driftnorm}
                    a\int g_u^2\,d\nu_u\le p't'\quad\text{a.e.}
\end{equation}
Indeed if $\mathfrak b$ is a limit of the signed drift measures,
then for continuous $\ell$ on the compactified space-time domain
and nonnegative continuous time weights $\psi$,
\[
 2a\int\psi\ell\,d\mathfrak b
 -a\int\psi\ell^2\,d\nu_u\,dp
 \le\int\psi\,dt .
\]
This is $2\ell b-\ell^2\le b^2$ before passage to the limit,
using $\|b(V)\|^2\le\|V\|_F^2$. The $L^2$ dual with $\psi=1$
gives $\mathfrak b=\bar g\,d\nu_u\,dp$. Set $g=p'\bar g$
and localize in time to obtain \eqref{eq:driftnorm}, including
$g=0$ when $p'=0$. The dual bound excludes drift at infinity
because the state law is tight.
It\^o's formula, the vanishing empirical martingales and the
absence of atoms in the limiting time marginals yield
\begin{equation}\label{eq:revfp}
 \partial_u\mu_u=\tfrac12 t' K_u'',\qquad
 \partial_u\nu_u=-(g_u\nu_u)'+\tfrac12 L_u'' .
\end{equation}
Primes on measures denote distributional space derivatives.
For columns we test on the entire closed interval, without boundary
restrictions. For rows we initially use smooth compactly supported
tests. Uniform approximation of the tests and their first two
derivatives extends the identities from the countable family. The column law is constant
on plateaus of $t$ and Lipschitz on smooth tests in this clock.
Push $K_u\,dt$ to the $t$ clock and denote the resulting
affinity by $h(t)$. Nontrivial level intervals of $t$ are countable
and have zero $dt$ measure. Thus at $dt$-almost every point the
affinity is that of $\mu_u,K_u$. This gives the column equation
\eqref{eq:fp} on $[t_0,1]$, with its initial law still to be joined
to zero.

\subsection{A single budget on each block}
For $p>0$ we claim, almost everywhere,
\begin{equation}\label{eq:revjoint}
 a\left\{\int\frac{g_u^2}{p'}\,d\nu_u+
       \frac1p\int(\sqrt{q'\,d\nu_u}-\sqrt{dL_u})_+^2\right\}
       \le t'h(t)^2 .
\end{equation}
Use $0/0=0$ and a common dominating measure. Where $p=0$
the row is constant with $g=L=0$ a.e., by \eqref{eq:driftnorm},
the vanishing design norm near zero and
$\|R_s\|_F^2\le2\|A_s\|_{\op}^2\|V_s\|_F^2+2M$.

\paragraph{Rescaling a block of the matrix Brownian motion.}
On an interior block $I=[u_0,u_1]$ write $p_i=p(u_i)$,
$P=p_1-p_0$, $T=\Delta t$, $W=\Delta\Gamma$ and
$b_I=\int_{p_0}^{p_1}b(V_s)\,ds$. Work first with $p_0\ge\kappa>0$.
Let $R_i$ denote the increment of the bracket of row $i$.
Freeze the Brownian design and column
vector at $p_0$, and write
\[
 A_*=\frac{W^{\rm Br}_{p_0}}{\sqrt{Np_0}},\qquad
 x_*=\frac{X_{p_0}}{\sqrt{p_0}},\qquad
 \widehat R_i=p_0\int_{p_0}^{p_1}
       \|(A_*V_s+\mathsf M_{x_*})_{i,:}\|^2ds .
\]
Here $W^{\rm Br}$ drives \eqref{eq:revito}. The symbol $W$
without superscript denotes only the block covariance. The time-uniform
part of Lemma~\ref{lem:joint} allows a random $p_0$.
Since $0\preceq W\preceq\Gamma_1$, the lemma yields
\[
 \frac{\|b_I\|^2}{NP}+
 \frac1{Np_0}\sum_i
      (\sqrt{p_0T+t(u_0)P}-\sqrt{\widehat R_i})_+^2
 \le\left(\frac1N\sum_j\sqrt{W_{jj}}\right)^2+o(1).
\]
Only the volatility term is rescaled. We used
$\|X_{p_0}\|^2/N=t(u_0)+o(1)$. The variance under the square root is exactly
$\Delta q-PT$ with the finite clocks. The sum of $PT$ over a
partition is bounded by its mesh times the total increase of $t$.
The block calculation here is at finite $N$. For fixed partitions
strictly inside $\{p>\kappa\}$ in the limit, finite left endpoints
are at least $\kappa/2$ for large $N$.

For the actual diffusion $R_s$ of \eqref{eq:revito} put
$\widehat R_s^{\,\rm mat}=\sqrt{p_0}(A_*V_s+\mathsf M_{x_*})$.
The reverse triangle inequality in space-time gives
\[
 \frac1N\sum_i(\sqrt{R_i}-\sqrt{\widehat R_i})^2
 \le\frac1N\int_{p_0}^{p_1}\|R_s-\widehat R_s^{\,\rm mat}\|_F^2ds
 \le C(T\omega_A^2+P\omega_X^2)+o(1),
\]
where $\omega_A,\omega_X$ are the oscillations on $I$ of
$A$ in operator norm and $X/\sqrt N$ in Euclidean norm.
The sum of the actual and frozen traces divided by $N$ is bounded
over the whole partition. The squared oscillation error sums
to zero in successive limits since $\sum_I(P+T)$ is bounded.
Cauchy--Schwarz therefore gives
$\sum_{I,i}|R_i-\widehat R_i|/N=o(1)$ in successive limits.

\paragraph{Testing the two rates on the same block.}
Take bounded continuous row tests $l,d$ of compact support with
$d\ge0$, and a positive continuous column test $z$. Evaluate
$l_I=(l_i)_i$ at the left endpoints of the row paths. Then
take the minimum $d_i$ along each row path and the maximum $z_j$
along each column path on $I$. Dualizing the squares on the left and applying
Cauchy--Schwarz on the right gives the following bound, up to errors
whose absolute values sum to $o(1)$.
\[
 \frac{2l_I^\top b_I-P\|l_I\|^2}{N}
 +\frac1{Np_0}\sum_i\left(\frac{d_i}{1+d_i}\Delta q-d_i R_i\right)
 \le\left(\frac1N\sum_j z_j\right)
       \left(\frac1N\sum_j W_{jj}/z_j\right).
\]
The choices of minimum and maximum matter because individual
bracket measures can concentrate. In fact
\[
 -d_i R_i\ge-\int_I d(Y_i)\,d\langle Y_i\rangle,\qquad
 W_{jj}/z_j\le\int_I z(X_j)^{-1}\,d\Gamma_{jj}.
\]
Thus both replacements by current values weaken the bound.
For the other terms it suffices to control average oscillations.
For example the total error in the linear drift term is at most
\[
 2\left(\frac1N\sum_I\int_I\|l_I-l(Y)\|^2\,dp\right)^{1/2}
  \left(\frac1N\int\|b\|^2dp\right)^{1/2}=o(1).
\]
The averages multiplying $\Delta q$ and $\sum_j W_{jj}/z_j$
use the same oscillation estimate. Indeed
$\Delta q\le P+T+o(1)$ at fixed mesh, $\sum_j W_{jj}=NT$
and $z$ is bounded below. For a Lipschitz test the length-weighted
sum of mean oscillations is at most a constant times the square
root of the corresponding sum of mean squared coordinate oscillations. One may first take Lipschitz tests
and then approximate continuous tests uniformly.

After the one-sided replacements the bracket integrals use
fixed continuous tests against the space-time measures. All remaining
path oscillation errors vanish in the iterated limit just estimated.
At fixed mesh take $N\to\infty$ first (there are only finitely many
spectral errors), then refine with nonnegative
continuous time weights. Bounded time densities permit block
limits. More explicitly, on a block the column factor
$N^{-1}\sum z_j$ can now be evaluated at its left endpoint, while
the other factor tends to $\int_I K_u(1/z)\,dt$ after replacement.
The first factor then tends uniformly to $\mu_u(z)$ upon refinement.
Likewise the row averages against $dp,dq$ converge by weak convergence
of the clocks' Stieltjes measures and continuity of the limiting
laws. The $1/p_0$ factors converge uniformly to $1/p$ on this
truncated interval. Localize the resulting integrated inequality
in time.
For almost every $u$ this gives
\[
 a\left\{\int(2lg_u-p'l^2)d\nu_u+
 \frac1p\left(q'\int\frac d{1+d}\,d\nu_u-\int d\,dL_u\right)\right\}
 \le t'\mu_u(z)K_u(1/z).
\]
Optimize over countable dense test families. The $l$ term is
the square dual, the $d$ term uses
$\sup_{d\ge0}(rd/(1+d)-sd)=(\sqrt r-\sqrt s)_+^2$,
and the $z$ infimum is the squared affinity. To see the last
identity, use densities $m,k$ of $\mu_u,K_u$ relative to
$\mu_u+K_u$. Cauchy--Schwarz gives
$\mu_u(z)K_u(1/z)\ge(\int\sqrt{mk}\,d(\mu_u+K_u))^2$.
Take $z=\sqrt{(k+\eta)/(m+\eta)}$ and let $\eta\downarrow0$
for equality in the limit. For the row test use densities
of $q'\nu_u,L_u$ with respect to their sum. Where the latter
density vanishes and the former is positive, let $d$ tend
to infinity. Truncation followed by continuous approximation
in the sum of the finite measures justifies the extrema,
including singular parts. Exhaust $p>0$ by $\kappa\downarrow0$.
This proves \eqref{eq:revjoint}.

\subsection{Projection with possibly flat clocks}\label{sec:clock}
The projection below allows either clock to pause. It also applies
to the scalar comparison in Section~\ref{sec:cumulative}.
Let $p,q,t$ be deterministic nondecreasing absolutely continuous
functions on an interval $[U,V]$ with values in $[0,1]$. Suppose
all three end at one, $q(U)=0$ and $q\le t$.

\begin{lemma}[Projection onto one Brownian path]\label{lem:clockproject}
Suppose $dY_u=b_u\,du+v_u\,dB_u$ with square-integrable predictable
coefficients and $v\ge0$. Assume $b=0$ on $\{p'=0\}$ and
$(\sqrt{q'}-v)_+=0$ on $\{p=0\}$, almost everywhere. Put
\[
 C_u=\E b_u^2/p'+\E(\sqrt{q'}-v_u)_+^2/p
\]
with $0/0=0$, and suppose $C$ is integrable. There is a standard
Brownian motion $Z$ on an extension for which
$D=\E[Y_V-Y_U\mid\mathcal F_1^Z]-Z_1$ satisfies
\[
 \E D^2\le\int_U^V C_u\,du,\qquad
 \E(D-\E[D\mid\mathcal F_r^Z])^2\le\int_{\{t>r\}} C_u\,du
 \quad(0\le r\le1).
\]
\end{lemma}
\begin{proof}
With a fresh independent Brownian motion $B'$ set
\[
 dZ_{q(u)}=\sqrt{q'}\big(\theta_u\,dB_u+\sqrt{1-\theta_u^2}\,dB'_u\big),
 \qquad \theta_u v_u=\min(\sqrt{q'},v_u),
\]
taking $\theta=0$ when $v=0$. The integral starts at zero, has
deterministic bracket $q$ and is constant on level intervals.
Its increments after $u$ are independent of the enlarged past at
$u$ by the conditional characteristic function from the exponential
martingale. Thus this specifies $Z$ even on a clock with flat pieces.

For $\xi\in L^2(\mathcal F_1^Z)$ let
$M_s=\E[\xi\mid\mathcal F_s^Z]=\E\xi+\int_0^s z_w\,dZ_w$.
The same independence gives the conditional expectation $M_{q(u)}$
in the enlarged filtration at $u$. Pairing with $\xi$ gives
\[
 \E[D\xi]=\int_U^V\E\left[
   M_{q(u)}b_u-z_{q(u)}\sqrt{q'}\,(\sqrt{q'}-v_u)_+\right]du .
\]
Indeed the covariation with the row noise uses $\sqrt{q'}\theta_u v_u$.
The substitution for $z$ holds first for simple predictable processes
and then by isometry with $q'\,du$. With $H(s)=\E M_s^2$ the squared
norm of the two adjoint coefficients is
\[
 \int_U^V\{p'H(q)+p q'\E z_{q(u)}^2\}\,du=[pH(q)]_U^V\le\E\xi^2 .
\]
Cauchy--Schwarz gives the first bound by duality. If $M_r=0$, then
$M_s=0$ through $r$ and $z_s=0$ almost everywhere up to $r$.
Since $q\le t$, only $\{t>r\}$ contributes to the pairing, even if
$q$ has a plateau at $r$. Taking the supremum on this orthogonal
subspace gives the second bound.
\end{proof}

\subsection{Realizing the limiting row equation}
To deduce an endpoint inequality from \eqref{eq:revjoint}, first
reduce the row line modulo a large circumference $2D_0$. Convolve
$\nu,g\nu,L$ on this circle with the same strictly positive smooth
probability density concentrated near zero. Periodic tests in the
weak equation are justified by a cutoff on the line, since the
space-time measures are finite.
Denote the resulting densities by $n,j,k$. The drift and
variance measures are convolved before dividing by the state
density. To check the cost, fix a time, put
$\lambda=\nu+L$ and write $m=d\nu/d\lambda$, $r=dL/d\lambda$.
For the positive kernel $K(y,dx)$ from the line to the circle,
write $K^*f$ for the density of $\int K(y,dx)f(y)d\lambda(y)$.
Thus $(n,j,k)=(K^*m,K^*(gm),K^*r)$. Pointwise on the circle,
\[
 \frac{j^2}{n}\le K^*(g^2m),\qquad
  (\sqrt{q'n}-\sqrt k)_+^2
    \le K^*\!\left[(\sqrt{q'm}-\sqrt r)_+^2\right].
\]
The first bound is Cauchy--Schwarz. For the second apply
$\|f\|_2\le\|h\|_2+\|(f-h)_+\|_2$ to $f=\sqrt{q'm}$ and
$h=\sqrt r$ with the kernel weights. Integration preserves
the right sides. 
Set $b=j/n$ and $v=\sqrt{k/n}$. These are bounded, measurable
in time and uniformly smooth in space for a fixed kernel and
circle. For the square root, $k$ and each spatial derivative
are bounded by a constant times the mass of $L_u$, and $k$
is bounded below by a positive constant times that mass. Set $v=0$ when this mass vanishes.

Run on the line, starting from the representative in $[-D_0,D_0)$,
the diffusion
\[
   dY=b(u,Y)\,du+v(u,Y)\,dB_u
\]
with periodic coefficients and the smoothed initial law.
We verify that its law on the circle has density $n$, allowing
measurable dependence on time. Approximate $b,v$ in $L^1$ in time
with values in the uniform spatial norm by averages over time blocks.
These averages retain the uniform spatial derivative bounds.
For smooth terminal data, the backward tests of the approximating
diffusions have uniformly bounded first and second spatial derivatives.
Indeed, differentiate the stochastic differential equation with
respect to the initial position. The derivative bounds through order
three allow us to bound the moments of the first two variations by
It\^o's formula and Gronwall's inequality. The same bounds justify
differentiation by difference quotients, whose limits solve the
linear variation equations.

Test both forward solutions against these backward tests on each
block. Their difference is bounded by a constant times the $L^1$
approximation errors of the drift and squared volatility. Letting
these errors tend to zero proves the assertion.

It follows that at almost every time with $p>0$
\begin{equation}\label{eq:revcontrol}
 a\left\{\frac{\E b(u,Y)^2}{p'}+
           \frac{\E(\sqrt{q'}-v(u,Y))_+^2}{p}\right\}
        \le t'h(t)^2 .
\end{equation}
At $p=0$ both coefficients vanish almost everywhere.

On $\{p'=0\}$ the drift vanishes by \eqref{eq:driftnorm}.
On $\{q'=0\}$ the positive-part cost of the noise is zero, even
if the smoothed equation still has diffusion there.
The integrated second moments of $b,v$ are uniformly bounded
by \eqref{eq:driftnorm} and the total mass of $L$. Send $D_0$ to
infinity with smoothing noise of vanishing second moment in the
centered representative (for example, a wrapped narrow Gaussian).
The initial state converges to zero in $L^2$. At the terminal time
the representative has law obtained by adding this noise to a
nonnegative variable of finite second moment and wrapping. Its
mean negative part tends to zero by square integrability. The lift
$Y_2$ has bounded second moment by the coefficient bounds and
differs from its representative by at most
$2|Y_2|\one_{\{|Y_2|\ge D_0\}}$. Hence $\E(Y_2)_-\to0$ as well.

\paragraph{Completing the column path.}
Average the column law and rate with their reflections in zero.
This preserves \eqref{eq:fp} and increases affinity weakly by
Cauchy--Schwarz. If $t_0>0$, let $f$ be the quantile of the
symmetrized starting law composed with the standard normal cdf.
For a fresh Brownian motion $W$, reveal $f(W_1)$ by its conditional
mean $X_s$ through time $s$. This bounded martingale starts at zero.
Writing $dX_s=\xi_s\,dW_s$, we have $\E\xi_s=\E W_1 f(W_1)>0$
a.e., by testing against deterministic Brownian integrals and
Gaussian regression. Strict positivity follows from monotonicity
and nonconstancy. Thus $r(s)=\E X_s^2$ runs from zero to $t_0$
with $r'=\E\xi_s^2$ bounded below. In this clock the law of $X_s$
and its rate weighted by $\xi_s^2/r'$ solve \eqref{eq:fp} by
It\^o's formula. No prefix is needed for $t_0=0$. If $t_0=1$
the prefix already covers the whole interval.

\paragraph{Terminal inequality.}
Apply Lemma~\ref{lem:clockproject} on $[t_0,2]$ to the lifted diffusion.
By \eqref{eq:revcontrol} and substitution for $t'\,du$, the total and
remaining costs multiplied by $a$ are at most the corresponding
integrals of $h^2$ over $[t_0,1]$ and $[\max(t_0,r),1]$. Both fit
the completed column path. Each resulting $D$ can be realized on
the same canonical Wiener space and
\[
 \E(Z_1+D)_-\le\E(Y_2)_-+\E|Y_{t_0}|\longrightarrow0 .
\]
Take one weakly convergent subsequence in $L^2$. The expected
negative part is weakly lower semicontinuous, as is the squared
norm after each fixed orthogonal projection. Thus $Z_1+D\ge0$
almost surely and the same limit satisfies every inequality in
\eqref{eq:terminal}. This proves Lemma~\ref{lem:endpoint}.\hfill$\square$

\section{Initialization by alternating Gaussian products}\label{sec:alternating}
For Lemma~\ref{lem:initialization}, fix a column pair and a correction
$D$ satisfying \eqref{eq:terminal}. We choose scalar row and column
directions whose covariances reproduce the coefficients of a projection
onto past matrix products. The algorithm needs only finitely many
functions approximating these directions.

\begin{proof}[Proof of Lemma~\ref{lem:initialization}]
Each row direction must be chosen before the next innovation is
observed. We first bound the cost of this delay.
Put $\Delta=1/k$, $t_j=j\Delta$, $w_j=\int_{t_{j-1}}^{t_j}h^2$.
For the row Brownian motion set
\[
 R_j=(Z_{t_j}-Z_{t_{j-1}})/\sqrt\Delta,\quad
 \mathcal G_j=\sigma(R_1,\ldots,R_j),\quad
 D_j=\E[D\mid\mathcal G_j],\quad p_j=a\E D_j^2 ,
\]
with $\mathcal G_0$ trivial. Since $Z_1$ is $\mathcal G_k$-measurable,
$Z_1+D_k\ge0$. Independence of future increments gives
$\E[\E_{t_j}D\mid\mathcal G_k]=D_j$. Hence $D_k-D_j=\E[D-\E_{t_j}D\mid\mathcal G_k]$.
By $L^2$ contraction and \eqref{eq:terminal},
\[
            p_k\le\sum_i w_i,\qquad p_k-p_j\le\sum_{i>j}w_i .
\]
Before observing $R_j$ we can spend only the part of $p_{j-1}$
still unassigned. Starting with $S_0=0$, take
\[
 r_j=p_{j-1}-S_{j-1},\qquad b_j=\sqrt{\min(w_j,r_j)},\qquad
 S_j=S_{j-1}+b_j^2=\min(S_{j-1}+w_j,p_{j-1}).
\]
Since $S_j\le p_{j-1}\le p_j$, all $r_j$ are nonnegative.
Unrolling the recursion bounds the cost of the delay by a single interval.
\begin{equation}\label{eq:initlag}
 p_k-S_k=\max\left\{p_k-\sum_iw_i,\
       \max_{1\le j\le k}\left(p_k-p_{j-1}-\sum_{i>j}w_i\right)\right\}
       \le\max_j w_j\le\Delta .
\end{equation}

Use the row inner product $\langle U,V\rangle_a=a\E[UV]$
and independent standard normals $\xi_j$ independent of the row path.
Set $L_j=D_{j-1}-\sum_{i<j}b_iU_i$. For $r_j>0$ take
\[
 U_j=\frac{b_j}{r_j}L_j+
       \sqrt{1-b_j^2/r_j}\,\frac{\xi_j}{\sqrt a},
\]
and take $U_j=\xi_j/\sqrt a$ otherwise. These functions of
$(R_{<j},\xi_{\le j})$ are orthonormal and
$\langle D_k,U_j\rangle_a=b_j$. Indeed, for $i<j$,
$\langle D_{j-1},U_i\rangle_a=\langle D_k,U_i\rangle_a=b_i$
by conditioning and induction. Thus $L_j$ is orthogonal to the
earlier directions with squared norm $r_j$. The first term of $U_j$ has squared norm $b_j^2/r_j$ when
$r_j>0$. The independent term supplies the remaining variance.
In particular
\begin{equation}\label{eq:initrow}
      a\E\Big(D_k-\sum_j b_jU_j\Big)^2=p_k-S_k\le\Delta .
\end{equation}

\paragraph{Matching the column coefficients.}
For interval $j$ choose a coupling from Lemma~\ref{lem:coupling}
with covariance $g_j\ge\sqrt{w_j}$. Take $\rho_j=b_j/g_j$,
zero if $g_j=0$. On the column space use independent standard
normals $C_j,E_j$ and put
$J_j=\rho_j C_j+\sqrt{1-\rho_j^2}E_j$.
Starting at $X_0=0$, take $X_j=f_{X_{j-1}}(J_j)$ using the
conditional quantile of the chosen transition for interval $j$.
Thus $X_j\sim\mu_{t_j}$
and $X_j$ is a martingale in the full column history.
Regression gives $\E[C_jX_j]=\rho_j g_j=b_j$.
Since $\E X_j^2=t_j$, the functions
$V_j=(X_j-X_{j-1})/\sqrt\Delta$ are orthonormal in ordinary $L^2$,
and
\begin{equation}\label{eq:initcol}
 \sum_j\sqrt\Delta\,V_j=X_k\in\{-1,1\},\qquad
 \E[C_iV_j]=\one_{\{i=j\}}\,b_j/\sqrt\Delta .
\end{equation}
For $i<j$ condition on the previous history. For $i>j$ use independence.

\paragraph{Realizing both systems on one matrix.}
Approximate the functions $U_j(R_{<j},\xi_{\le j})$ and
$V_j(C_{\le j},E_{\le j})$ in Gaussian $L^2$ to error at most
$\epsilon$ each by bounded Lipschitz piecewise affine functions
with rational data. Truncation, continuous approximation and
interpolation on a finite rational grid give the required density.
The algorithm uses these fixed functions, so it never needs to
compute a conditional law of the original controls.

Use independent coordinate copies of the auxiliary normals
$\xi,E$. At step $j$ evaluate the approximating row function
coordinatewise on earlier row innovations and its auxiliary inputs.
Orthogonalize against $u_{<j}$ and normalize to norm $\sqrt n$
to get $u_j\in\R^m$. Query $H^\top u_j$ and form
\[
 \mathbf C_j=(I-P_{V,<j})H^\top u_j+P_{V,<j}z_j .
\]
Here $P_{V,<j}$ projects onto the span of the earlier forward
directions $v_i$. Use $\mathbf C_{\le j}$ and the column auxiliary
inputs to evaluate the approximating column function coordinatewise.
Orthogonalize against $v_{<j}$ and normalize to norm $\sqrt n$
to obtain $v_j\in\R^n$. Query $Hv_j$ and form
\[
 \mathbf R_j=(I-P_{U,\le j})Hv_j+P_{U,\le j}z'_j ,
\]
where $P_{U,\le j}$ projects onto the span of $u_1,\ldots,u_j$.
Draw the standard Gaussian vectors $z_j,z'_j$ independently of the
past at their respective calls. In exact arithmetic, if a
residual vanishes, choose any measurable orthogonal direction of the
required norm. This is possible for $m,n\ge k$.

Before each call, condition on the auxiliary inputs $\xi,E$ and
the history so far. The completion noise for this call is independent
of that history. Let $P_U,P_V$ project onto the directions already
used on the two sides. The past products determine $P_UH$ and $HP_V$.
In orthonormal bases of the complements, the conditional law of the
block $(I-P_U)H(I-P_V)$ has independent $N(0,1/n)$ entries.

To prove this by induction, start with the original Gaussian matrix.
Given the history, choose the bases measurably, taking the new
direction divided by $\sqrt n$ as the first basis vector on the
queried side. By Gaussian invariance the first row of the block is
independent of the remaining rows, and likewise for columns.
The transpose product reveals that row and the forward product
reveals that column, in each case scaled by $\sqrt n$ and added to
the known projection. Conditioning on the answer and its independent
completion leaves the smaller block with the asserted Gaussian law.
This argument applies at each half-step, including the step before
we choose the column direction.

The projection of each new answer off the known span is therefore
standard Gaussian on the orthogonal complement. The added vector
supplies the missing independent coordinates. It follows by induction
that $\mathbf C_j,\mathbf R_j$ are mutually independent standard
Gaussian vectors, independent also of $\xi,E$.

Evaluate the \emph{ideal} functions $\mathbf U_j,\mathbf V_j$
and $\mathbf X_k$ on the innovations of this very run.
Thus no discontinuous function ever receives a perturbed
argument in the comparison. By the law of large numbers the
two ideal Gram matrices divided by $n$ converge to identity.
The factor $m/n\to a$ gives the row inner product used above.
Before orthogonalization the normalized approximation errors
are at most $C_a\epsilon+o_{\mathbb P}(1)$. For fixed $k$, Gram--Schmidt
is Lipschitz near an orthonormal family in the norm
$\|\cdot\|/\sqrt n$. Indeed, each projection uses inner products
divided by $n$, and the residual norms stay above $\sqrt n/2$
for sufficiently small $\epsilon$. Induction therefore gives
\[
 \max_j\frac{\|u_j-\mathbf U_j\|+\|v_j-\mathbf V_j\|}{\sqrt n}
       \le C_{a,k}\epsilon+o_{\mathbb P}(1).
\]

We can recover the component removed from the forward product
exactly. For $i\le j$, the vector $v_j$ is orthogonal to every
$v_l$ with $l<i$, so $u_i^\top Hv_j=\mathbf C_i^\top v_j$. Thus
\begin{equation}\label{eq:initproduct}
 Hv_j=(I-P_{U,\le j})\mathbf R_j+
                      \sum_{i\le j}u_i\,\mathbf C_i^\top v_j/n .
\end{equation}
Given the history just before the forward call,
$\|P_{U,\le j}\mathbf R_j\|^2$ has law $\chi_j^2$. By Cauchy--Schwarz
and the law of large numbers, each coefficient differs from
$\E[C_iV_j]$ by at most $C_{a,k}\epsilon+o_{\mathbb P}(1)$.
For $y=\sum_j\sqrt\Delta\,v_j$ and
$\mathbf Z_1=\sum_j\sqrt\Delta\,\mathbf R_j$, \eqref{eq:initcol}
and \eqref{eq:initproduct} now give
\[
 \frac{\|y-\mathbf X_k\|+
       \|Hy-\mathbf Z_1-\sum_j b_j\mathbf U_j\|}{\sqrt n}
       \le C_{a,k}\epsilon+o_{\mathbb P}(1).
\]
Since $Z_1+D_k\ge0$, the squared negative part of
$Z_1+\sum_j b_jU_j$ is at most $(D_k-\sum_j b_jU_j)^2$.
The row law of large numbers and \eqref{eq:initrow} bound its
empirical sum divided by $n$ by $\Delta+o_{\mathbb P}(1)$.
Thus for any fixed $\tau>0$, choosing $\epsilon$ small gives
with high probability
\begin{equation}\label{eq:preiteration}
 \|y-\mathbf X_k\|\le\tau\sqrt n,\qquad
 \|(Hy)_-\|\le(k^{-1/2}+\tau)\sqrt n,\qquad \|y\|=\sqrt n .
\end{equation}
The last identity follows from orthogonality.

\paragraph{A Lipschitz approximation on the raw input.}
With high probability $\|H\|_{\op}\le C_a$, the auxiliary and
completion vectors have norms at most $C_a\sqrt n$, and every
normalization residual has norm at least $\sqrt n/2$.
On this set $y$ is uniformly Lipschitz in the raw matrix $G$
and all auxiliary Gaussians. For two such inputs,
\[
 \|Hv-H'v'\|\le C_a\|v-v'\|+\|G-G'\|_F,\qquad
 \|P_V-P_{V'}\|_{\op}\le\frac2{\sqrt n}\sum_i\|v_i-v'_i\| .
\]
The first estimate uses $\|v'\|=\sqrt n$. Expanding the rank-one
projections gives the second. The same estimates hold for transpose
products and row projections. Each projection acts on a vector of
norm $O(\sqrt n)$, and normalization is uniformly Lipschitz on these
residuals. Composing the fixed number of coordinatewise Lipschitz
updates proves the claim.

For an explicit extension, project $G$ in Frobenius distance onto
$\{\|G\|_{\op}\le C_a\sqrt n\}$ and each auxiliary vector onto its
stated ball. In every normalization replace the denominator $\|r\|$
by $\max(\|r\|,\sqrt n/2)$, still using the sums of rank-one matrices
in the projection formulas. These sums have norm at most $k$
even off the good set, and the same estimates apply globally.
Project the final vector onto the ball of radius $\sqrt n$.
All metric projections here are nonexpansive. The result agrees
with $y$ on the good set, so multiplication by a deterministic
$1+o(1)$ gives $F_n$ of expected squared norm $n$.
The solver never evaluates this extension.

\paragraph{Finite precision and rounding.}
For each auxiliary or completion normal $Z$, couple the random
bits of the algorithm to the first $O(\log n)$ binary digits of
$\Phi(Z)$. Invert the rounded uniform by bisection on
$[-C\sqrt{\log n},C\sqrt{\log n}]$. For large $C$ all $O_{a,k}(n)$
normals lie in this interval with probability $1-o(1)$. The density
there is bounded below by an inverse polynomial. The integrated
Taylor series of the Gaussian density, with sufficiently many
terms and guard bits, permits any fixed inverse-polynomial accuracy
in polynomial time. This gives a coupling to the same normals
that define $F_n$.
The exact-arithmetic estimates do not condition on success. On the same
probability space, round query vectors, answers and arithmetic to
sufficiently small inverse-polynomial error. With a product oracle,
round the input vector and then the returned product. With entry
access, use a single dyadic matrix as in \eqref{eq:precision} for
all products. Its operator norm error times any query norm
$O(\sqrt n)$ is $o(\sqrt n)$. Divide dot products by $n$.
On overflow or a residual below $\sqrt n/4$, return a default
signing. On the good set, the preceding bounds with
this relaxed cutoff propagate normalized errors as
$e_{j+1}\le C e_j+o(1)$ for fixed $k$, where $e_j$ is the largest
vector error divided by $\sqrt n$ through step $j$. All quantities are
polynomially bounded there, so these aborts do not occur and
the computed $\widetilde y$ satisfies $\|\widetilde y-y\|=o(\sqrt n)$.

For a nearest signing $s$ to $\widetilde y$,
\[
 \|s-y\|\le\|y-\mathbf X_k\|+2\|\widetilde y-y\| .
\]
Consequently $\|s-F_n\|/\sqrt n\le\tau+o(1)$ and
$\|(Hs)_-\|/\sqrt n\le k^{-1/2}+(1+C_a)\tau+o(1)$
on the joint good event. Since $k^{-1/2}<\eta$, choosing $\tau$
so that $\tau<\zeta$ and $k^{-1/2}+(1+C_a)\tau<\eta$
proves both claims.
\end{proof}

\clearpage
\section*{Reproducibility}
\addcontentsline{toc}{section}{Reproducibility}
The numerical bounds in Theorem~\ref{th:main} use three tables of integers
encoded in JSON. Two specify the initial laws and their continuation
at $a=0.7624006147$ (Appendix~\ref{sec:lower}). The third determines
the martingale test at $a=0.7624262932$ (Appendices~\ref{sec:upper}
and~\ref{app:intervals}).

\begin{center}
\begin{tabular}{@{}lll@{}}
\toprule
Step & Quantity & Verified bound\\
\midrule
Initialization & $c^2/E_\Delta$ & $>0.76240061478$\\
Continuation & $\epsilon_{\rm out}$ & $<5.53\times10^{-8}$\\
Upper bound & $\mathcal S_a(m)$ & $<-5.55\times10^{-11}$\\
\bottomrule
\end{tabular}
\end{center}

We verify the bounds independently of the parameter search, using exact
rational arithmetic and rigorous ball arithmetic with Arb~\cite{Arb}
via Python-FLINT. The ancillary files contain the tables, verification
programs, outputs and instructions (\texttt{anc/README.md}).
The \href{https://github.com/DongZhang1905/binary-perceptron-regular-capacity/tree/2228d619f3a8e884fd4e4bddb007775fe46823bb}{companion GitHub repository}
also provides the numerical data, verification programs and recorded outputs.

\paragraph{Sources.}
Theorem and equation numbers refer to the linked preprints where
available.

\section*{AI Disclosure}
\addcontentsline{toc}{section}{AI Disclosure}
OpenAI Codex contributed to the mathematical reasoning, the derivation
of formulas, and the proofs throughout this paper. It also assisted
with literature searches and reference checks. The human authors
have checked the paper and take responsibility for its contents.

\begingroup
\raggedright
\phantomsection

\endgroup

\end{document}